\documentclass[a4paper,11pt]{article}
\usepackage{jcappub}
\usepackage{orcidlink}
\usepackage{amsmath}
\usepackage{amssymb}
\usepackage{graphicx}
\usepackage{subfigure}
\usepackage{color}
\definecolor{citegreen}{RGB}{0,180,0}
\hypersetup{colorlinks=true,linkcolor=magenta,anchorcolor=blue,citecolor=citegreen}
\usepackage{ulem}
\usepackage{pifont}
\usepackage{makecell}
\usepackage{float}
\usepackage{placeins}
\allowdisplaybreaks
\usepackage{bm}
\usepackage{booktabs}
\usepackage{xcolor}

\title{Smooth the Edges: Spectral features and non-Gaussianity in a rounded Starobinsky potential}

 \author{Shi Pi${}^{1,2}$}
 \emailAdd{shi.pi@itp.ac.cn}
  \author{Xia Tang${}^{1,3}$}
  \emailAdd{tangxia@itp.ac.cn}
 \author{Anxianyi Xiong${}^{1,3}$}
 \emailAdd{xionganxianyi@itp.ac.cn}

 \affiliation{
     $^{1}$ Institute of Theoretical Physics, Chinese Academy of Sciences, Beijing 100190, China}
 \affiliation{
     $^{2}$ Kavli Institute for the Physics and Mathematics of the Universe (WPI), The University of Tokyo, Kashiwa, Chiba 277-8583, Japan}
 \affiliation{
     $^{3}$ School of Physical Sciences, University of Chinese Academy of Sciences, Beijing 100049, China}

\abstract{We study the power spectrum and bispectrum in a rounded Starobinsky potential with a quadratic segment joining two linear branches. Massive inflaton modes during the quadratic stage produce a $k^3$ envelope, while amplified superhorizon gradient corrections give rise to $k^4$ growth. Increasing the inflaton mass narrows the $k^3$ window and strengthens the spectral oscillations. Near the first power-spectrum peak $k_p$, interactions at the junctions dominate the bispectrum. For a long quadratic stage near $\eta_V\equiv V_{,\varphi\varphi}/(3H^2)=3/4$, the bispectrum is equilateral-like. 
We estimate the equilateral amplitude $f_{\rm NL}^{\rm eq}$ as $(5/6)\eta_V$ times the ratio of the final slow-roll velocity to the velocity at the second junction, giving $f_{\rm NL}^{\rm eq}\sim0.3$ for our benchmark. In the Starobinsky limit, the bispectrum becomes local-like, with $f_{\rm NL}^{\rm loc}\sim20/\Lambda$ and $f_{\rm NL}^{\rm eq}\sim3/\Lambda$, where $\Lambda\gg1$ is the ratio of the initial to final potential slopes.}

\begin{document}
\maketitle


\section{Introduction}
\label{sec:introduction}

The direct detection of gravitational waves from merging black holes
opened the era of gravitational-wave astronomy, providing a new probe
of the black-hole population and its origin
\cite{LIGOScientific:2016aoc,LIGOScientific:2016sjg,LIGOScientific:2017bnn,LIGOScientific:2017ycc}. In particular, the
discovery of binary components with masses of several tens of solar
masses revealed a population heavier than the stellar-mass black holes
previously known from Galactic X-ray binaries, prompting renewed
discussion of black-hole mass distributions and formation channels.
Subsequent population studies have revealed structure beyond a simple
power-law mass spectrum, motivating more flexible descriptions of the
underlying population \cite{Rinaldi:2025emt,LIGOScientific:2026ctl}.
Moreover, events such as GW190521 and GW231123 provide evidence for
black holes in the pair-instability mass gap, where standard stellar
evolution predicts a suppression of black-hole remnants from direct
stellar collapse \cite{LIGOScientific:2020iuh,LIGOScientific:2025rsn}.
At the low-mass end, GW230529 provides evidence for a compact object
in the lower mass gap, consistent with a low-mass black hole
\cite{LIGOScientific:2024elc}; subsolar-mass black-hole candidates have also
been reported, although their astrophysical origin remains unconfirmed
\cite{LVK:2022ydq,Prunier:2023uoo}.
These observations and candidate signals have renewed interest in primordial black holes (PBHs)
as a possible component of the merging population and, more broadly,
as a candidate for dark matter; see e.g.\ Refs.~\cite{Bird:2016dcv,Sasaki:2016jop,Clesse:2016vqa,Eroshenko:2016hmn,Kashlinsky:2016sdv,Clesse:2016ajp,Kovetz:2017rvv,Ali-Haimoud:2017rtz} and see~\cite{Sasaki:2018dmp,Byrnes:2025tji} for reviews. Unlike black holes produced by stellar evolution, PBHs form in the early Universe by direct gravitational collapse \cite{Zeldovich:1967lct,Hawking:1971ei,Carr:1974nx,Meszaros:1974tb,Carr:1975qj,Khlopov:1985jw}. Depending on the epoch of forming, PBHs may have a much broader mass spectrum, which opens a connection between black-hole astronomy and primordial cosmology.

In the inflationary scenario considered here, PBHs originate from rare, large density perturbations which collapse after horizon re-entry. Producing an appreciable abundance through this mechanism requires the curvature fluctuation on the relevant small scales to be substantially larger than those measured on cosmic microwave background scales \cite{Sasaki:2018dmp,Ozsoy:2023ryl}. 
The same enhanced scalar perturbations source gravitational waves at second order
\cite{Matarrese:1992rp,Matarrese:1993zf,Matarrese:1997ay,Noh:2004bc,Carbone:2004iv,Nakamura:2004rm,Ananda:2006af,Osano:2006ew,Baumann:2007zm}, providing a complementary probe of their primordial origin and of PBH formation \cite{Saito:2008jc,Saito:2009jt,Bugaev:2009zh,Assadullahi:2009jc,Bugaev:2010bb,Domenech:2021ztg}. Relating PBH
formation to these scalar-induced gravitational waves requires knowledge
not only of the amplitude and shape of the primordial power spectrum,
but also of the statistics of the perturbations. In particular, PBH
formation probes the rare-event tail and is sensitive to non-Gaussianity
\cite{Bullock:1996at,Ivanov:1997ia,Yokoyama:1998xd,PinaAvelino:2005rm,Seery:2006wk,Hidalgo:2007vk,Byrnes:2012yx,Young:2013oia,Young:2015cyn,Passaglia:2018ixg,Atal:2018neu,Atal:2019cdz,Yoo:2019pma,Kehagias:2019eil,Mahbub:2020row,Riccardi:2021rlf,Taoso:2021uvl,Biagetti:2021eep,Kitajima:2021fpq,Young:2022phe,Escriva:2022pnz,Matsubara:2022nbr,Gow:2022jfb,Pi:2024ert}, which also modifies the induced gravitational-wave
spectrum \cite{Nakama:2016gzw,Garcia-Bellido:2017aan,Cai:2018dig,Unal:2018yaa,Unal:2020mts,Adshead:2021hnm,Garcia-Saenz:2022tzu,Abe:2022xur}, making it an essential ingredient
in connecting the two observables. (See \text{e.g.} \cite{Pi:2024lsu} for a review.) In single-field inflation, a transient departure from the slow-roll attractor can generate the required enhancement, by \textit{e.g.} ultra-slow-roll \cite{Tsamis:2003px,Kinney:2005vj,Dimopoulos:2017ged,Pattison:2018bct} or constant-roll \cite{Motohashi:2014ppa, Motohashi:2017aob, Motohashi:2017vdc, Motohashi:2019tyj,Inui:2024sce} stages. Analytically tractable models of such a departure are therefore valuable for identifying how the inflationary dynamics determine both the spectral features and the non-Gaussianity relevant to PBHs and their associated gravitational-wave signals. A simple working example is Starobinsky's piecewise-linear potential, in which the slope changes abruptly between two linear branches \cite{Starobinsky:1992ts}. When the inflaton encounters a flatter branch, its initial velocity exceeds the slow-roll value, which causes the inflaton to decelerate to saturate the slow-roll attractor. During this transient non-attractor phase, the curvature perturbation rises rapidly, leaving a characteristic spectrum with a dip, a steep rise, and a plateau determined by the second slow-roll stage. Furthermore, modulated oscillations appear when the transition is abrupt. The amplification of modes that were already outside the Hubble radius at the transition is understood through their superhorizon evolution, which gives a ``steepest growth'' of $k^4$ thanks to the domination of the next-to-leading order of the gradient expansion \cite{Leach:2001zf,Byrnes:2018txb,Cole:2022xqc,Pi:2022zxs,Domenech:2023dxx,Jackson:2023obv,Artigas:2024ajh}.

The model also permits analytic calculations of the bispectrum \cite{Martin:2011sn,Arroja:2012ae}, which can also be extended to a smooth transition \cite{Martin:2014kja}. However, superhorizon evolution of the curvature perturbation can give rise to a nonperturbative non-Gaussianity, which relates the field perturbation at horizon exit to the comoving curvature perturbation $\mathcal{R}$ at the end of inflation. It was first found in Refs. \cite{Namjoo:2012aa,Martin:2012pe} that $f_\mathrm{NL}$ can reach $5/2$ in ultra-slow-roll inflation, which was then found to depend on how the ultra-slow-roll stage ends \cite{Cai:2018dkf}. 
Such a non-Gaussian curvature perturbation is general in single-field inflation models, which admits an analytic description in terms of sum of logarithmic functions for piecewise quadratic potentials, exhibiting the \textit{logarithmic duality} \cite{Pi:2022ysn}. 
It is powerful to treat the boundary of the non-slow-roll stage \cite{Kawaguchi:2023mgk,Domenech:2023dxx,Wang:2024wxq,Fujita:2025imc,Cruces:2025typ,Escriva:2025ftp,Cruces:2026qvl}, while it also degenerates to single logarithmic non-Gaussianities in different models like constant-roll inflation \cite{Atal:2019cdz,Atal:2019erb,Escriva:2023uko,Inui:2024sce}, ultra-slow-roll inflation \cite{Biagetti:2018pjj,Passaglia:2018ixg}, curvaton scenario \cite{Pi:2021dft,Ferrante:2022mui,Hooper:2023nnl}, and extensions \cite{Celoria:2021vjw,Kawaguchi:2023mgk}. The simplest single logarithmic case is
\begin{equation}\label{logform}
\mathcal R=-\frac1\gamma\ln(1-\gamma\mathcal R_G),
\qquad \mathcal{R}_G=-H\frac{\delta\varphi}{\dot\varphi},
\qquad f_{\rm NL}=\frac56\gamma,
\end{equation}
where $\gamma$ is determined by the equation of motion for inflaton $\varphi$ and its superhorizon evolution.
For instance, $\gamma=-\eta_V$ for slow-roll inflation, with $\eta_V\equiv V_{,\varphi\varphi}/(3H^2)$. For ultra-slow-roll stage, $\gamma=3$, provided the mapping is preserved after exiting to the later slow-roll stage. Constant-roll attractor has $\gamma=-3/2+\sqrt{9/4-3\eta_V}$. 
Such a logarithm relation brings an exponential tail to the probability density function (PDF) of the curvature perturbation for $\gamma>0$, \text{i.e.} $\mathbb{P}(\mathcal{R})\propto e^{-\gamma\mathcal{R}}$, which can greatly enhance the PBH formation \cite{Atal:2019cdz,Atal:2019erb,Biagetti:2021eep,Kitajima:2021fpq,Ferrante:2022mui,Gow:2022jfb,Escriva:2025ftp}. For the logarithmic mapping, the induced GW energy spectrum can be
calculated perturbatively when
$|f_{\rm NL}|\langle\mathcal R_G^2\rangle^{1/2}\ll1$
\cite{Cai:2018dig,Unal:2018yaa,Adshead:2021hnm,Garcia-Saenz:2022tzu,Abe:2022xur,Li:2023xtl,Perna:2024ehx};
beyond this regime, lattice simulations can give reliable results \cite{Zeng:2025cer,Caravano:2026hca,Piccoli:2026xok}.

An open question in the logarithmic duality formalism is the heavy-field case, as Ref. \cite{Pi:2022ysn} assumed $\eta_V<3/4$. For instance, if we smooth the Starobinsky model by connecting the two linear potentials by a quadratic function, we have an intermediate stage with an effective mass $m^2\equiv V_{,\varphi\varphi}=3H^2\eta_V$, and the characteristic root of the inflaton equation of motion
\begin{equation}\label{def:lambda}
    \lambda_\pm=-\frac32\pm\sqrt{\frac94-3\eta_V}
\end{equation}
becomes complex for heavy stage with $\eta_V>3/4$,  which asymptotes the Starobinsky model at the $\eta_V\to\infty$ limit. 
The imaginary-order Hankel solutions suggest a $k^3$ envelope with logarithmically periodic modulations for modes associated with the intermediate stage. 
This motivates us to study such a rounded Starobinsky model with $3/4\leq\eta_V<\infty$ as a working example of a heavy-field intermediate stage, which complements the logarithmic duality formalism for small and negative $\eta_V$.

We connect two linear potentials by a convex quadratic segment, imposing continuity of both $V$ and $V_{,\varphi}$. The ``roundness'' of the transition was controlled by $V_{,\varphi\varphi}$, or more conveniently, the slow-roll parameter $\eta_V$. By solving the Mukhanov-Sasaki equation and connecting the solutions at the boundaries, we get the curvature perturbation spectrum at the end of inflation. We show that as $\eta_V$ increases, the $k^3$ envelope associated with the intermediate stage occupies a progressively narrower range of scales, giving way to the $k^4$ growth characteristic of the Starobinsky limit. We will demonstrate that the amplitude of the modulated oscillations in our model is mainly controlled by $\eta_V$, consistent with the sensitivity of spectral oscillations to transition sharpness found in other models \cite{Byrnes:2018txb,Cole:2022xqc,Cruces:2026qvl,Motohashi:2026fbt}. We calculate the dominant bispectrum using the in-in formalism and assess the superhorizon contribution using the $\delta N$ formalism. We find that the non-Gaussianity near the power-spectrum peak is primarily generated by interactions during the transition, \textit{i.e.} the $V_{,\varphi\varphi\varphi}$ term, while the subsequent superhorizon contribution is negligible once the inflaton relaxes to the final slow-roll attractor. When the quadratic stage is long, the second junction dominates the peak bispectrum, and its equilateral amplitude depends on how much the inflaton slows down between crossing that junction and reaching the final slow-roll attractor. We verify that our result asymptotes the Starobinsky model in the large-mass limit given by \cite{Martin:2011sn,Arroja:2012ae}.

The paper is organized as follows. \autoref{sec:background} introduces the potential and its background
evolution. \autoref{sec:perturbations} derives the power spectrum
and identifies the origins of its growth regimes. \autoref{sec:intrinsic-ng} computes the dominant intrinsic
bispectrum and analyzes its momentum dependence. The appendices
collect the background and matching solutions, the peak-position
estimates, the intermediate-stage transfer, and the detailed
bispectrum derivations and limiting expressions.


\section{Model and background dynamics }
\label{sec:background}
We consider a three-stage single-field model in which two linear-potential stages are connected by a finite-width quadratic segment, which is chosen such that both $V$ and $V_{,\varphi}$ are continuous. The effective mass squared of this segment is controlled by the second derivative, $V_{,\varphi\varphi}$, which is connected to the second slow-roll parameter $\eta_V$ by
\begin{equation}
    \eta_V\equiv\frac{V_{,\varphi\varphi}}{3H^2}.
\end{equation}
We will suppress the subscript $V$ and write $\eta$ for simplicity from now on.  We work in units of the reduced Planck mass $M_{\rm Pl}=1$, and define
\begin{align}
    N&\equiv\ln\frac{a}{a_+},
    &
    \pi&\equiv\frac{d\varphi}{dN},
    \nonumber\\
    \epsilon_1&\equiv-\frac{d\ln H}{dN}
    =\frac{\pi^2}{2},
    &
    \epsilon_2&\equiv\frac{d\ln\epsilon_1}{dN}
    =2\frac{\pi_{,N}}{\pi},
    \label{eq:basic-definitions}
\end{align}
where $N=N_+$ denotes the first junction, with $a_+\equiv a(N_+)$.
We consider the branch with $\pi<0$.  The slopes of the two linear branches are parameterized by
\begin{align}
    A_+\equiv V_{,\varphi}^{\rm I},
    \qquad
    A_-\equiv V_{,\varphi}^{\rm III},
    \qquad
    0<A_-\ll A_+,
    \label{eq:slopes}
\end{align}
Here $A_\pm$ are the slopes of the potential $V$.
The associated Stage-I and Stage-III attractor values of the first Hubble slow-roll parameter satisfy $\epsilon_1^{\rm I}\simeq A_+^2/(2V_0^2)$ and $\epsilon_1^{\rm III}\simeq A_-^2/(2V_0^2)$, where $V_0$ sets the approximately constant vacuum energy.

To isolate the effect of the transition width, we keep the entrance point $\varphi_+$ and the slopes $A_+$ and $A_-$ fixed, and vary only the effective-mass-squared parameter $\eta$ of the intermediate segment. Requiring $V$ and $V_{,\varphi}$ to be continuous gives
\begin{align}
    \varphi_0=\varphi_+-\frac{A_+}{\eta V_0},
    \qquad
    \varphi_-=\varphi_+-\frac{A_+-A_-}{\eta V_0},
    \label{eq:matching-points}
\end{align}
and
\begin{align}
    V(\varphi)=
    \begin{cases}
        V_0+{A_+}(\varphi-\varphi_+),
        & \varphi\ge\varphi_+,\\[2mm]
        V_0-\dfrac{A_+^2}{2\eta V_0}
        +\dfrac{\eta V_0}{2}(\varphi-\varphi_0)^2,
        & \varphi_-<\varphi<\varphi_+,\\[2mm]
        V_0+{A_-}(\varphi-\varphi_+)
        -\dfrac{(A_+-A_-)^2}{2\eta V_0},
        & \varphi\le\varphi_-.
    \end{cases}
    \label{eq:potential}
\end{align}
Stages I and III are linear-potential stages, whereas Stage II provides a convex quadratic interpolation that makes the potential $C^1$ continuous across the two junctions. Its effective mass squared is $V_{,\varphi\varphi}=\eta V_0$, so that $\eta$ controls both the curvature and, as we show below, the duration of the intermediate stage.

\begin{figure}[t]
    \centering
    \includegraphics[width=0.9\linewidth]{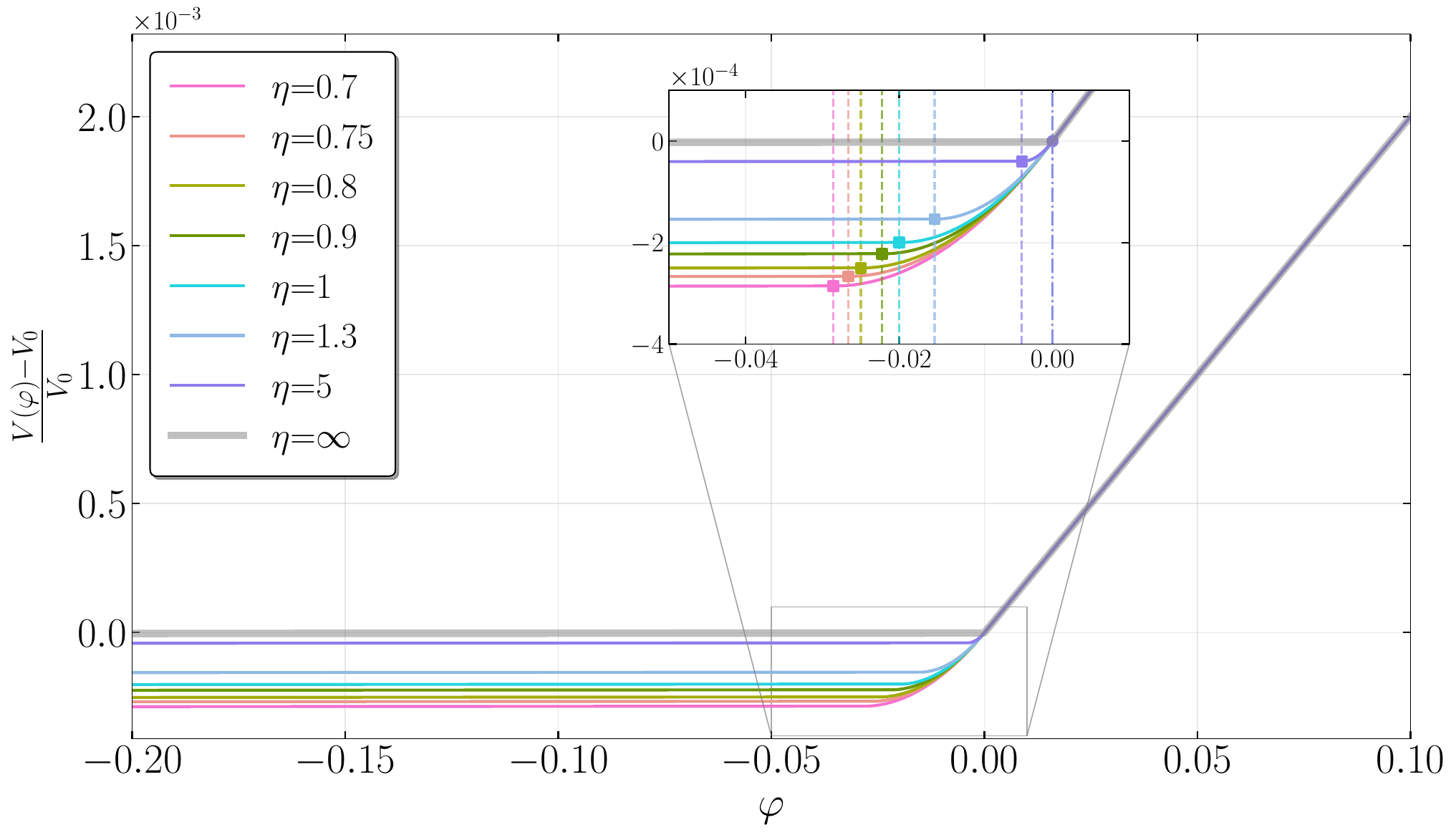}
    \caption{
    Rounded Starobinsky potentials for different $\eta$. The inset marks the second junction $\varphi_-$. Throughout the figures we use $V_0=10^{-10}$, $A_+/V_0=0.02$, and $\Lambda=A_+/A_-=\sqrt{10^7}$.
    }
    \label{fig:potential}
\end{figure}

We next turn to the background evolution across the interpolation. Throughout this paper, we assume that the energy density is dominated by the constant potential $V_0$ at the first junction point, which gives
$H^2\simeq H_0^2= V_0/3 $. The background equation becomes
\begin{align}
    \varphi_{,NN}+3\varphi_{,N}+\frac{V_{,\varphi}}{H_0^2}=0.
    \label{eq:bg-approx}
\end{align}
In Stage-I, the field is in its attractor solution, with $\pi=-{A_+}/{V_0}$. It enters Stage II at $\varphi=\varphi_+$ with $\pi(N_+)=-{A_+}/{V_0}$ as its initial velocity, where we shift the origin of $\varphi$ such that $\varphi_0=0$.
The Stage-II background obeys the damped-oscillator equation
\begin{align}
    {\varphi}_{,NN}+3 {\varphi}_{,N}+3\eta  {\varphi}=0,
    \qquad
    {\varphi}(N_+)=\frac{A_+}{\eta V_0},
    \qquad
    {\varphi}_{,N}(N_+)=\pi(N_+)=-\frac{A_+}{V_0}.
    \label{eq:stage-II-oscillator}
\end{align}
In the constant-Hubble approximation, the characteristic roots are
\begin{align}
    \lambda_\pm
    =-\frac32\pm\sqrt{\frac94-3\eta},
    \label{eq:stage-II-roots}
\end{align}
which include the following behaviors
\begin{align}
    0<\eta<\frac34
    &: \quad \text{overdamped},
    \nonumber\\
    \eta=\frac34
    &: \quad \text{critical damping},
    \nonumber\\
    \eta>\frac34
    &: \quad \text{underdamped}.
    \label{eq:eta-regimes}
\end{align} 
We define
\begin{align}
    \nu\equiv\sqrt{\frac94-3\eta},
    \qquad
    \mu\equiv\sqrt{3\eta-\frac94},
    \label{eq:mu}
\end{align}
for overdamped and underdamped cases, such that $\lambda_\pm=-3/2\pm \nu$ and $\lambda_\pm=-3/2\pm i\mu$, respectively. 
The field enters Stage III at $N=N_-$, determined by
\begin{equation}
    \varphi(N_-)=\frac{A_-}{\eta V_0}.
\end{equation}
Since $A_->0$, this occurs before the field reaches the quadratic minimum. Its velocity then relaxes from $\pi_-\equiv\pi(N_-)$ toward the final slow-roll value $-A_-/V_0$:
\begin{equation}
    \pi+\frac{A_-}{V_0}
    =\left(\pi_-+\frac{A_-}{V_0}\right)e^{-3(N-N_-)},
    \qquad N>N_-.
    \label{eq:stage-III-relaxation}
\end{equation}
The exact background solutions are given in \autoref{app:background-solutions}.

\begin{figure}[t]
    \centering
    \includegraphics[width=0.9\linewidth]{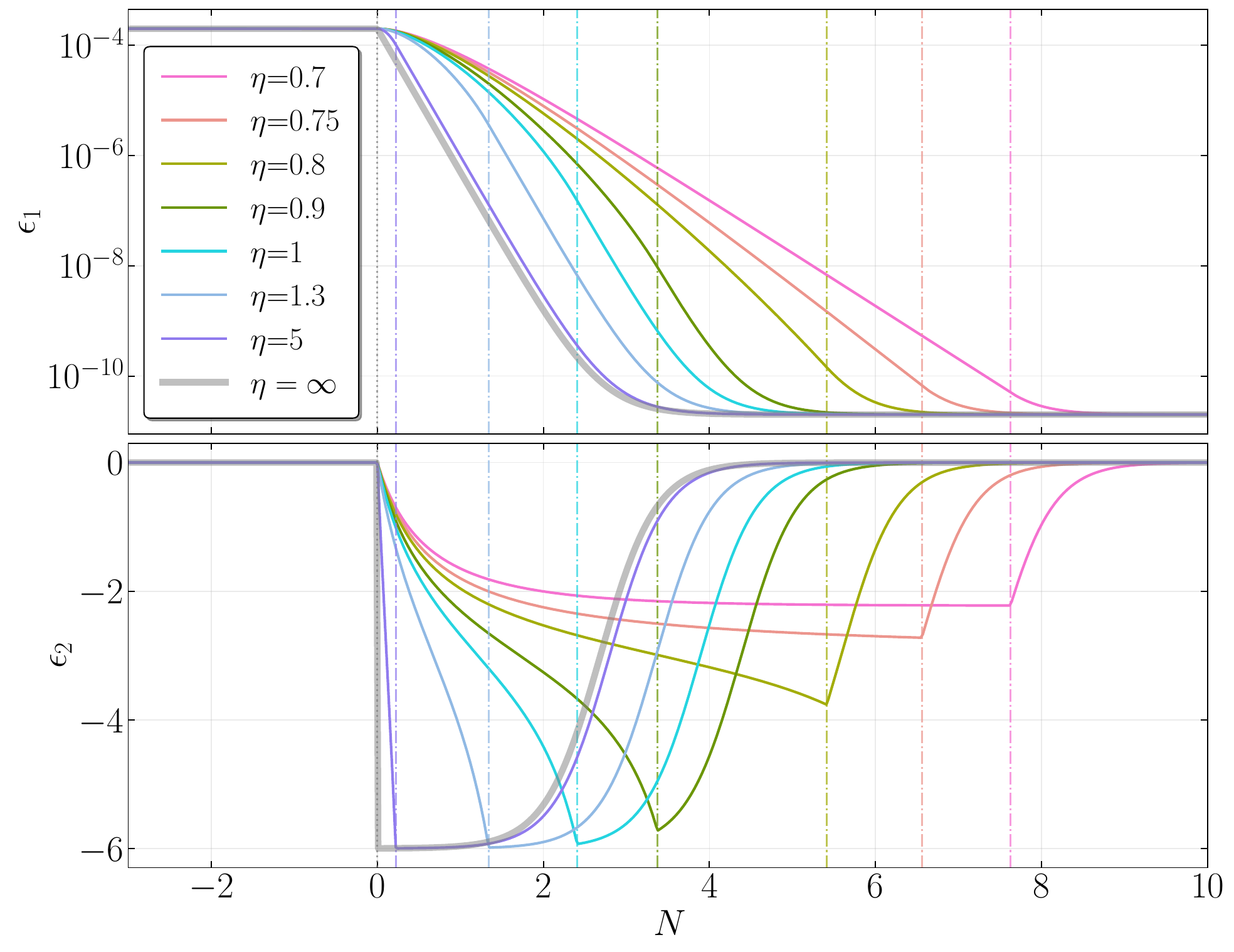}
    \caption{
    Evolution of $\epsilon_1$ and $\epsilon_2$. The first junction is at $N=0$; the colored vertical lines mark the second junction $N_-$.
    }
    \label{fig:slowroll}
\end{figure}

The large-$\eta$ limit connects the smooth model to the original
Starobinsky transition and is therefore particularly important. In this case,
\begin{align}
    \Delta\varphi_{\rm II}
    &\equiv
    \varphi_+-\varphi_-
    =\frac{A_+-A_-}{\eta V_0}
    \longrightarrow0,
    \nonumber\\
    N_-
    &=
    \frac{1}{\eta}
    \left(1-\frac{A_-}{A_+}\right)
    +\mathcal O(\eta^{-2}),
    \qquad
    \pi_-=-\frac{A_+}{V_0}+\mathcal O(\eta^{-1}).
    \label{eq:starobinsky-background-limit}
\end{align}
Hence the two junctions coalesce at $N=0$, and the potential reduces to the Starobinsky model \footnote{Starobinsky's original formulation allows a rounded change of slope between two asymptotically linear branches [Eq.~(5) of Ref.~\cite{Starobinsky:1992ts}]. In our notation, the sharp-transition approximation applies when $H_0^2\Delta\varphi_{\rm II}\ll\min(A_+,|A_+-A_-|)$. Here we use ``Starobinsky model'' for the piecewise-linear limit $\Delta\varphi_{\rm II}\to0$ at fixed $A_\pm$.},
\begin{align}
    V_{\star}(\varphi)=
     \begin{cases}
        V_0+{A_+}(\varphi-\varphi_+),
        & \varphi\ge\varphi_+,\\[2mm]
        V_0+{A_-}(\varphi-\varphi_+),
        & \varphi\le\varphi_+.
    \end{cases}
    \label{eq:starobinsky-potential}
\end{align}
Throughout this paper, a subscript or superscript $\star$ means Starobinsky model where $\eta\to\infty$. 
Although the intermediate stage disappears, the field crosses the joined junction with $\pi(N_+)=-A_+/V_0$, which differs from the Stage-III attractor velocity $-A_-/V_0$. The subsequent relaxation therefore leaves a finite transition imprint on the perturbations.


\section{Scalar perturbations and power spectrum }
\label{sec:perturbations}

Having established the background evolution, we now turn to the linear curvature perturbations $\mathcal{R}_k$.  We use conformal time $d\tau=dt/a$ and define
\begin{align}
    u_k=z\mathcal R_k,
    \qquad
    z=a\sqrt{2\epsilon_1}
    .
    \label{eq:MS-variable}
\end{align}
In the vacuum-dominated regime, we have
\begin{align}
    u_{k,\tau\tau}
    +\left(k^2-\frac{z_{,\tau\tau}}{z}\right)u_k=0,
    \label{eq:MS}
\end{align}
with
\begin{align}
    \frac{z_{,\tau\tau}}{z}
    =\frac1{\tau^2}
    \begin{cases}
        2, & \text{I},\\[1mm]
        2-3\eta, & \text{II},\\[1mm]
        2, & \text{III}.
    \end{cases}
    \label{eq:zpp}
\end{align}
The mode equation is therefore of Hankel form in each stage, with
\begin{align}
    \nu_\mathrm{I}=\nu_\mathrm{III}=\frac32,
    \qquad
    \nu_\mathrm{II}\equiv\nu,
    \qquad
    \nu^2=\frac94-3\eta .    \label{eq:indices-general}
\end{align}
We take the principal branch,
$\nu=\sqrt{9/4-3\eta}$ for $0<\eta<3/4$, $\nu=0$ at
$\eta=3/4$, and $\nu=i\mu$ for $\eta>3/4$, with $\mu$ defined in
Eq.~\eqref{eq:mu}.  Stage I is initialized in the Bunch--Davies vacuum deep inside the horizon when $k^2\gg z_{,\tau\tau}/z$. The comoving Hubble wavenumbers at the two junctions are $k_\pm=a_\pm H_0$.

\begin{figure}[t]
    \centering
    \includegraphics[width=0.82\linewidth]{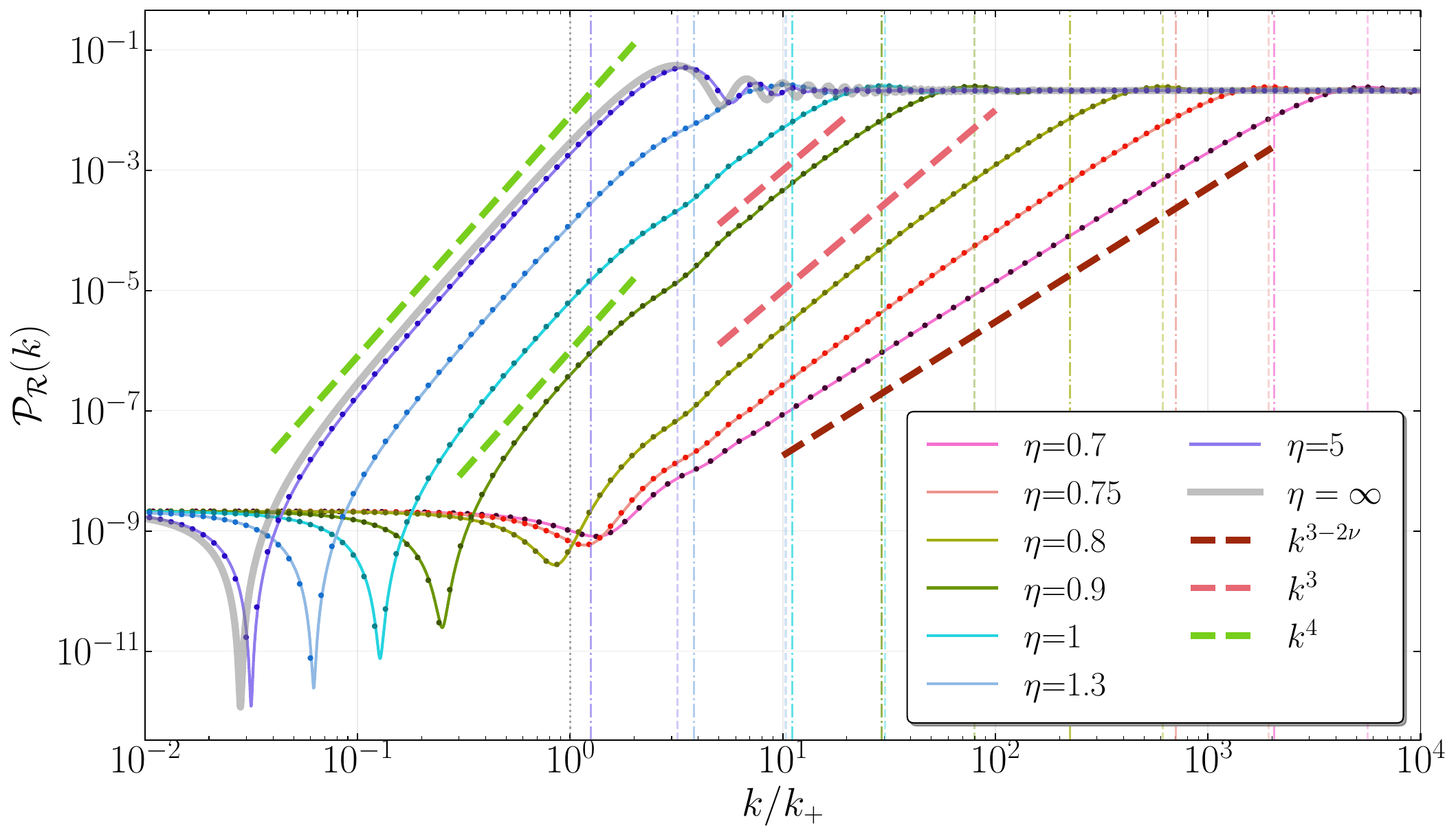}
    \caption{
    Curvature power spectra from analytic matching (solid curves) and numerical calculation of \texttt{PyTransport} (dots) \cite{Ronayne:2017qzn}. The vertical dash-dotted and dashed lines mark $k_-$ and $k_p$, respectively.
    }
    \label{fig:power}
\end{figure}

\begin{figure}[t]
    \centering
    \includegraphics[width=0.82\linewidth]{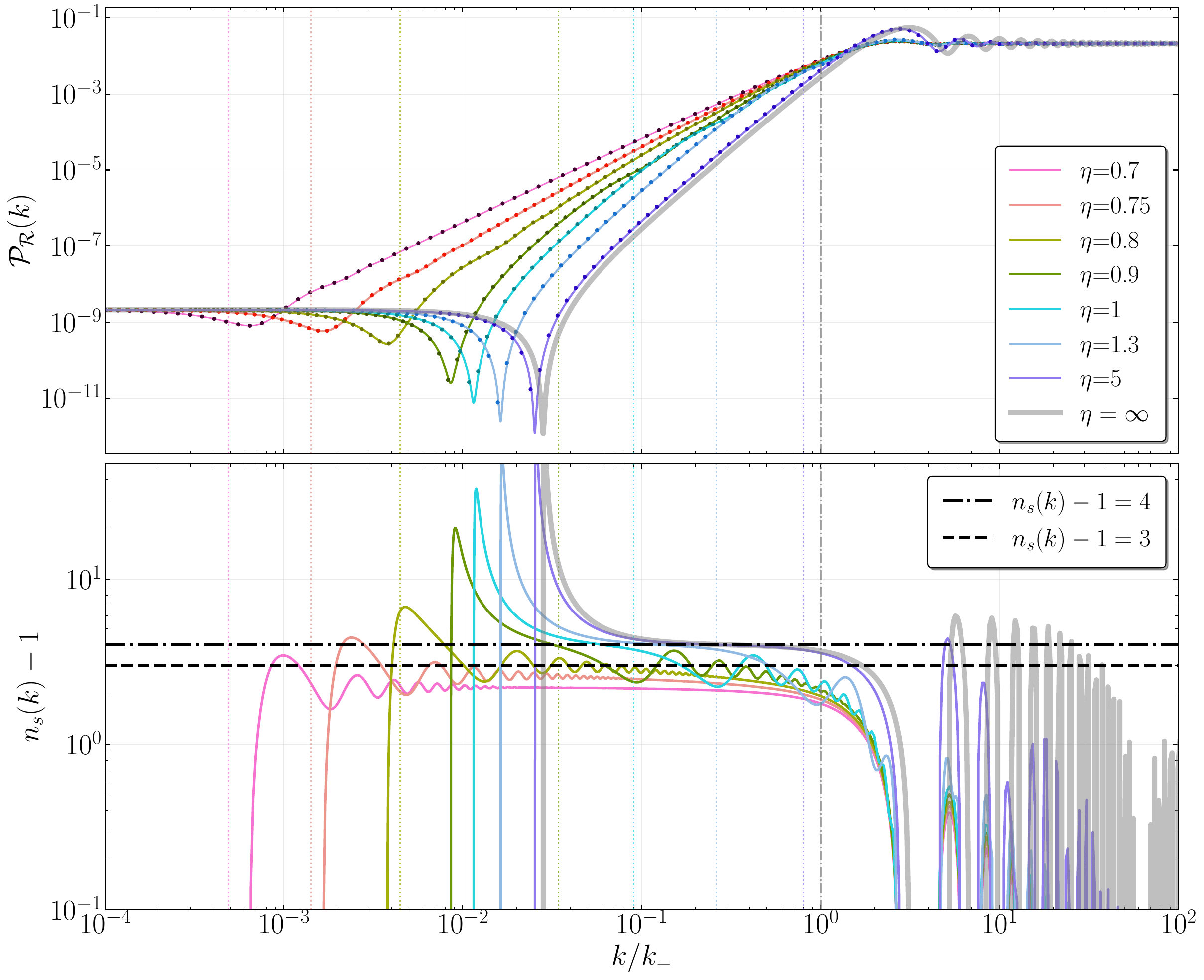}
    \caption{
    Curvature power spectrum and its logarithmic slope, $n_s(k)-1$, versus $k/k_-$. The colored vertical lines mark $k_+$ and the common vertical line marks $k_-$.
    }
    \label{fig:power-kminus}
\end{figure}

For finite $\eta$, the $C^1$ matching makes $z$ and $z_{,N}$ continuous,
so that
\begin{align}
    [u_k]=[u_{k,N}]=0,
    \qquad
    [\mathcal R_k]=[\mathcal R_{k,N}]=0
    \label{eq:u-matching}
\end{align}
at both junctions.  Defining the dimensionless curvature power spectrum by
\begin{align}
    \mathcal P_{\mathcal R}(k)
    \equiv
    \frac{k^3}{2\pi^2}
    |\mathcal R_k|^2 ,
\end{align}
the late-time Stage-III solution gives
\begin{align}
    {
    \mathcal P_{\mathcal R}(k)
    =\frac{H_0^2}{8\pi^2\epsilon_1^{\rm III}}
    \left|A_{\rm III}(k)-B_{\rm III}(k)\right|^2 .
    }
    \label{eq:final-power}
\end{align}
The explicit matching coefficients are collected in
Eqs.~\eqref{eq:A2}--\eqref{eq:B3}. \autoref{fig:power} and \autoref{fig:power-kminus} show the resulting
spectra and their local slopes.  The analytic solution agrees with the
numerical evolution and exhibits two characteristic growth laws of
$k^4$ and $k^3$, which have different origins: The $k^4$ growth originates from the next-leading-order gradient expansion of the superhorizon modes which exits horizon in Stage-I, while the $k^3$ growth reflects the real part of the Hankel order when it contains an imaginary part.

For a Stage-I mode already outside the Hubble radius at $N_+$,
\begin{align}
    \mathcal R_k^{\rm I}(N_+)
    =\mathcal A_k
    \left[1+\frac12\left(\frac{k}{k_+}\right)^2
    +\mathcal O\!\left(\frac{k^3}{k_+^3}\right)\right],
    \qquad
    \mathcal A_k\propto k^{-3/2}.
    \label{eq:stageI-gradient-expansion}
\end{align}
The $\mathcal O(k^2)$ gradient correction is amplified during the subsequent super-Hubble evolution and gives rise to the $k^4$ branch,
\begin{align}
    \mathcal P_{\mathcal R}^{(2)}\propto k^4 ,
    \label{eq:k4-gradient-origin}
\end{align}
as long as higher-order gradient corrections remain subdominant \cite{Leach:2001zf,Byrnes:2018txb,Pi:2022zxs}. 

The Stage-II branch instead comes from modes that cross the Hubble radius
inside the quadratic stage,
\begin{align}
    k_+\ll k\ll k_-,
    \qquad
    q_+=\frac{k}{k_+}\gg1,
    \qquad
    q_-=\frac{k}{k_-}\ll1.
    \label{eq:stageII-horizon-window}
\end{align}
The first matching is adiabatic at leading order in $q_+^{-1}$, so the state is dominated by the positive-frequency Stage-II Hankel mode.  At the second junction,
\begin{align}
    \mathcal P_{\mathcal R}(N_-,k)
    \equiv
    \frac{k^3}{2\pi^2}
    \left|\frac{u_k^{\rm II}(N_-)}{a_-\pi_-}\right|^2.
    \label{eq:power-at-Nminus}
\end{align}
For $0<\eta<3/4$, this gives $\mathcal P_{\mathcal R}\propto k^{3-2\nu}$, whereas for $\eta>3/4$, $\nu=i\mu$ and the envelope becomes $k^3$. At the critical point $\eta=3/4$, the two small-$q$ branches become degenerate and acquire logarithmic corrections, leaving a $k^3$ envelope with logarithmic modulation rather than a new power law. The explicit critical expansion is given in \autoref{app:coefficients}.

In the heavy regime $\eta>3/4$, the frequency interpretation can be made explicit.  Using the canonically normalized Stage-II modes $v_{k,\pm}^{\rm II}$, the matched state at the second junction is
\begin{align}
    {
    u_k^{\rm II}(N_-)
    =\alpha_k v_{k,+}^{\rm II}(q_-)
    +\beta_k v_{k,-}^{\rm II}(q_-).
    }
    \label{eq:stageII-BD-decomposition-main}
\end{align}
Equations~\eqref{eq:normalized-stageII-BD} and
\eqref{eq:stageII-negative-frequency-suppression} give, for $q_+\gg1$,
\begin{align}
    {
    |\beta_k|^2
    \simeq
    \frac{9\eta^2}{16}\left(\frac{k_+}{k}\right)^4,
    \qquad
    |\alpha_k|^2-|\beta_k|^2=1.
    }
    \label{eq:main-stageII-Bogoliubov}
\end{align}
Thus, throughout the interior of the Stage-II window \eqref{eq:stageII-horizon-window}, the heavy state is dominated by the positive-frequency Stage-II mode. The $k^3$ envelope is therefore established by the end
of Stage II. The subsequent Stage-III evolution mainly
amplifies the spectrum without changing its leading
power-law envelope, as demonstrated in \autoref{subsec:app-imu-power-transfer}.

Since $k_-/k_+=e^{N_--N_+}$, increasing $\eta$ shortens Stage II and
narrows the range of modes that can evolve from $q_+\gg1$ to
$q_-\ll1$ within the quadratic stage.  The Stage-II branch therefore shrinks and disappears as $N_-\to0$. The intermediate growth is then increasingly dominated by the Stage-I gradient contribution $\sim k^4$. In the limiting case $\eta\to\infty$, the two junctions coalesce and
the Stage-II window disappears altogether. The analytic matching formula then reduces to the exact Starobinsky spectrum \cite{Pi:2022zxs}, as shown explicitly in
Eqs.~\eqref{eq:star-transfer-matrix-limit} and \eqref{eq:star-A3B3}.



\section{Non-Gaussianity}
\label{sec:intrinsic-ng}
In this section, we study the non-Gaussianity of this model. We will firstly show that the logarithmic non-Gaussianity due to the nonlinear superhorizon evolution is negligible in \autoref{subsec:late-deltaN}. We then go to the so-called intrinsic non-Gaussianity originating in the transient self-interaction of the inflaton at the transition point in \autoref{subsec:intrinsic-transition}. We estimate its size, and show that its shape goes from equilateral-like to local-like as $\eta$ increases.

\subsection{Late-time nonlinear $\delta N$ mapping}
\label{subsec:late-deltaN}

As shown in the previous section, the spectral
peak scale satisfies $k_p>k_-$, so the peak mode
is still sub-Hubble at both transitions.
A superhorizon $\delta N$ mapping initialized in
Stage III, after these modes have crossed the Hubble
radius, describes only their subsequent evolution
and cannot directly account for the intrinsic
non-Gaussianity generated at the transitions.

To examine the subsequent nonlinear superhorizon
evolution, we consider the evolution of 
a state $(\varphi,\pi)$ and its perturbation in Stage III.
The background solution gives the required $e$-folding number to reach a final comoving slice defined by a final field value $\varphi_f$,
\begin{align}
    N(\varphi,\pi)
    ={}&
    \frac{
    3(\varphi-\varphi_f)+\pi+A_-/V_0
    }{3A_-/V_0}
    \nonumber\\
    &+\frac{1}{3}W_0\left[
    -\frac{\pi+A_-/V_0}{A_-/V_0}
    \exp\left(
    -\frac{
    3(\varphi-\varphi_f)+\pi+A_-/V_0
    }{A_-/V_0}
    \right)
    \right],
    \label{eq:stageIII-deltaN-full}
\end{align}
where $W_0$ is the principal branch of the
Lambert function.
The nonlinear
mapping is $\delta N=N(\varphi_i+\delta\varphi_i,\pi_i+\delta\pi_i)-N(\varphi_i,\pi_i)$ with the initial perturbations
$(\delta\varphi_i,\delta\pi_i)$. Using $0<W_0'(x)\leq1$ for $x\geq0$,
we obtain

\begin{align}
    \left|
    \delta N
    -\frac{\delta\varphi_i+\delta\pi_i/3}
    {A_-/V_0}
    \right|
    & \leq
    \frac{V_0 e^{-3N(\varphi_i,\pi_i)}}{3A_-}
    \exp\left[
    -\frac{\pi_i+A_-/V_0}{A_-/V_0}
    e^{-3N(\varphi_i,\pi_i)}
    \right]
    \nonumber\\
    &\qquad\times
    \left|
    \pi_i+\frac{A_-}{V_0}
    -\left(\pi_i+\delta\pi_i+\frac{A_-}{V_0}\right)
    \exp\left[
    -\frac{3\delta\varphi_i+\delta\pi_i}
    {A_-/V_0}
    \right]
    \right|.
    \label{eq:stageIII-deltaN-bound}
\end{align}
We assume that the initial perturbations are sufficiently small to satisfy $\pi_i+\delta\pi_i+A_-/V_0<0$. For such perturbations, the nonlinear correction is exponentially suppressed as $N(\varphi_i,\pi_i)$ increases, provided the final Stage-III attractor has been
reached. Consequently,
\begin{align}
    \delta N
    =
    \frac{\delta\varphi_i+\delta\pi_i/3}
    {\sqrt{2\epsilon_1^{\rm III}}}
    +\mathcal O(e^{-3N(\varphi_i,\pi_i)}).
    \label{eq:stageIII-affine-ng}
\end{align}
Thus all higher-order nonlinear coefficients of the late-time mapping are exponentially suppressed. 
For most of the phenomenological models we have $N(\varphi_i,\pi_i)\sim\mathcal{O}(10)$, which guarantees that the local non-Gaussianity generated by superhorizon nonlinear evolution is negligible, compared to the intrinsic non-Gaussianity which we study below.

\subsection{Intrinsic bispectrum: An overview}
\label{subsec:intrinsic-transition}
Following \cite{Maldacena:2002vr}, we define the dimensional power spectrum and bispectrum by
\begin{align}
    \langle
        \mathcal R_{\bm k}\mathcal R_{\bm k'}
    \rangle
    &=
    (2\pi)^3\delta^{(3)}(\bm k+\bm k')
    P_{\mathcal R}(k),\label{eq:spectrum-definition-ng}
    \\
    \langle
        \mathcal R_{\bm k_1}
        \mathcal R_{\bm k_2}
        \mathcal R_{\bm k_3}
    \rangle
    &=
    (2\pi)^3
    \delta^{(3)}(\bm k_1+\bm k_2+\bm k_3)
    B_\mathcal{R}(k_1,k_2,k_3),
    \label{eq:bispectrum-definition-ng}
\end{align}
where $P_{\mathcal R}$ is the power spectrum, which is related to the dimensionless power spectrum $\mathcal{P}_{\mathcal{R}}$ by $P_{\mathcal R}(k)=2\pi^2\mathcal P_{\mathcal R}(k)/k^3$.

The bispectrum originates from the nonlinear interaction of the curvature perturbation. As we always have $\epsilon_1\ll1$ even during the transition, the operators carrying additional powers of $\epsilon_1$ remain suppressed. We evaluate the bispectrum after the modes have frozen on the final slow-roll attractor, where the contribution from the nonlinear field redefinition is slow-roll suppressed.
The complete cubic action and the treatment of field-redefinition and boundary contributions can be found in Refs.~\cite{Maldacena:2002vr,Motohashi:2023syh,Tada:2023rgp, Braglia:2024zsl,Kawaguchi:2024lsw}. In our model, the leading bulk interaction that can generate enhanced non-Gaussianity is therefore the term proportional to the rapid variation of $\epsilon_2$ \cite{Kristiano:2022maq,Motohashi:2023syh}:
\begin{align}
    S^{(3)}\supset
    \frac12
    \int dt\,d^3x\,
    a^3\epsilon_1\dot\epsilon_2\,
    \mathcal R^2\dot{\mathcal R}.
    \label{eq:feature-cubic-action}
\end{align}
In the spatially-flat gauge, the corresponding leading interaction is the inflaton self-interaction \cite{Maldacena:2002vr,Koyama:2010xj,Ballesteros:2024pbe},
\begin{align}
    S^{(3)} \supset -\frac16 \int dt\,d^3x\,a^3 V_{,\varphi\varphi\varphi}(\delta\varphi)^3.
    \label{eq:flat-cubic-action}
\end{align}
Here $\delta\varphi$ is the field perturbation on spatially-flat slices. At the leading order considered here, this interaction and Eq.~\eqref{eq:feature-cubic-action} give the same late-time bispectrum when the gauge transformation and boundary terms are treated consistently. In our piecewise-linear--quadratic potential, $V_{,\varphi\varphi\varphi}$ vanishes within each stage and is localized at the two junctions, making the origin of the transition-induced non-Gaussianity explicit. Throughout this paper, $B_{\mathcal R}$ and $f_{\rm NL}$ refer only to the contribution from Eq.~\eqref{eq:feature-cubic-action}, equivalently Eq.~\eqref{eq:flat-cubic-action} at the order considered here, rather than the full bispectrum and its associated nonlinearity parameter. In our model, the omitted contributions are suppressed by $\epsilon_1\ll1$ and give only small corrections to the result.

The interaction Hamiltonian at cubic order is the negative of the cubic interaction Lagrangian, with the perturbations evaluated in the interaction picture:
\begin{align}
    H_I(t)=-\frac12\int d^3x\,a^3\epsilon_1\dot\epsilon_2\,\hat{\mathcal R}^2\dot{\hat{\mathcal R}}.
\end{align}
At tree level the in-in expectation value is
\begin{align}
    \left\langle\prod_{i=1}^{3}\hat{\mathcal R}_{\bm k_i}(N_f)\right\rangle_c
    =-i\int_{-\infty(1-i0^+)}^{t_f}dt\,
    \left\langle\left[\prod_{i=1}^{3}\hat{\mathcal R}_{,\bm k_i}(N_f),H_I(t)\right]\right\rangle
    \label{eq:inin-main}
\end{align}
where the field operators on the right-hand side evolve according to the quadratic action.
For the model we considered here, the bispectrum defined in \eqref{eq:bispectrum-definition-ng} reduces to the two junctions,
\begin{align}
    {
    B_\mathcal{R}(k_1,k_2,k_3)
    =
    -2\,\operatorname{Im}
    \left\{
         \prod_{i=1}^{3}\mathcal R_{k_i}(N_f)
        \left[
            3H_0\eta a_+^3\pi_+^2  \prod_{j=1}^{3}\mathcal R_{k_j}^*(N_+)
            -
           \Big(+\rightarrow -\Big)
        \right]
    \right\}.
    }
    \label{eq:bispectrum-junction-ng}
\end{align}
We see that the background equations convert the bulk $\epsilon_{2,N}$ contribution exactly into the two jumps of $V_{,\varphi\varphi}$, so no numerical in-in time integration is required and the calculation is greatly simplified. The reduction of the in-in integral to the two junction contributions is derived explicitly in \autoref{subsec:intrinsic-junction-derivation}.

To characterize the scale and configuration dependence of the bispectrum, we generalize the constant local nonlinearity parameter to a momentum-dependent function \cite{Byrnes:2009pe,Passaglia:2018ixg},
\begin{align}
    f_{\rm NL}(k_1,k_2,k_3)\equiv\frac56\frac{B_{\mathcal R}(k_1,k_2,k_3)}{P_{\mathcal R}(k_1)P_{\mathcal R}(k_2)+P_{\mathcal R}(k_2)P_{\mathcal R}(k_3)+P_{\mathcal R}(k_3)P_{\mathcal R}(k_1)}.
    \label{eq:fnl-ng}
\end{align}
This normalization recovers the usual constant $f_{\rm NL}$ for the quadratic local ansatz at leading order, without requiring a scale-invariant power spectrum, but does not assume a local shape for a general bispectrum. This definition is valid for a general momentum configuration and will be used only as a normalized measure of the intrinsic bispectrum.

The Starobinsky limit is finite although the individual junction weights diverge as $\eta\to\infty$.  Since the two junctions coalesce, their divergent pieces cancel after expanding the second-junction mode product around $N_+$, yielding
\begin{align}
    B_{\mathcal R,\star}
    ={}&
    \frac{2a_+^3A_+(A_+-A_-)}{3H_0^3}
    \operatorname{Im}
    \Bigg\{
    \prod_{i=1}^{3}\mathcal R_{k_i}(N_f)
    \left[
    \left.
    \frac{d}{dN}
    \prod_{j=1}^{3}\mathcal R_{k_j}^*(N)
    \right|_{N_+}
    +
    3\frac{A_-}{A_+}
    \prod_{j=1}^{3}\mathcal R_{k_j}^*(N_+)
    \right]
    \Bigg\}.
    \label{eq:starobinsky-bispectrum-ng}
\end{align}
This reproduces the corrected general-triangle Starobinsky result of Ref.~\cite{Arroja:2012ae}; the coalescing-junction expansion is given in \autoref{subsec:intrinsic-star-limit}.

\subsection{Shape dependence and interpretation}
\label{subsec:intrinsic-shape-profiles}

\begin{figure}[t]
    \centering
    \includegraphics[width=.33\linewidth]{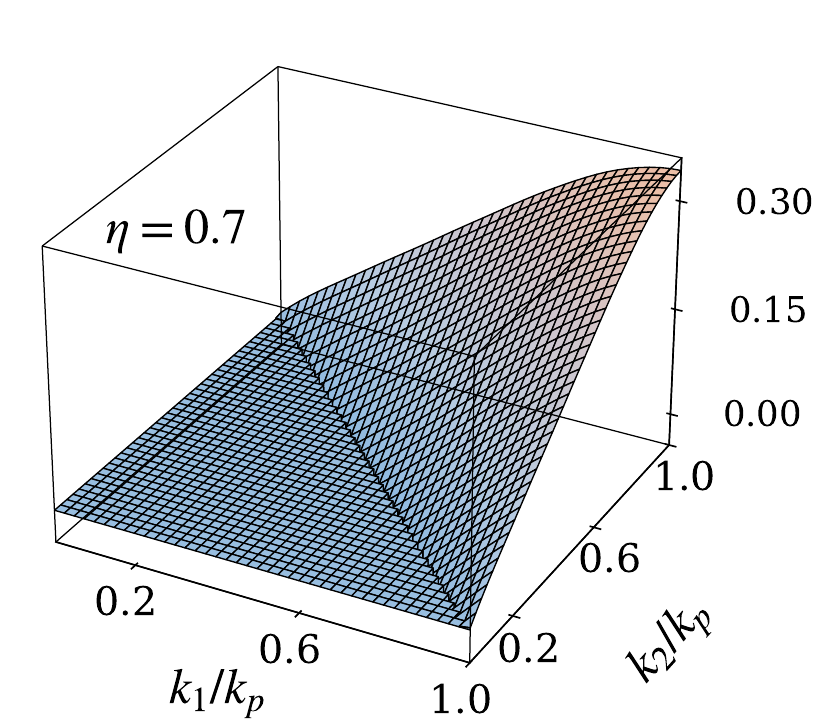}%
    \includegraphics[width=.33\linewidth]{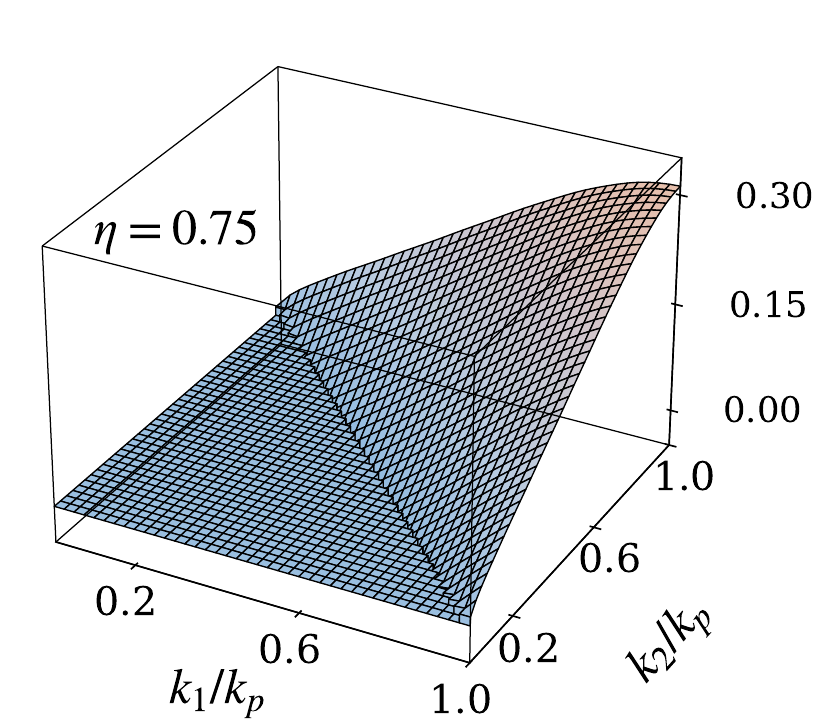}%
    \includegraphics[width=.33\linewidth]{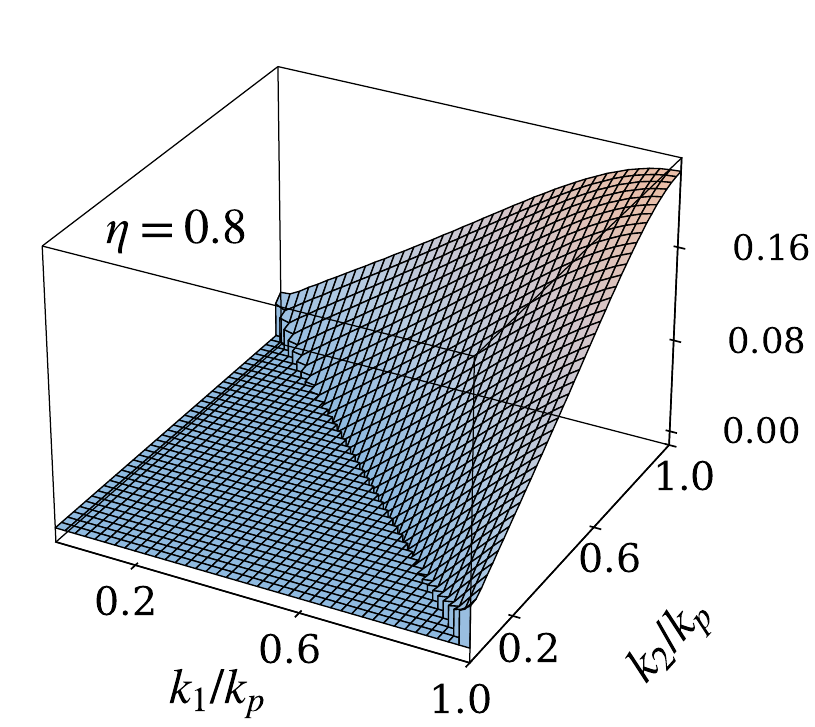}%
            \par\vspace{0mm} 
    \includegraphics[width=.33\linewidth]{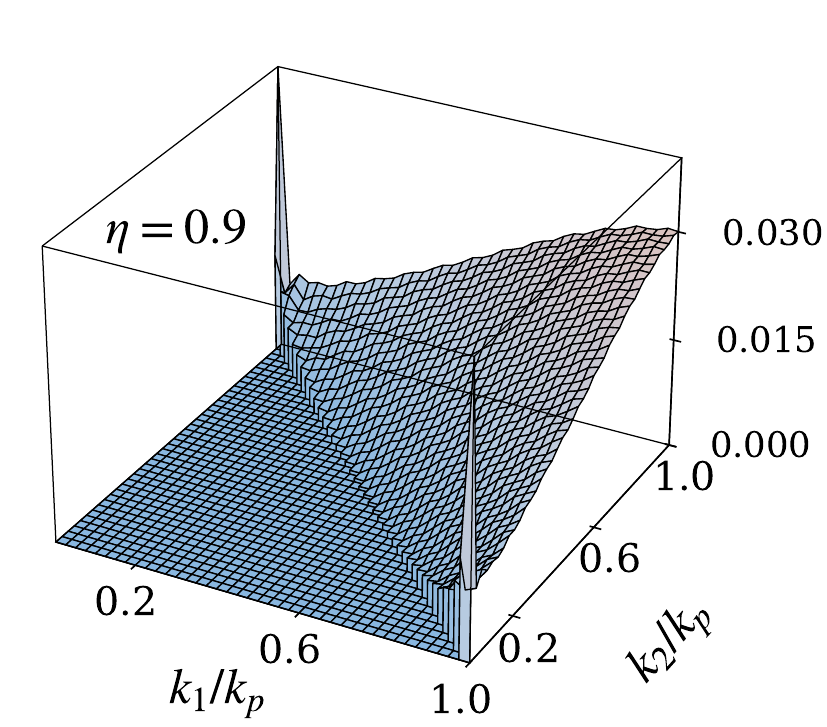}
    \includegraphics[width=.33\linewidth]{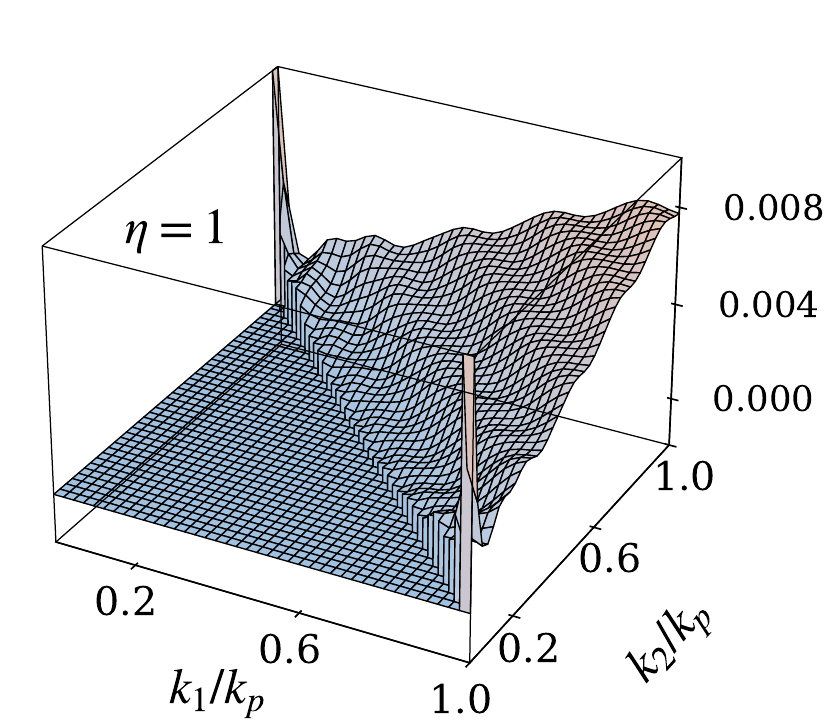}%
    \includegraphics[width=.33\linewidth]{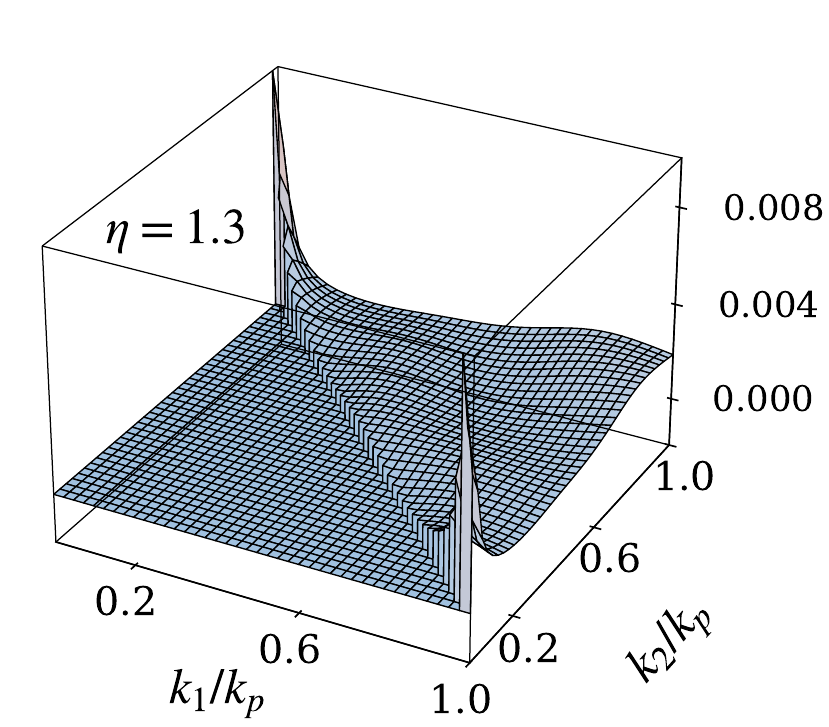}%
        \par\vspace{0mm} 
    \includegraphics[width=.33\linewidth]{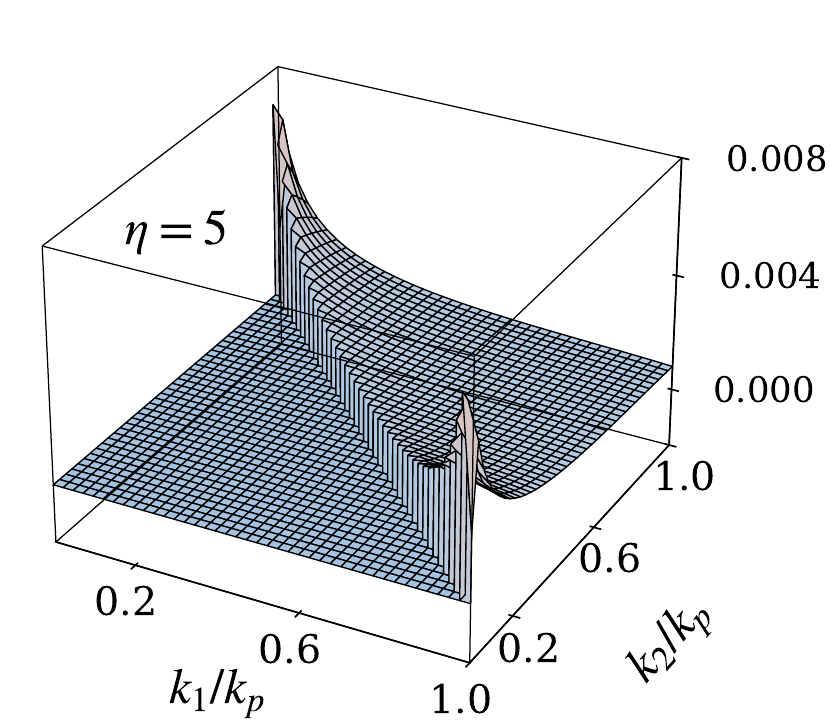}%
    \includegraphics[width=.33\linewidth]{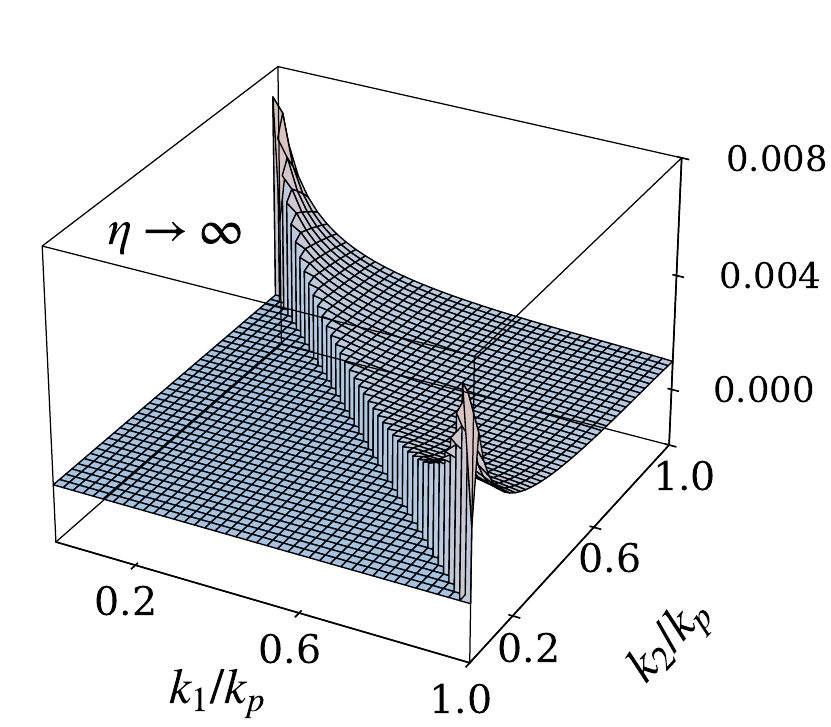}
    \caption{Triangle dependence of $f_{\rm NL}(k_1,k_2,k_p)$ at fixed $k_3=k_p$ for different $\eta$'s. Note that each panel has its own vertical scale. Physical triangles satisfy $k_1+k_2\geq k_p$.}
    \label{fig:fnl-shapes-3d}
\end{figure}

Within the first enhanced feature of the power spectrum, we take $k_p$ to be the first resolved local maximum as $k$ increases. To study the triangle dependence, we fix $k_3=k_p$ and plot $f_{\rm NL}(k_1,k_2,k_p)$ for representative values of $\eta$ in \autoref{fig:fnl-shapes-3d}. The scale dependence at fixed equilateral shape is discussed in \autoref{sec:amplitude} and shown in \autoref{fig:fnl-equilateral}.

From the figure we see a few interesting features. First, the overall amplitude, say $f_{\rm NL}(k_p,k_p,k_p)$, decreases from $\sim0.3$ to $10^{-3}$, as $\eta$ increases from $0.7$ to $\infty$. This is mainly because the inflaton crosses the second junction much more slowly at small $\eta$, enhancing the effective strength of the transition-induced potential self-interaction. Second, when $\eta$ is small (\textit{i.e.} $\eta\sim3/4$), the shape is equilateral-like which peaks at $k_1=k_2=k_p$, of which the origin will be discussed below in \autoref{sec:equilateral}. As $\eta$ increases to $\eta\sim1$, the shape displays complicated features with modulated oscillations, which come from the mode mixing with different phases in the bispectrum. Finally, as $\eta\gg1$, the features fade away and a plateau (\textit{i.e.} local-like shape) emerges with an amplitude of $f_\mathrm{NL}(k_1,k_2,k_3)\sim10^{-3}$, consistent with the Starobinsky model. We will quantify these shape similarities by using the inner product with the standard shape templates in \autoref{sec:innerproduct}. (See \autoref{fig:fnl-shape-correlations} for the results.) 

It is more convenient to go to the spatially-flat gauge to explain these features, where the dominant (intrinsic) non-Gaussianity originates from the $V_{,\varphi\varphi\varphi}\delta\varphi^3$ term, equivalent to Eq. \eqref{eq:feature-cubic-action}, \textit{i.e.} $\epsilon_1\dot\epsilon_2\mathcal R^2\dot{\mathcal R}$ on comoving slice. For $\eta\gg1$, the intermediate Stage II is very short and the model approaches the Starobinsky potential. The potential self-interaction $V_{,\varphi\varphi\varphi}\delta\varphi^3$ becomes pulse-like, giving a local-like non-Gaussianity near the first peak. As $\eta$ decreases, the intermediate stage when $\varphi$ is massive becomes longer, during which the long wavelength field fluctuation $\delta\varphi_{k_L}$ that is stretched out of the horizon in Stage I decays significantly on superhorizon scale, thereby suppressing squeezed configurations relative to equilateral ones, whose three modes exit the horizon at the same time.
Therefore the bispectrum displays an equilateral-like shape. We will explain in details below.

\subsubsection{Equilateral enhancement near $\eta=3/4$}\label{sec:equilateral}

Near $\eta=3/4$, Stage II lasts sufficiently long that the first-junction contribution is negligible for the peak modes, and the bispectrum is dominated by the second junction. Neglecting the small first-junction correction, the power-spectrum peak approximately satisfies
\begin{equation}
\operatorname{Re}\!\left(\mathcal R_{k_p,f}\mathcal R_{k_p,-}^{*}\right)\simeq0,
\qquad
\arg\!\left(\mathcal R_{k_p,f}\mathcal R_{k_p,-}^{*}\right)\simeq-\frac{\pi}{2}.
\label{eq:peak-phase-quadrature}
\end{equation}
At the equilateral configuration, the three mode products in Eq.~\eqref{eq:bispectrum-junction-ng} therefore have a total phase close to $-3\pi/2$, maximizing their positive sine factor. Moving a leg away from the peak can substantially reduce this factor: for $\eta=3/4$, the configuration $(0.1k_p,k_p,k_p)$ gives approximately $0.20$. This phase preference helps explain the equilateral-like profile, although its precise maximum also depends on the mode amplitudes and power-spectrum normalization.

The amplitude admits a simple estimate. At the second junction, the integrated potential interaction satisfies $\int dt\,V_{,\varphi\varphi\varphi}\simeq\Delta V_{,\varphi\varphi}/(H_0\pi_-)$, supplying an inverse crossing velocity. Meanwhile, converting the final field correlators to curvature correlators supplies one factor of the final slow-roll velocity in $B_{\mathcal R}/P_{\mathcal R}^2$. Keeping this velocity dependence and approximating the remaining dimensionless mode factor by unity gives
\begin{equation}
f_{\rm NL}(k_p,k_p,k_p)
\sim\frac56\eta\frac{\pi_{\rm III}}{\pi_-}
=\frac{5}{36}\eta h,
\qquad
h\equiv6\frac{\pi_{\rm III}}{\pi_-}>0,
\qquad
\pi_{\rm III}=-\frac{A_-}{V_0}.
\label{eq:critical-fnl-estimate}
\end{equation}
The same ratio of the final slow-roll speed to the crossing speed appears in Eq.~(2.26) of Ref.~\cite{Cai:2018dkf} for modes already outside the horizon during the transition. Here this ratio controls the estimate of the intrinsic equilateral amplitude at the peak, even though $V_{,\varphi}$ is continuous at the junction.

At $\eta=3/4$, the background solution gives
\begin{equation}
\frac{\pi_{\rm III}}{\pi_-}
=\frac{1+\frac34N_-}{1+\frac32N_-}
\longrightarrow\frac12
\qquad (N_-\gg1).
\label{eq:critical-velocity-ratio}
\end{equation}
Thus the field reaches the second junction with approximately twice its final slow-roll speed, giving the rough estimate $f_{\rm NL}\sim5/16$, close to the numerical result of $f_{\rm NL}\sim0.31$. 
As $\eta$ increases, Stage II becomes shorter and less deceleration occurs before the second junction; the smaller velocity ratio suppresses this contribution, until both junctions must be included in approaching the Starobinsky limit.

\subsubsection{Local-like profiles at large $\eta$}\label{sec:lllargeeta}

The typical peak-scale amplitude is smaller in the Starobinsky limit than near $\eta=3/4$. At large $\eta$, $f_{\rm NL}(k_1,k_2,k_p)$ becomes nearly constant over much of the triangle domain away from the two squeezed corners, approaching the Starobinsky profile given by Eq.~\eqref{eq:starobinsky-bispectrum-ng} \cite{Martin:2011sn,Arroja:2012ae}. 
This local-like profile is still generated by contact interaction at the transition(s), rather than by nonlinear superhorizon evolution. The squeezed-corner enhancements is caused by the spectral dip in the denominator of Eq.~\eqref{eq:fnl-ng}, which should be excluded in our analysis of bispectral shape.

\begin{figure}[tbp]
    \centering
    \includegraphics[width=.88\linewidth]{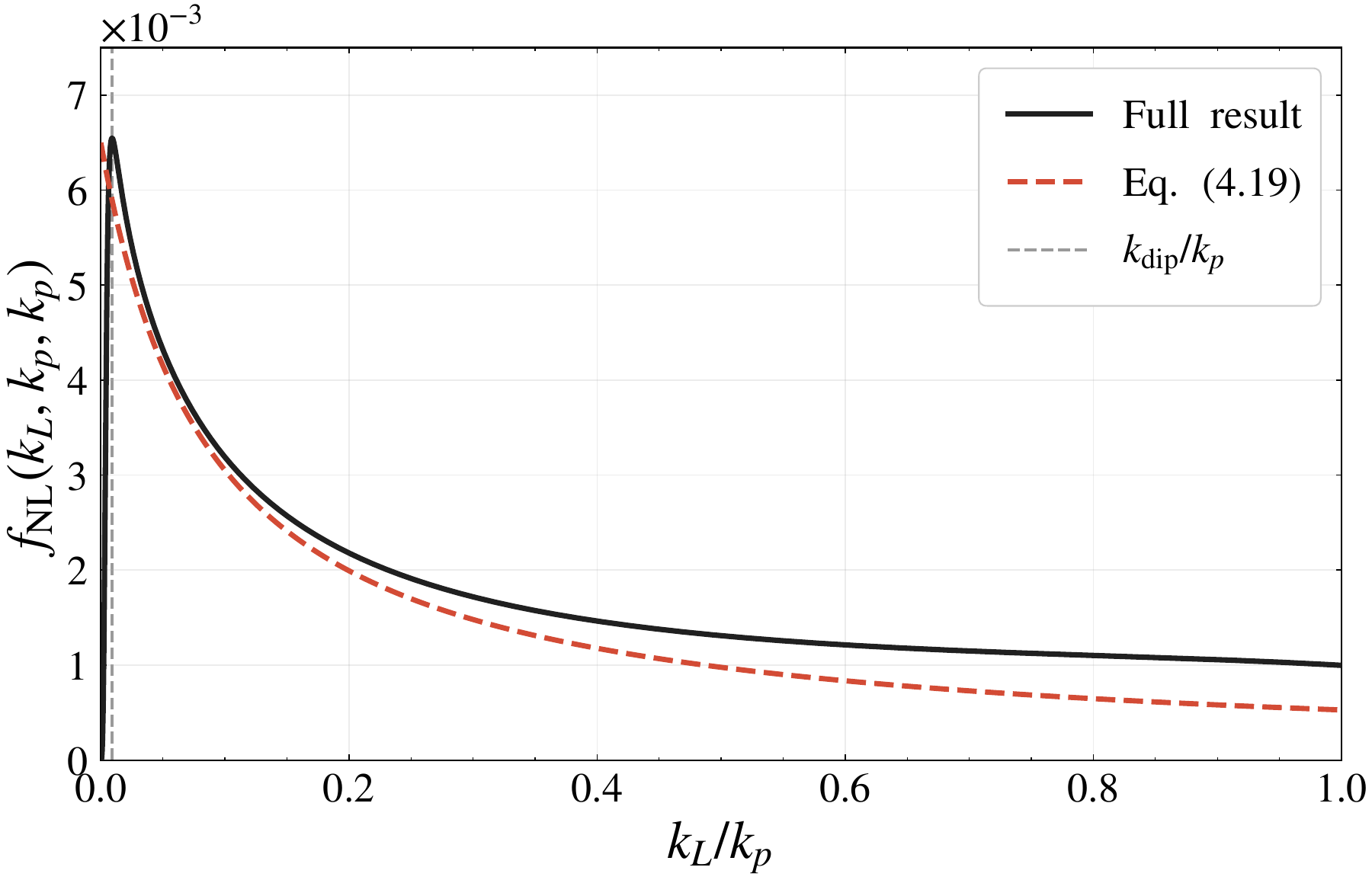}
    \caption{Starobinsky $f_{\rm NL}(k_L,k_p,k_p)$ from the full junction expression (black) and Eq.~\eqref{eq:star-Lambda-approx-main} (red dashed). The vertical line marks the power-spectrum dip.}
    \label{fig:star-fnl-exact-analytic}
\end{figure}

To estimate the amplitude of the constant $f_\mathrm{NL}$ value and the leading-order $k$ dependence, we study the isosceles configuration $(k_L,k_p,k_p)$ in the Starobinsky model, \text{i.e.} the cross-section of the $f_\mathrm{NL}$ surface and the $k_2/k_p=1$ plane in the last panel of \autoref{fig:fnl-shapes-3d}, which is drawn in \autoref{fig:star-fnl-exact-analytic} together with an analytic approximation derived below. 

With the two short modes fixed at $k_p$, the bispectrum in the window $\Lambda^{-1/2}\ll k_L/k_0\ll1$ is given by (see \autoref{subsec:intrinsic-largeeta-limit})
\begin{align}
    k_p^{6}B_\mathcal{R}(k_L,k_p,k_p)
    \simeq
    \frac18
    \left(
        7\pi^2+15+\frac{9}{\pi^2}
    \right)
    \frac{H_0^4}{\sqrt{\epsilon_1^{\rm I}{\epsilon_1^{\rm III}}^3}}
    \simeq
    10.62\times
    \frac{H_0^4}{\sqrt{\epsilon_1^{\rm I}{\epsilon_1^{\rm III}}^3}}\left(1+\frac35\frac{k_L}{k_p}+\cdots\right),
    \label{eq:Bstar}
\end{align}
where the dots are $\mathcal{O}\big((k_L/k_p)^2\big)$ terms and $k_0\equiv\lim_{\eta\to\infty}k_\pm$. We also know that the peak power spectrum can be estimated by \cite{Pi:2022zxs}
\begin{equation}
P_\mathcal{R}(k_p)\simeq2.612\times\frac{2\pi^2}{k_p^3}\mathcal{P}^\mathrm{UV}_\mathcal{R}=2.612\frac{H_0^2}{4\epsilon_1^{\rm III}k_p^3}.
\end{equation}
Here $\mathcal P_{\mathcal R}^{\rm UV}
\equiv H_0^2/(8\pi^2\epsilon_1^{\rm III})$ and
$\mathcal P_{\mathcal R}^{\rm IR}
\equiv H_0^2/(8\pi^2\epsilon_1^{\rm I})$
denote the ultraviolet and infrared plateaus of the
dimensionless curvature power spectrum, respectively.
In the gradient-dominated regime, $k_\mathrm{dip}<k_L<k_0$, the power spectrum is
\begin{equation}
\frac{P_{\mathcal{R}}(k_L)}{P_{\mathcal{R}}(k_p)}
\simeq
\left(\frac{k_p}{k_L}\right)^3
\frac{\mathcal P_{\mathcal{R}}(k_L)}{2.61\,\mathcal P_{\mathcal{R}}^{\rm UV}}
\simeq
\frac4{25\times2.61}
\left(\frac{k_p}{k_L}\right)^3
\left(\frac{k_L}{k_0}\right)^4
\simeq
\frac{4\pi^4}{25\times2.61}\frac{k_L}{k_p}
\simeq5.97\,\frac{k_L}{k_p}.
\end{equation}
The second equality comes from the large $\Lambda$ limit of the transfer function \eqref{eq:Tstar-bispectrum-app} (See also \cite{Leach:2001zf,Pi:2022zxs}.), while in the third equality we use $k_p\approx\pi k_0$. Therefore, the nonlinear function $f_\mathrm{NL}$ in this configuration is 
\begin{align}
 f_{\rm NL}(k_L,k_p,k_p)
 =\frac{5B_\mathcal{R}(k_L,k_p,k_p)}{6P_{\mathcal{R}}(k_p)^2\big(1+2P_{\mathcal{R}}(k_L)/P_{\mathcal{R}}(k_p)\big)}
 \simeq\frac{20.75}{\Lambda}\frac{1+(3/5)k_L/k_p}{1+11.9k_L/k_p}
 \simeq\frac{6.5\times10^{-3}}{1+11.3\,k_L/k_p}.
  \label{eq:star-Lambda-approx-main}
\end{align}
The prefactor sets the leading squeezed amplitude, $f_{\rm NL}^{\rm loc}\simeq20/\Lambda$. As shown in \autoref{fig:star-fnl-exact-analytic}, the last expression in Eq.~\eqref{eq:star-Lambda-approx-main} differs from the exact leading result by about $4$--$14\%$ over $0.01\lesssim k_L/k_p\lesssim0.3$. The approximation breaks down at the dip and in the strict soft limit. Extrapolating the last expression in Eq.~\eqref{eq:star-Lambda-approx-main} to $k_L=k_p$ retains the $1/\Lambda$ scaling but underestimates the equilateral amplitude by about 50\% for our benchmark. Evaluating Eq.~\eqref{eq:starobinsky-bispectrum-ng} directly at $k_1=k_2=k_3=k_p$ and using Eq.~\eqref{eq:fnl-ng}, we obtain $f_{\rm NL}(k_p,k_p,k_p)\simeq3.15/\Lambda$ for $\Lambda\gg1$.

Thus the intrinsic bispectrum in the Starobinsky model has a local-like profile near the enhanced first peak, with a characteristic equilateral amplitude of $f_{\rm NL}\simeq3/\Lambda$.
Such an $f_\mathrm{NL}$ originates in the time shift of the junction point and the spectral peak: The junction interaction supplies the factor ${\epsilon_1^{\rm I}}^{-1/2}$, while converting the three field perturbations into the final curvature perturbations supplies ${\epsilon_1^{\rm III}}^{-3/2}$; normalization by $P_{\mathcal{R}}(k_p)^2\propto{\epsilon_1^{\rm III}}^{-2}$ therefore gives $f_{\rm NL}\propto\sqrt{{\epsilon_1^{\rm III}}/{\epsilon_1^{\rm I}}}=\Lambda^{-1}$. For our benchmark, $f_{\rm NL}\sim10^{-3}$ implies that this intrinsic bispectrum is expected to have little effect on estimates of the PBH abundance or the scalar-induced gravitational-wave spectrum.

\subsubsection{Comparison with standard shape templates}\label{sec:innerproduct}

\begin{figure}[t]
    \centering
    \includegraphics[width=0.90\linewidth]{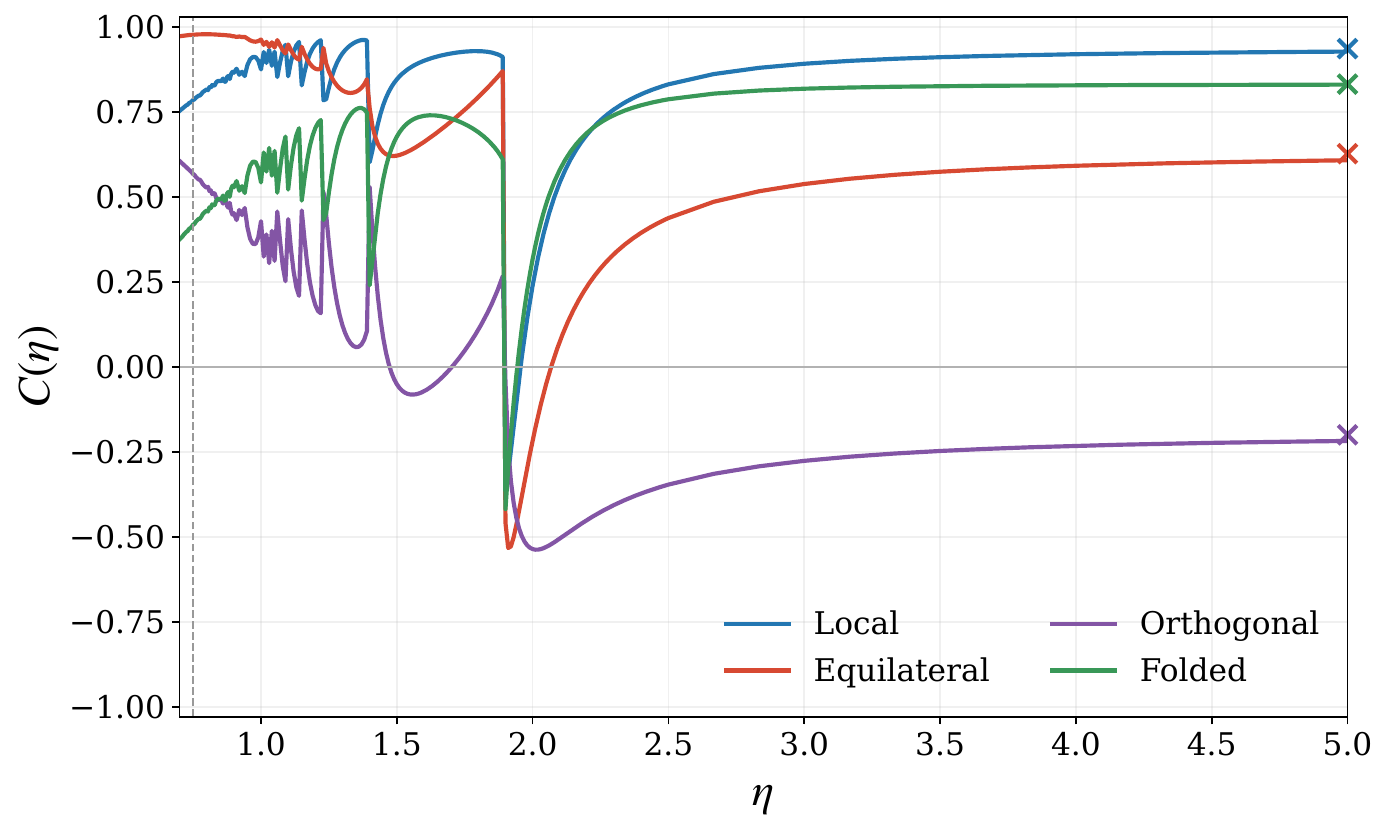}
    \caption{Correlations of $f_{\rm NL}$ profile at the first peak $k_p$ with the four templates. The vertical line marks $\eta=3/4$. Crosses at the right edge give the Starobinsky limit.}
    \label{fig:fnl-shape-correlations}
\end{figure}

To quantify the profiles, we calculate their inner product with the standard local, equilateral, orthogonal, and folded templates \cite{Fergusson:2008ra,Chen:2010xka,Senatore:2009gt}. After converting the scale-invariant templates to the $f_{\rm NL}$ normalization of Eq.~\eqref{eq:fnl-ng}, the templates are
\begin{align}
 T_{\rm loc}(x,y)&=1,\nonumber\\
 T_{\rm eq}(x,y)&=\frac{3(x+y-1)(x+1-y)(y+1-x)}{1+x^3+y^3},\nonumber\\
 T_{\rm orth}(x,y)&=\frac{9(x+y-1)(x+1-y)(y+1-x)-6xy}{1+x^3+y^3},\nonumber\\
 T_{\rm fold}(x,y)&=\frac{3xy-3(x+y-1)(x+1-y)(y+1-x)}{1+x^3+y^3},
 \label{eq:geometric-fnl-templates}
\end{align}
where $x=k_1/k_p$ and $y=k_2/k_p$. 
For each template we calculate the weighted correlators
\begin{align}
 C_i(\eta)=
 \frac{\displaystyle\int\!\!\int
 \frac{f_{\rm NL}(xk_p,yk_p,k_p)T_i(x,y)}{1+x+y}\,dx\,dy}
 {\displaystyle\left[\int\!\!\int
 \frac{[f_{\rm NL}(xk_p,yk_p,k_p)]^2}{1+x+y}\,dx\,dy\right]^{1/2}
 \left[\int\!\!\int\frac{T_i(x,y)^2}{1+x+y}\,dx\,dy\right]^{1/2}},
 \label{eq:geometric-profile-correlation}
\end{align}
where the integrals cover $0.01\leq x,y\leq1$, $x+y\geq1$ to avoid the contamination from the spectral dip, and $1/(1+x+y)$ is the weight following the choice used in primordial shape correlations \cite{Fergusson:2008ra}. 
\autoref{fig:fnl-shape-correlations} shows the correlation with each template separately, since the four templates are not mutually orthogonal.

We see that the equilateral and local correlations are approximately $(0.98,0.79)$ at $\eta=0.75$; $(0.61,0.93)$ at $\eta=5$; and $(0.63,0.94)$ in the Starobinsky limit. Although the evolution is not monotonic, we can see that the bispectrum is equilateral-like at $\eta\lesssim1$, and is local-like for $\eta\gtrsim3$. Restricting the Starobinsky comparison to $k_{1,2}\geq0.3k_p$ gives a local correlation of about $0.99$, confirming that most departures from flatness lie towards the spectral dip.

\begin{figure}[t]
    \centering
    \includegraphics[width=0.88\linewidth]{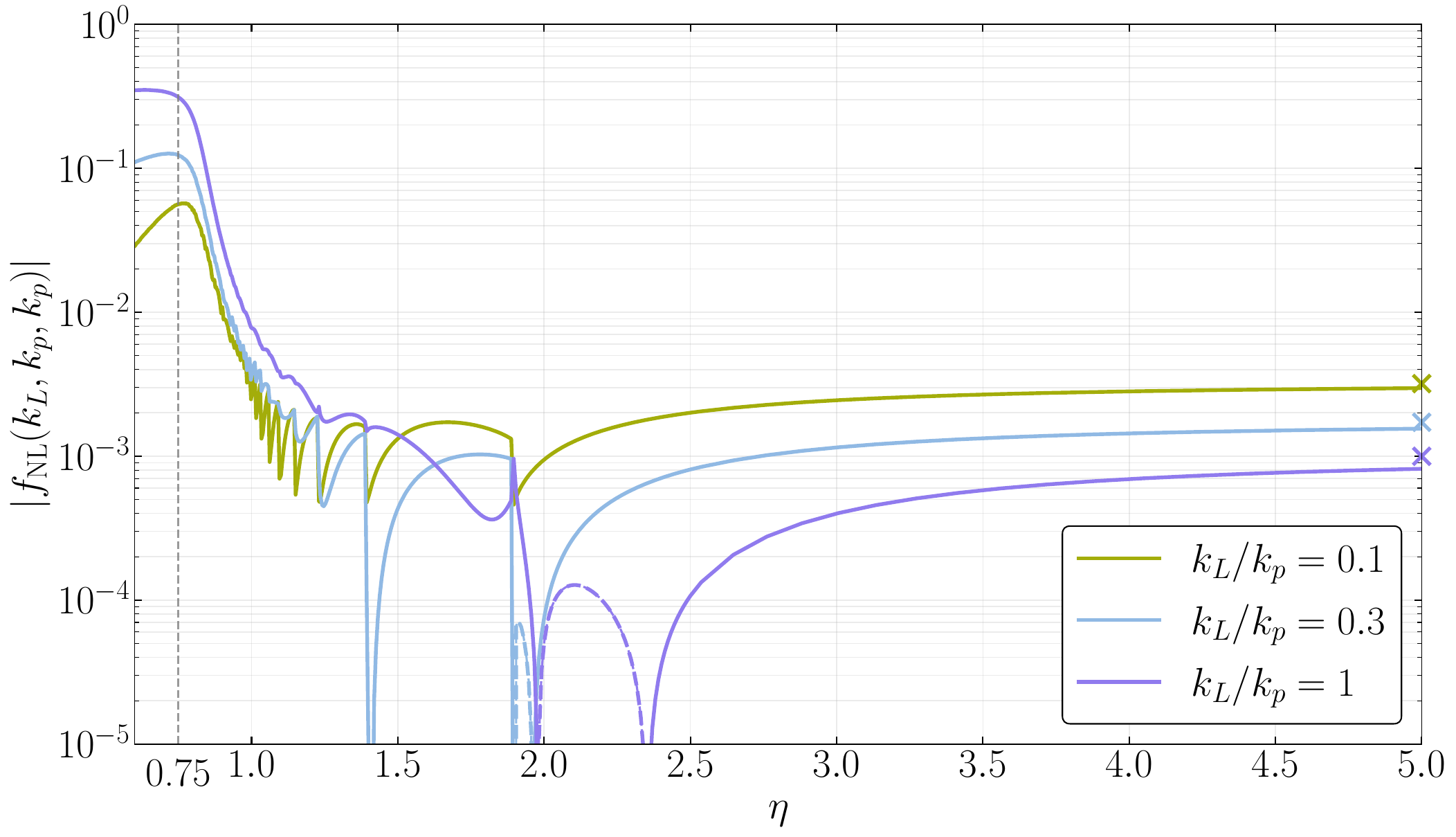}
        \caption{$|f_{\rm NL}(k_L,k_p,k_p)|$ versus $\eta$ at fixed $k_L/k_p$. Solid and dashed segments indicate positive and negative values, respectively. Crosses at the right edge give the Starobinsky limit.}
\label{fig:fnl-eta}
\end{figure}

\subsection{Amplitude dependence on $\eta$}\label{sec:amplitude}
In this subsection, we study the overall amplitude, \textit{i.e.} $f_{\rm NL}(k_L,k_p,k_p)$, as a function of $\eta$ at fixed $k_L/k_p$. It is shown in \autoref{fig:fnl-eta} for a fixed $\Lambda$. The equilateral amplitude decreases from
$\mathcal O(10^{-1})$ near $\eta=3/4$ to $\mathcal O(\Lambda^{-1})$
in the Starobinsky limit, as we have shown before. The former follows from the reduced crossing
velocity at the second junction, as estimated in
Eqs.~\eqref{eq:critical-fnl-estimate} and
\eqref{eq:critical-velocity-ratio}. In the sharp limit, the two junctions
coalesce and give $f_{\rm NL}(k_p,k_p,k_p)\sim3/\Lambda$, as obtained
in \autoref{sec:lllargeeta}. 

In the intermediate regime with $\eta\sim1$, the non-monotonic evolution arises from interference between the two junction contributions, whose cancellation can produce zeros in $f_{\rm NL}$. The sawtooth-like features arise from switching
between nearby local maxima within the first
enhanced peak.

\begin{figure}[t]
    \centering
    \includegraphics[width=0.90\linewidth]{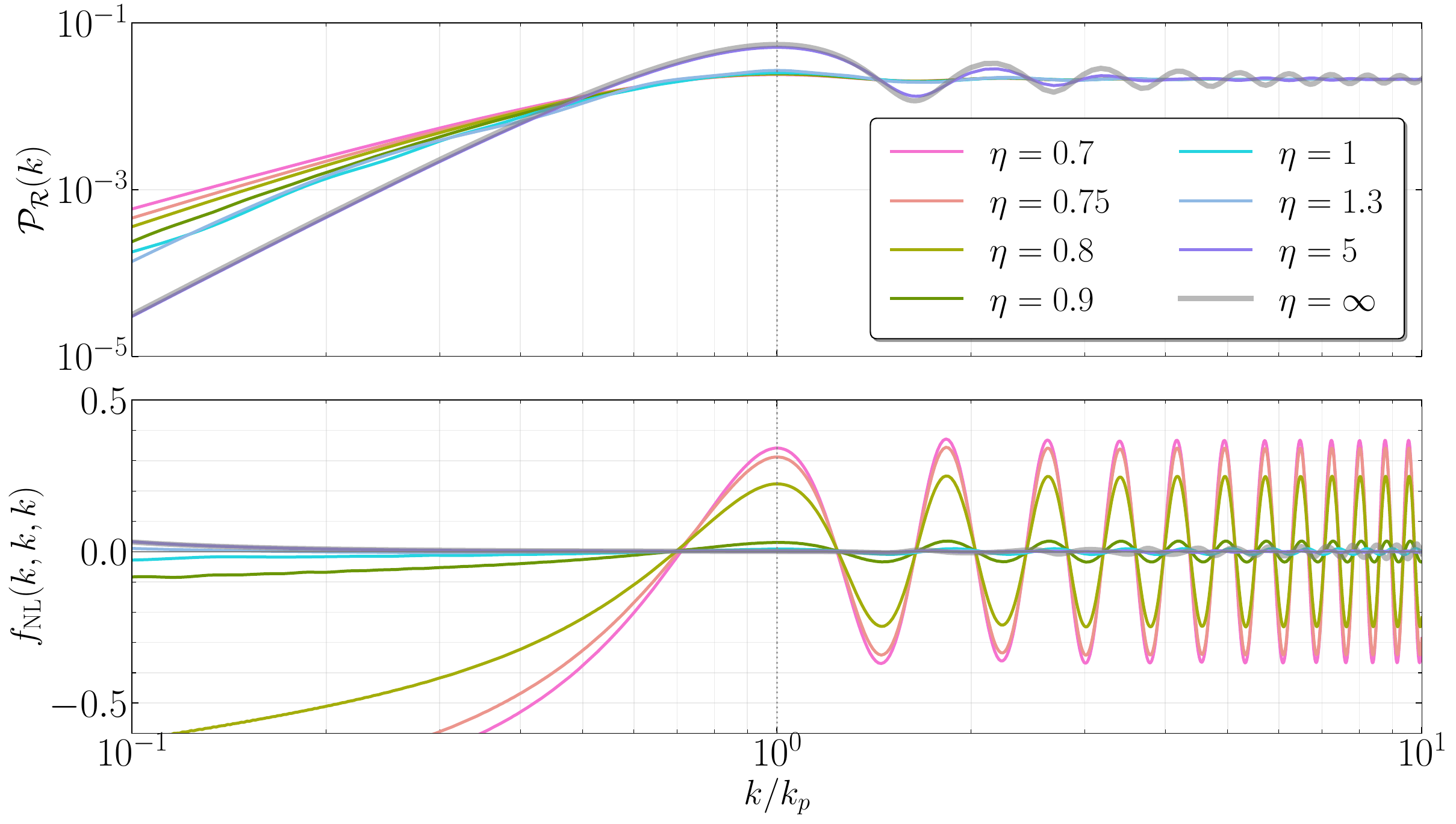}
\caption{Curvature power spectrum (upper) and equilateral $f_{\rm NL}(k,k,k)$ (lower). The vertical line marks the first power-spectrum peak $k_p$ for each $\eta$.}
    \label{fig:fnl-equilateral}
\end{figure}

\autoref{fig:fnl-equilateral} shows the equilateral $f_{\rm NL}(k,k,k)$ in the lower panel and the power spectrum $\mathcal{P}_{\mathcal R}(k)$ in the upper panel for comparison. Near $\eta=3/4$, the equilateral $f_{\rm NL}$ peaks close to the first power-spectrum peak at $k_p$. At larger $k$, the two oscillations have different periods. For a sharp transition at conformal time $\tau_j$, interference between positive- and negative-frequency modes gives the power-spectrum oscillations a phase $2k\tau_j$ \cite{Pi:2022zxs}, while the phases of the three mode functions at the cubic vertex add up to $3k\tau_j$ in the equilateral bispectrum \cite{Arroja:2012ae}. Thus, when one transition dominates, the equilateral bispectrum oscillates three times for every two oscillations of the power spectrum. Smoothing the transition suppresses the high-frequency oscillations \cite{Martin:2014kja}.

\section{Conclusion}
\label{sec:conclusion}

We studied a rounded Starobinsky potential in which a convex quadratic segment joins two linear branches with continuous $V$ and $V_{,\varphi}$. This construction connects two questions: how rounding a sharp potential feature modifies the primordial perturbations, and what happens in the complex-root regime left unexplored in the original logarithmic-duality analysis. In the constant-$H$ approximation, we obtain analytic solutions for both the background $\varphi$ and the linear curvature perturbation $\mathcal{R}$ by solving the Klein-Gordon equation and the Mukhanov-Sasaki equation with appropriate boundary conditions for the three stages. As $\eta_V\to\infty$ with the two linear slopes held fixed, the quadratic segment shrinks to zero width and the Starobinsky model is recovered.

The enhanced power spectrum exhibits a competition between two growth laws with distinct origins. The $k^3$ envelope is inherited from the imaginary-order Hankel modes crossing the Hubble radius during the quadratic stage, whereas the $k^4$ growth comes from the amplified gradient correction to long-wavelength modes which are already superhorizon at the first junction. Increasing $\eta_V$ shortens the quadratic stage and thus narrows the $k^3$ window, eventually recovering the Starobinsky $k^4$ growth. The same parameter determines the sharpness of the transition, with sharper transitions producing larger-amplitude modulated oscillations.

Near the spectral peak, the dominant contribution is intrinsic non-Gaussianity generated by inflaton interactions during the transition period, while non-Gaussianity generated by superhorizon evolution is subdominant. We compute the leading bispectrum using the in-in formalism as a sum of two junction contributions, and recovered the Starobinsky result when the junctions coalesce. 
Near $\eta_V=3/4$, the bispectrum is equilateral-like, and we estimate its peak amplitude as $f_{\rm NL}(k_p,k_p,k_p)\sim(5/6)\eta_V\,\pi_{\rm III}/\pi_-$. At $\eta_V=3/4$, a sufficiently long quadratic stage gives a crossing speed about twice the final slow-roll speed, yielding $f_{\rm NL}\sim0.3$ in agreement with our benchmark. In the sharp Starobinsky limit, the profile becomes local-like and the equilateral amplitude falls to $f_{\rm NL}(k_p,k_p,k_p)\simeq3/\Lambda$ for $\Lambda\gg1$. Thus, rounding the Starobinsky potential changes both the power spectrum and the statistics of the curvature perturbation, providing an analytically tractable model for primordial black holes and scalar-induced gravitational waves.

Several assumptions can be relaxed. Allowing small quadratic corrections in the two linear branches would accommodate a realistic large-scale spectral tilt and additional superhorizon non-Gaussianity after the feature. Further smoothing the jumps in $V_{,\varphi\varphi}$ would introduce a short transition timescale and modify the far-ultraviolet oscillations \cite{Martin:2014kja,Cole:2022xqc,Cruces:2026qvl}; the junction approximation is expected to remain useful for modes that cannot resolve this timescale. A sufficiently late, adiabatic end of inflation preserves the frozen peak-scale correlators, while determining how far the enhanced ultraviolet plateau extends. 
Classical drift dominates over quantum diffusion throughout the transition provided $\Lambda\sqrt{\mathcal P_{\mathcal R}^{\rm IR}}<1$, a condition satisfied by our benchmark with $\Lambda\sqrt{\mathcal P_{\mathcal R}^{\rm IR}}\simeq0.15$.

Phenomenologically, varying $\eta_V$ changes the spectral shape even at fixed plateau amplitudes, potentially modifying both the PBH mass distribution and the induced gravitational-wave spectrum. Their smaller-mass and higher-frequency ranges also depend on the duration of the final enhanced plateau. The bispectrum supplies complementary information about the transition and permits an assessment of leading non-Gaussian corrections to PBH statistics. A complete PBH--SIGW comparison, however, requires the relevant rare-event statistics for PBHs and scalar four-point correlations for non-Gaussian SIGWs. Our analytic results provide a basis for this calculation and for testing when an effective local non-Gaussian description is adequate.

\acknowledgments
We thank Diederik Roest and Jinn-Ouk Gong for useful discussions. This work is supported by the National Key Research and Development Program of China Grant No. 2021YFC2203004, by JSPS KAKENHI grant No. JP24K00624, and by the National Natural Science Foundation of China (NSFC) Grants Nos. 12475066 and 12447101.


\clearpage
\appendix
\makeatletter
\renewcommand{\@seccntformat}[1]{%
  \ifcsname appendixprefix@#1\endcsname Appendix~\fi
  \csname the#1\endcsname\quad}
\expandafter\def\csname appendixprefix@section\endcsname{}
\makeatother

\section{Exact background solutions}
\label{app:background-solutions}

This appendix collects the exact solutions of the vacuum-dominated
background equation \eqref{eq:bg-approx} used in
\autoref{sec:background}.  We retain the notation introduced there and
define
\begin{align}
    \tilde{\varphi}\equiv\varphi-\varphi_0 .
\end{align}
The two junctions are at $N=N_+=0$ and $N=N_-$.

\subsection{Stages I and III}
Stage I starts on its linear-potential attractor.  For $N\le0$,
\begin{align}
    \varphi_{\rm I}(N)
    &=\varphi_+-\frac{A_+}{V_0}N,
    &
    \pi_{\rm I}(N)
    &=-\frac{A_+}{V_0},
    \label{eq:bg-I}
\end{align}
so that
\begin{align}
    \epsilon_1(N)
    &=\epsilon_1^{\rm I}
    =\frac{A_+^2}{2V_0^2},
    &
    \epsilon_2(N)
    &=0.
    \label{eq:slowroll-stage-I}
\end{align}

For finite $\eta$, Stage III starts at
$(\varphi_-,\pi_-)$ at $N=N_-$.  Defining
\begin{align}
    \Delta N\equiv N-N_-,
\end{align}
the exact solution is
\begin{align}
    \varphi_{\rm III}(N)
    &=
    \varphi_-
    -\frac{A_-}{V_0}\Delta N
    +\frac{\pi_-+A_-/V_0}{3}
    \left(1-e^{-3\Delta N}\right),
    \nonumber\\
    \pi_{\rm III}(N)
    &=
    -\frac{A_-}{V_0}+\left(\pi_-+\frac{A_-}{V_0}\right)e^{-3\Delta N}.
    \label{eq:bg-III}
\end{align}
The corresponding Hubble-flow parameters are
\begin{align}
    \epsilon_1(N)
    &=
    \epsilon_1^{\rm III}
    \left[
        1-\frac{\pi_-V_0+A_-}{A_-}e^{-3\Delta N}
    \right]^2,
    \nonumber\\
    \epsilon_2(N)
    &=
    \frac{
        6(\pi_-V_0+A_-)e^{-3\Delta N}
    }{
        A_--(\pi_-V_0+A_-)e^{-3\Delta N}
    },
    \label{eq:slowroll-stage-III}
\end{align}
where $\epsilon_1^{\rm III}=A_-^2/(2V_0^2)$. At late times, $\pi\to-A_-/V_0$, $\epsilon_1\to\epsilon_1^{\rm III}$, and $\epsilon_2\to0$.

\subsection{Stage-II solution}

For finite $\eta>0$, define
\begin{align}
    \nu^2\equiv\frac94-3\eta,
\end{align}
with the same branch convention as in
Eq.~\eqref{eq:indices-general}. The entrance conditions in
Eq.~\eqref{eq:stage-II-oscillator} give
\begin{align}
    \tilde{\varphi}_{\rm II}(N)
    &=\frac{A_+}{\eta V_0}e^{-3N/2}
    \left[
        \cosh(\nu N)
        +\frac{\frac32-\eta}{\nu}\sinh(\nu N)
    \right],
    \nonumber\\
    \pi_{\rm II}(N)
    &=-\frac{A_+}{ V_0}e^{-3N/2}
    \left[
        \cosh(\nu N)
        +\frac{3}{2\nu}\sinh(\nu N)
    \right].
    \label{eq:bg-II-unified}
\end{align}
For $0<\eta<3/4$ this is the overdamped solution, while
$\nu=i\mu$ gives the underdamped solution by analytic continuation. At $\eta=3/4$, the regular $\nu\to0$ limit gives
\begin{align}
    \tilde{\varphi}_{\rm II}(N)
    &=\frac{A_+}{ V_0}e^{-3N/2}\left(\frac43+N\right),
    &
    \pi_{\rm II}(N)
    &=-\frac{A_+}{ V_0}e^{-3N/2}\left(1+\frac{3N}{2}\right).
    \label{eq:bg-II-critical}
\end{align}

The exit condition $\tilde\varphi(N_-)=A_-/(V_0\eta)$ determines $N_-$ as the first positive root on the branch with $\pi_{\rm II}<0$,
\begin{align}
    {
    \frac{A_-}{A_+}
    =e^{-3N_-/2}
    \left[
        \cosh(\nu N_-)
        +\frac{\frac32-\eta}{\nu}\sinh(\nu N_-)
    \right]
    }
    \label{eq:duration-unified}
\end{align}
The corresponding exit velocity is
\begin{align}
    {
    \pi_-
    =-\frac{A_+}{ V_0}e^{-3N_-/2}
    \left[
        \cosh(\nu N_-)
        +\frac{3}{2\nu}\sinh(\nu N_-)
    \right].
    }
    \label{eq:pi-minus-unified}
\end{align}

The Stage-II Hubble-flow parameters take a compact form after
introducing auxiliary angles.  For the overdamped regime
$0<\eta<3/4$, define $\theta_\nu$ by
\begin{align}
    \tanh\theta_\nu=\frac{2\nu}{3},
    \qquad
    \nu=\sqrt{\frac94-3\eta},
    \label{eq:app-overdamped-angle}
\end{align}
and Eq.~\eqref{eq:bg-II-unified} gives
\begin{align}
    \epsilon_1(N)
    &=
    \epsilon_1^{\rm I}\,
    e^{-3N}
    \left[
        \frac{\sinh(\nu N+\theta_\nu)}
             {\sinh\theta_\nu}
    \right]^2,
    \nonumber\\
    \epsilon_2(N)
    &=
    -3+2\nu\coth(\nu N+\theta_\nu).
    \label{eq:app-eps-overdamped}
\end{align}

For the underdamped regime $\eta>3/4$, write
$\nu=i\mu$, with $\mu=\sqrt{3\eta-9/4}$, and define
\begin{align}
    \tan\vartheta_\mu=\frac{2\mu}{3}.
    \label{eq:mu-theta}
\end{align}
We obtain
\begin{align}
    \epsilon_1(N)
    &=
    \epsilon_1^{\rm I}\,
    e^{-3N}
    \left[
        \frac{\sin(\mu N+\vartheta_\mu)}
             {\sin\vartheta_\mu}
    \right]^2,
    \nonumber\\
    \epsilon_2(N)
    &=
    -3+2\mu\cot(\mu N+\vartheta_\mu).
    \label{eq:app-eps-underdamped}
\end{align}

At the critical point $\eta=3/4$, the regular
$\nu\to0$ limit gives
\begin{align}
    \epsilon_1(N)
    &=
    \epsilon_1^{\rm I}\,
    e^{-3N}
    \left(1+\frac32N\right)^2,
    &
    \epsilon_2(N)
    &=
    -3+\frac{3}{1+\frac32N}.
    \label{eq:app-eps-critical}
\end{align}

\subsection{Starobinsky limit: $\eta\to\infty$}

Using $N_-\to0$, $\varphi_-\to\varphi_+$, and
$\pi_-\to-A_+/V_0$ in Eq.~\eqref{eq:bg-III}, the post-transition solution
becomes
\begin{align}
    \varphi_{\star}(N)
    &=
    \varphi_+
    -\frac{A_-}{V_0}N
    -\frac{A_+-A_-}{3V_0}
    \left(
        1-e^{-3N}
    \right),
    \nonumber\\
    \pi_{\star}(N)
    &=
    -\frac{A_-}{V_0}-\frac{A_+-A_-}{V_0}e^{-3N}.
    \label{eq:starobinsky-background}
\end{align}
The corresponding Hubble-flow parameters are
\begin{align}
    \epsilon_1^\star(N)
    &=
    \epsilon_1^{\rm III}
    \left[
        1+
        \left(
            \frac{A_+}{A_-}-1
        \right)e^{-3N}
    \right]^2,
    \nonumber\\
    \epsilon_2^\star(N)
    &=
    -\frac{
        6
        \left(
            A_+/A_--1
        \right)e^{-3N}
    }{
        1+
        \left(
            A_+/A_--1
        \right)e^{-3N}
    }.
    \label{eq:starobinsky-slowroll}
\end{align}
Thus $\pi_{\star}(0)=-A_+/V_0$, while
$\pi_{\star}\to-A_-/V_0$ at late times, making explicit the transient
relaxation that survives the $N_-\to0$ limit.


\section{Hankel matching coefficients}
\label{app:coefficients}

In this appendix we give the explicit matching coefficients used in the analytic power spectrum.  We define
\begin{align}
    q\equiv-k\tau=\frac{k}{aH_0},
    \qquad
    G_\nu^{(r)}(q)\equiv\sqrt{q}\,H_\nu^{(r)}(q),
    \qquad
    r=1,2,
    \label{eq:Gdef}
\end{align}
where $H_\nu^{(1)}$ and $H_\nu^{(2)}$ are Hankel functions of the first and second kinds.  Since
\begin{align}
    q_{,N}=-q,
\end{align}
we further define
\begin{align}
    D_\nu^{(r)}(q)
    \equiv
    \frac{dG_\nu^{(r)}}{dN}
    =
    -q\frac{dG_\nu^{(r)}}{dq}.
    \label{eq:Ddef-short}
\end{align}
Using the Hankel recurrence relation,
\begin{align}
    {
    D_\nu^{(r)}(q)
    =
    -\frac{\sqrt q}{2}
    \left[
        H_\nu^{(r)}(q)
        +qH_{\nu-1}^{(r)}(q)
        -qH_{\nu+1}^{(r)}(q)
    \right].
    }
    \label{eq:Ddef}
\end{align}
Their Wronskian is
\begin{align}
    G_\nu^{(1)}D_\nu^{(2)}
    -
    G_\nu^{(2)}D_\nu^{(1)}
    =
    \frac{4 i q}{\pi}.
    \label{eq:Wronskian}
\end{align}
At the two junctions,
\begin{align}
    q_+
    \equiv\frac{k}{k_+},
    \qquad
    q_-
    \equiv\frac{k}{k_-}
    =
    q_+e^{-N_-},
    \label{eq:qpm}
\end{align}
where $k_\pm=a_\pm H_0$.

In each stage we write
\begin{align}
    u_k^{(j)}
    =
    C_{\rm BD}
    \left[
        A_j(k)G_{\nu_j}^{(1)}(q)
        +
        B_j(k)G_{\nu_j}^{(2)}(q)
    \right],
    \qquad j\in\{{\rm I},{\rm II},{\rm III}\},
    \label{eq:mode-basis}
\end{align}
with
\begin{align}
    \nu_\mathrm{I}=\nu_\mathrm{III}=\frac32,
    \qquad
    \nu_\mathrm{II}=\nu .
\end{align}
where $\nu$ is defined in Eq.~\eqref{eq:indices-general}.  Thus the same transfer formulas cover the real-index, critical, and imaginary-index Stage-II regimes. At the critical point $\eta=3/4$, one has $\nu=0$.  The Hankel basis remains regular, while its small-$q$ limit is spanned by
\begin{align}
    \sqrt q,
    \qquad
    \sqrt q\,\ln q ,
\end{align}
up to constant factors. The critical solution therefore follows
continuously from the same matching formulas and carries only
logarithmic corrections to the $k^3$ envelope.

The common Bunch--Davies normalization is
\begin{align}
    C_{\rm BD}
    =
    \frac{\sqrt{\pi}}{2\sqrt{k}}
    \exp\left[
        \frac{i\pi}{4}(2\nu_\mathrm{I}+1)
    \right],
\end{align}
and the Stage-I Bunch--Davies initial condition corresponds to
\begin{align}
    A_{\rm I}=1,
    \qquad
    B_{\rm I}=0.
    \label{eq:A1B1}
\end{align}

Because the potential is $C^1$, both $V$ and $V_{,\varphi}$ are
continuous at the junctions. Together with the continuity of
$\varphi$ and $\pi$, the background equation implies that
$\pi_{,N}$, and hence $z=a\sqrt{2\epsilon_1}$ and $z_{,N}$, are continuous.
The Mukhanov--Sasaki equation therefore contains no delta-function
source, and the matching conditions are
\begin{align}
    [u_k]_\pm=0,
    \qquad
    [u_{k,N}]_\pm=0.
    \label{eq:u-matching-app}
\end{align}
These are equivalent to the continuity of
$\mathcal R_k$ and $\mathcal R_{k,N}$.

It is convenient to collect the two basis functions into
\begin{align}
    \mathbf c_j
    &\equiv
    \begin{pmatrix}
        A_j\\
        B_j
    \end{pmatrix},
    &
    \mathbf F_\nu(q)
    &\equiv
    \begin{pmatrix}
        G_\nu^{(1)}(q) & G_\nu^{(2)}(q)\\
        D_\nu^{(1)}(q) & D_\nu^{(2)}(q)
    \end{pmatrix}.
    \label{eq:Fdef}
\end{align}
Equation~\eqref{eq:Wronskian} gives
\begin{align}
    \mathbf F_\nu^{-1}(q)
    =
    \frac{\pi}{4iq}
    \begin{pmatrix}
        D_\nu^{(2)} & -G_\nu^{(2)}\\
        -D_\nu^{(1)} & G_\nu^{(1)}
    \end{pmatrix}.
    \label{eq:Finv}
\end{align}
The two matchings are therefore
\begin{align}
    \mathbf c_{\rm II}
    &=
    \mathbf F_\nu^{-1}(q_+)
    \mathbf F_{3/2}(q_+)\mathbf c_{\rm I},
    \\
    \mathbf c_{\rm III}
    &=
    \mathbf F_{3/2}^{-1}(q_-)
    \mathbf F_\nu(q_-)\mathbf c_{\rm II}.
\end{align}
Combining them,
\begin{align}
    {
    \mathbf c_{\rm III}
    =
    \mathbf F_{3/2}^{-1}(q_-)
    \mathbf F_\nu(q_-)
    \mathbf F_\nu^{-1}(q_+)
    \mathbf F_{3/2}(q_+)
    \begin{pmatrix}
        1\\
        0
    \end{pmatrix}.
    }
    \label{eq:full-transfer}
\end{align}
For later use, we record the corresponding coefficients explicitly. At the first junction,
\begin{align}
A_{\rm II}(k)
&=
\frac{\pi}{4iq_+}
\left[
D_\nu^{(2)}(q_+)G_{3/2}^{(1)}(q_+)
-
G_\nu^{(2)}(q_+)D_{3/2}^{(1)}(q_+)
\right],
\label{eq:A2}\\
B_{\rm II}(k)
&=
\frac{\pi}{4iq_+}
\left[
G_\nu^{(1)}(q_+)D_{3/2}^{(1)}(q_+)
-
D_\nu^{(1)}(q_+)G_{3/2}^{(1)}(q_+)
\right].
\label{eq:B2}
\end{align}
At the second junction,
\begin{align}
    A_{\rm III}(k)
    &=
    \frac{\pi}{4 i q_-}
    \Big\{
        D_{3/2}^{(2)}(q_-)
        \left[
            A_{\rm II}(k)G_{\nu}^{(1)}(q_-)
            +
            B_{\rm II}(k)G_{\nu}^{(2)}(q_-)
        \right]\nonumber
        \\
        &\qquad-
        G_{3/2}^{(2)}(q_-)
        \left[
            A_{\rm II}(k)D_{\nu}^{(1)}(q_-)
            +
            B_{\rm II}(k)D_{\nu}^{(2)}(q_-)
        \right]
    \Big\},
    \label{eq:A3}\\
B_{\rm III}(k)
    &=
    \frac{\pi}{4 i q_-}
    \Big\{
        G_{3/2}^{(1)}(q_-)
        \left[
            A_{\rm II}(k)D_{\nu}^{(1)}(q_-)
            +
            B_{\rm II}(k)D_{\nu}^{(2)}(q_-)
        \right]\nonumber
        \\
        &\qquad-
        D_{3/2}^{(1)}(q_-)
        \left[
            A_{\rm II}(k)G_{\nu}^{(1)}(q_-)
            +
            B_{\rm II}(k)G_{\nu}^{(2)}(q_-)
        \right]
    \Big\}.
    \label{eq:B3}
\end{align}
Equations~\eqref{eq:A2}--\eqref{eq:B3} are the coefficients used in Eq.~\eqref{eq:final-power}. Taking $q\to0$ in Stage III gives Eq.~\eqref{eq:final-power}. Hence the scale dependence is entirely encoded in $q_+$, $q_-=q_+e^{-N_-}$, and the Stage-II index $\nu$.


\subsection{Starobinsky limit of the transfer function}
\label{subsec:starobinsky-transfer-check}

We now take the correlated $\eta\to\infty$ limit of
Eq.~\eqref{eq:full-transfer}.  Define
\begin{align}
    \Lambda\equiv\frac{A_+}{A_-},
    \qquad
    \kappa\equiv\frac{k}{k_0},
    \qquad
    k_0\equiv
    \lim_{\eta\to\infty}k_\pm .
    \label{eq:star-transfer-definitions}
\end{align}
Using Eq.~\eqref{eq:starobinsky-background-limit},
\begin{align}
    N_-
    &=
    \frac{1-\Lambda^{-1}}{\eta}
    +\mathcal O(\eta^{-2}),
    &
    \mu^2
    &=
    3\eta-\frac94 ,
\end{align}
so that
\begin{align}
    q_\pm\to\kappa,
    \qquad
    \mu^2N_-\to3(1-\Lambda^{-1}).
    \label{eq:star-correlated-limit}
\end{align}
Thus the Stage-II interval shrinks while its imaginary Hankel order diverges, leaving a finite transfer.

\paragraph{Transfer-matrix limit.}
The Stage-II propagation matrix is
\begin{align}
    \mathbf T_{\rm II}
    \equiv
    \mathbf F_{i\mu}(q_-)
    \mathbf F_{i\mu}^{-1}(q_+).
\end{align}
The Bessel equation gives
\begin{align}
    \frac{d\mathbf F_{i\mu}}{dN}
    =
    \mathbf M_\mu(q)\mathbf F_{i\mu},
    \qquad
    \mathbf M_\mu(q)
    =
    \begin{pmatrix}
        0&1\\
        -Q(q)&-1
    \end{pmatrix},
    \qquad
    Q(q)=q^2+\mu^2+\frac14.
\end{align}
The Cayley--Hamilton relation
\begin{align}
    \mathbf M_\mu^2+\mathbf M_\mu+Q\mathbf I=0
\end{align}
implies that all terms beyond first order in the short Stage-II
evolution vanish in the correlated limit: $N_-^n\mathbf M_\mu^n\to0$ for $n\ge2$. Variations of $\mathbf M_\mu$ across the interval are likewise subleading, since $Q_{,N}=-2q^2$ contains no positive power of $\mu$. Therefore
\begin{align}
    \mathbf T_{\rm II}
    =\mathbf I+N_-\mathbf M_\mu(q_+)+o(1),
    \nonumber\\
    {
    \lim_{\eta\to\infty}\mathbf T_{\rm II}
    =
    \begin{pmatrix}
        1 & 0\\
        -3(1-\Lambda^{-1}) & 1
    \end{pmatrix}.
    }
    \label{eq:star-transfer-matrix-limit}
\end{align}

Substituting Eq.~\eqref{eq:star-transfer-matrix-limit} into
Eq.~\eqref{eq:full-transfer}, with $q_\pm\to\kappa$, gives
\begin{align}
    \begin{pmatrix}A_{\rm III}^\star\\ B_{\rm III}^\star\end{pmatrix}
    =
    \mathbf F_{3/2}^{-1}(\kappa)
    \begin{pmatrix}
        1 & 0\\
        -3(1-\Lambda^{-1}) & 1
    \end{pmatrix}
    \mathbf F_{3/2}(\kappa)
    \begin{pmatrix}1\\0\end{pmatrix}.
    \label{eq:star-c3-matrix}
\end{align}
Using
\begin{align}
    G_{3/2}^{(1)}(\kappa)
    &=-\sqrt{\frac{2}{\pi}}
    \left(1+\frac{i}{\kappa}\right)e^{i\kappa},
    &
    G_{3/2}^{(2)}(\kappa)
    &=-\sqrt{\frac{2}{\pi}}
    \left(1-\frac{i}{\kappa}\right)e^{-i\kappa},
\end{align}
one obtains
\begin{align}
    {
    \begin{aligned}
    A_{\rm III}^\star
    &=1-\frac{3i}{2}(1-\Lambda^{-1})
    \frac1\kappa\left(1+\frac1{\kappa^2}\right),
    \\
    B_{\rm III}^\star
    &=\frac{3i}{2}(1-\Lambda^{-1})
    \frac1\kappa\left(1+\frac{i}{\kappa}\right)^2e^{2i\kappa}.
    \end{aligned}
    }
    \label{eq:star-A3B3}
\end{align}
Thus the finite-width transfer reduces directly to the Starobinsky coefficients without imposing an independent sharp matching condition.

\paragraph{Comparison with the Starobinsky power spectrum.}

The late-time spectrum is
\begin{align}
    \mathcal P_{\mathcal R}(k)
    =
    \frac{H_0^2}
    {8\pi^2\epsilon_1^{\rm III}}
    \left|
        A_{\rm III}^\star-B_{\rm III}^\star
    \right|^2 .
\end{align}
Since
\begin{align}
    \mathcal P_{\mathcal R}^{\rm UV}
    =
    \Lambda^2
    \mathcal P_{\mathcal R}^{\rm IR},
\end{align}
Eq.~\eqref{eq:star-A3B3} gives
\begin{align}
    {
    \begin{aligned}
    \frac{\mathcal P_{\mathcal R}(\kappa)}
    {\mathcal P_{\mathcal R}^{\rm IR}}
    ={}&
    \frac{9(\Lambda-1)^2}{\kappa^6}
    \left(
        \sin\kappa-\kappa\cos\kappa
    \right)^4
    \\
    &+
    \left\{
        \Lambda
        +
        \frac{3(\Lambda-1)}{2\kappa^3}
        \left[
            (\kappa^2-1)\sin(2\kappa)
            +
            2\kappa\cos(2\kappa)
        \right]
    \right\}^2 .
    \end{aligned}
    }
    \label{eq:star-piwang14}
\end{align}
This is precisely Eq.~(14) of Ref.~\cite{Pi:2022zxs}. The finite-width Hankel solution therefore reproduces the Starobinsky spectrum in the correlated $\eta\to\infty$ limit.

\section{Analytic estimate of the peak position}
\label{app:peak-position}

We estimate the position $k_p$ of the first resolved local maximum within the first enhanced feature of the power spectrum. Define
\begin{align}
    x\equiv q_-=\frac{k}{k_-},
    \qquad
    y\equiv q_+=\frac{k}{k_+}=e^{N_-}x .
    \label{eq:peak-xy}
\end{align}
For later convenience, introduce the real Stage-III combinations
\begin{align}
    G_{3/2}^{J}(x)
    &\equiv
    \sqrt{x}\,J_{3/2}(x)
    =
    \sqrt{\frac{2}{\pi}}
    \left(
        \frac{\sin x}{x}-\cos x
    \right),
    \label{eq:peak-G}\\
    D_{3/2}^{J}(x)
    &\equiv
    -x\frac{dG_{3/2}^{J}(x)}{dx}
    =
    \sqrt{\frac{2}{\pi}}
    \left(
        -x\sin x-\cos x+\frac{\sin x}{x}
    \right).
    \label{eq:peak-J32}
\end{align}

For $y=q_+\gg1$, the first matching gives
\begin{align}
    A_{\rm II}(y)
    &=A_{\rm II}^{(0)}\,\alpha_{\rm II}(y),
    &
    B_{\rm II}(y)
    &=B_{\rm II}^{(0)}\,\beta_{\rm II}(y),
    \label{eq:peak-A2B2-normalized}
\end{align}
with
\begin{align}
    A_{\rm II}^{(0)}
    &=
    -\exp\left[
         i 
        \left(
            \frac{\pi\nu}{2}+\frac{\pi}{4}
        \right)
    \right],\nonumber
    \\
    B_{\rm II}^{(0)}
    &=
    -\exp\left[
        - i 
        \left(
            \frac{\pi\nu}{2}+\frac{\pi}{4}
        \right)
    \right].
    \label{eq:peak-A20B20}
\end{align}
The large-$y$ expansion gives
\begin{align}
    \alpha_{\rm II}(y)
    &=
    1+\frac{3 i \eta}{2y}
    -\frac{9\eta^2}{8y^2}
    +\mathcal O(y^{-3}),\nonumber
    \\
    \beta_{\rm II}(y)
    &=
    \frac{3\eta}{4y^2}e^{2 i y}
    +\mathcal O(y^{-3}).\label{eq:peak-alpha-beta}
\end{align}

Separating the positive- and negative-frequency Stage-II branches, we define
\begin{align}
    \mathcal T_{{\rm II}\to{\rm III}}^{(+)}(x)
    &\equiv
    A_{\rm II}^{(0)}
    \frac{\pi}{2 i x}
    \left[
        D_{3/2}^{J}(x)G_{\nu}^{(1)}(x)
        -
        G_{3/2}^{J}(x)D_{\nu}^{(1)}(x)
    \right],\label{eq:peak-transfer-pm}
    \\
    \mathcal T_{{\rm II}\to{\rm III}}^{(-)}(x)
    &\equiv
    B_{\rm II}^{(0)}
    \frac{\pi}{2 i x}
    \left[
        D_{3/2}^{J}(x)G_{\nu}^{(2)}(x)
        -
        G_{3/2}^{J}(x)D_{\nu}^{(2)}(x)
    \right].
\end{align}
The late-time amplitude is then
\begin{align}
    A_{\rm III}-B_{\rm III}
    =
    \alpha_{\rm II}(y)\mathcal T_{{\rm II}\to{\rm III}}^{(+)}(x)
    +
    \beta_{\rm II}(y)\mathcal T_{{\rm II}\to{\rm III}}^{(-)}(x).
    \label{eq:peak-transfer-total}
\end{align}

At leading order, $\alpha_{\rm II}\to1$ and $\beta_{\rm II}\to0$, so that
\begin{align}
    \frac{\mathcal P_{\mathcal R}}
         {\mathcal P_{\mathcal R}^{\rm UV}}
    \simeq \mathcal F_0(x),
    \qquad
    \mathcal F_0(x)
    \equiv
    \left|\mathcal T_{{\rm II}\to{\rm III}}^{(+)}(x)\right|^2 .
    \label{eq:peak-F0}
\end{align}
Using the Bessel equation,
\begin{align}
    \frac{d\mathcal T_{{\rm II}\to{\rm III}}^{(+)}(x)}{dx}
    =
    -\frac{3\pi\eta A_{\rm II}^{(0)}}{2 i x^2}
    G_{3/2}^{J}(x)G_{\nu}^{(1)}(x).
    \label{eq:peak-Tplus-derivative}
\end{align}
The leading peak position $x_0$ is determined by
$d\mathcal F_0/dx=0$, or equivalently
\begin{align}
    {
    \left.
    \frac{d}{dx}
    \ln
    \left[
        \frac{|H_\nu^{(1)}(x)|^2}
             {J_{3/2}^2(x)}
    \right]
    \right|_{x=x_0}
    =0 .
    }
    \label{eq:x0-condition}
\end{align}
The corresponding leading estimate of the physical peak scale is
\begin{align}
    {
    k_p^{(0)}=x_0\,k_-.
    }
    \label{eq:kpeak-leading}
\end{align}

The first correction comes from the negative-frequency component. Since the $\mathcal O(y^{-2})$ terms in $|\alpha_{\rm II}|^2$ cancel,
\begin{align}
    \frac{\mathcal P_{\mathcal R}}
         {\mathcal P_{\mathcal R}^{\rm UV}}
    =
    \mathcal F_0(x)
    +
    \delta\mathcal F_2(x)
    +
    \mathcal O(y^{-3}),
\end{align}
with
\begin{align}
    \delta\mathcal F_2(x)
    =
    \frac{3\eta}{2y^2}
    \operatorname{Re}
    \left[
        e^{2iy}
        \mathcal T_{{\rm II}\to{\rm III}}^{(+)*}(x)
        \mathcal T_{{\rm II}\to{\rm III}}^{(-)}(x)
    \right].
    \label{eq:peak-F2}
\end{align}
Although $\delta\mathcal F_2=\mathcal O(\eta/y^2)$, differentiating its phase produces a factor $dy/dx=e^{N_-}=y/x$.  Its contribution to the peak condition is therefore controlled parametrically by $\eta/y$, rather than by $\eta/y^2$.

We define $x_p^{(2)}$ as the first post-transition solution, continuously connected to $x_0$, of
\begin{align}
    \left.
    \frac{d}{dx}
    \left[
        \mathcal F_0(x)+\delta\mathcal F_2(x)
    \right]
    \right|_{x=x_p^{(2)}}
    =0 .
    \label{eq:xpeak-oscillatory}
\end{align}

\begin{figure}[t]
    \centering
    \includegraphics[width=0.82\linewidth]{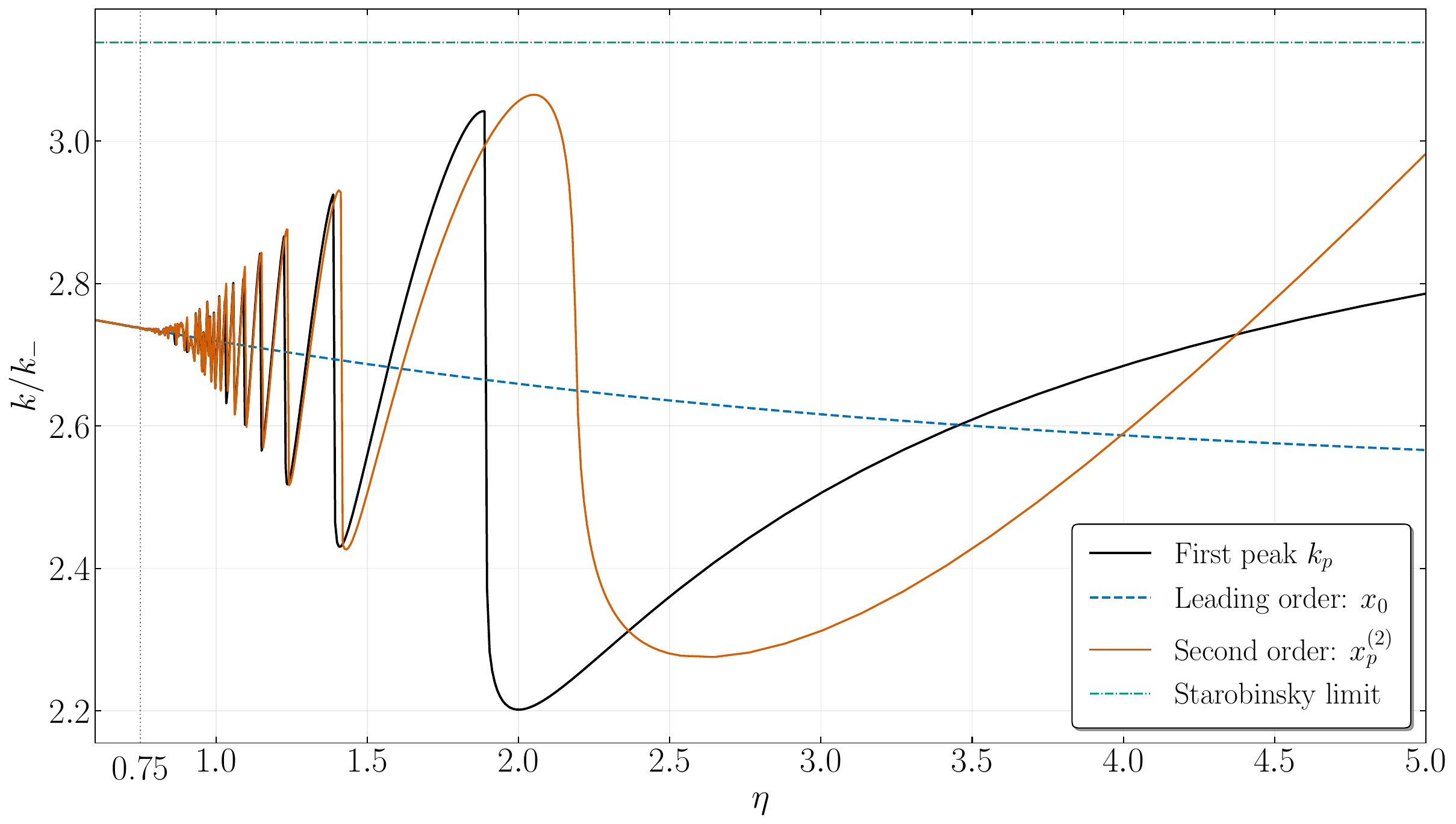}
\caption{
Peak position $k_p/k_-$ as a function of $\eta$.
The black curve shows the numerically determined
first resolved local maximum $k_p$,
while the blue dashed and orange curves denote
the leading-order estimate $x_0$ and the
second-order estimate $x_p^{(2)}$, respectively.
The green dash-dotted line marks the Starobinsky
limit, and the vertical dotted line marks $\eta=3/4$.
}

    \label{fig:peak-position}
\end{figure}
As shown in \autoref{fig:peak-position}, the oscillatory correction does not improve the peak estimate uniformly.  We therefore use
\begin{align}
    x_p=x_0,
    \qquad
    k_p=x_0k_-
\end{align}
throughout the analytic estimates.

The expansion requires both
\begin{align}
    y_0\equiv e^{N_-}x_0\gg1,
    \qquad
    \frac{\eta}{y_0}\ll1 .
    \label{eq:peak-validity}
\end{align}
The first condition controls the large-$q_+$ expansion itself, while the second controls the derivative of the oscillatory correction. As $\eta$ increases, $N_-$ decreases and the expansion eventually breaks down, explaining the deterioration of the estimate at $\eta=5$.  The singular $\eta\to\infty$ limit must therefore be treated separately.


\section{Stage-II mode normalization and Stage-III transfer}
\label{app:imu-transfer}

This appendix fixes the physical frequency basis of the Stage-II heavy mode and derives the super-Hubble transfer through Stage III.

\subsection{Normalized heavy-mode basis}
\label{app:stageII-BD-bogoliubov}

For $\eta>3/4$, the Stage-II index is $\nu=i\mu$.
Since $H_{i\mu}^{(1)}$ and $H_{i\mu}^{(2)}$ have different large-$q$ normalizations, we define the canonically normalized positive- and negative-frequency modes by
\begin{align}
    v_{k,+}^{\rm II}(q)
    &\equiv
    \frac{\sqrt\pi}{2\sqrt{k}}
    e^{-\pi\mu/2}e^{i\pi/4}
    G_{i\mu}^{(1)}(q),
    \nonumber\\
    v_{k,-}^{\rm II}(q)
    &\equiv
    \frac{\sqrt\pi}{2\sqrt{k}}
    e^{+\pi\mu/2}e^{-i\pi/4}
    G_{i\mu}^{(2)}(q)
    =\left(v_{k,+}^{\rm II}\right)^*.
    \label{eq:normalized-stageII-BD}
\end{align}
They satisfy
\begin{align}
    v_{k,+}^{\rm II}\xrightarrow{q\gg1}\frac{e^{iq}}{\sqrt{2k}},
    \qquad
    v_{k,-}^{\rm II}\xrightarrow{q\gg1}\frac{e^{-iq}}{\sqrt{2k}}.
\end{align}
Thus
\begin{align}
    u_k^{\rm II}
    =\alpha_k v_{k,+}^{\rm II}
    +\beta_k v_{k,-}^{\rm II},
    \label{eq:app-Bogoliubov-decomposition}
\end{align}
with
\begin{align}
    \alpha_k
    &=e^{\pi\mu/2}e^{3i\pi/4}A_{\rm II}(k),
    &
    \beta_k
    &=e^{-\pi\mu/2}e^{5i\pi/4}B_{\rm II}(k).
    \label{eq:stageII-bogoliubov-coefficients}
\end{align}
The Wronskian implies
$|\alpha_k|^2-|\beta_k|^2=1$.
With the phase conventions of
Eqs.~\eqref{eq:peak-A20B20} and \eqref{eq:peak-alpha-beta},
one has $\alpha_k=\alpha_{\rm II}(q_+)$ and $\beta_k=\beta_{\rm II}(q_+)$.
Therefore, for $q_+\gg1$,
\begin{align}
    {
    |\beta_k|^2
    =
    \frac{9\eta^2}{16q_+^4}
    +\mathcal O(q_+^{-5}) .
    }
    \label{eq:stageII-negative-frequency-suppression}
\end{align}
This establishes the positive-frequency dominance independently of the unnormalized Hankel basis.

For $q_-\ll1$,
\begin{align}
    G_{i\mu}^{(1)}(q_-)
    =
    \mathcal C_+(\mu)q_-^{1/2+i\mu}
    +
    \mathcal C_-(\mu)q_-^{1/2-i\mu}
    +\mathcal O(q_-^{5/2}),
\end{align}
where $\mathcal C_\pm$ are $k$ independent. At fixed $N=N_-$, the normalization in Eq.~\eqref{eq:normalized-stageII-BD}
gives $k^{-1/2}q_-^{1/2}=k_-^{-1/2}$.
Since $|q_-^{\pm i\mu}|=1$ and $z(N_-)$ is independent of $k$,
the Stage-II power has a $k^3$ envelope with logarithmic oscillations.
Equation~\eqref{eq:stageII-negative-frequency-suppression}
shows that the matched state inherits the same envelope
for $k_+\ll k\ll k_-$.

\subsection{Super-Hubble transfer through Stage III}
\label{subsec:app-imu-power-transfer}

For $q_-\ll1$, gradients are negligible after the second junction, so
\begin{align}
    \frac{d}{dN}
    \left(a^3\pi^2\mathcal R_{k,N}\right)
    \simeq0 .
\end{align}
Using the Stage-III background solution gives
\begin{align}
    \mathcal R_k(\infty)
    =\mathcal R_k(N_-)
    -\frac{\pi_-V_0}{3A_-}\mathcal R_{k,N}(N_-)
    +\mathcal O(q_-^2).
    \label{eq:app-Rlate}
\end{align}
The total Stage-II solution at $N_-$ can be decomposed into its two super-Hubble heavy branches,
\begin{align}
    \mathcal R_k(N_-)
    =\mathcal R_+(k)+\mathcal R_-(k),
    \qquad
    \mathcal R_\pm(k)
    \propto k^{-1/2}q_-^{1/2\pm i\mu}
    =k_-^{-1/2}q_-^{\pm i\mu}.
    \label{eq:app-Rpm-decomposition}
\end{align}
This decomposition is applied to the full matched state and therefore contains both $\alpha_k$ and $\beta_k$. Using
$z_{,N}/z=-2-3A_-/(\pi_-V_0)$ at the second junction gives
\begin{align}
    \frac{\mathcal R_{\pm,N}}{\mathcal R_\pm}
    =
    \frac32+\frac{3A_-}{\pi_-V_0}\mp i\mu
    +\mathcal O(q_-^2).
\end{align}
Substituting into Eq.~\eqref{eq:app-Rlate} gives
\begin{align}
    \mathcal R_\pm(\infty)
    &=
    \mathcal F_\pm\mathcal R_\pm(N_-)
    +\mathcal O(q_-^2),
    \nonumber\\
    \mathcal F_\pm
    &=
    -\frac{\pi_-V_0}{A_-}
    \left(
        \frac12\mp\frac{i\mu}{3}
    \right)
    =
    \sqrt{\mathcal G_{i\mu}}\,
    e^{\mp i\vartheta_\mu},
    \nonumber\\
    \mathcal G_{i\mu}
    &\equiv
    \frac{\eta}{3}
    \left(\frac{\pi_-V_0}{A_-}\right)^2 .
    \label{eq:app-Fpm}
\end{align}
where $\vartheta_\mu$ is defined in Eq.~\eqref{eq:mu-theta}. Thus the two heavy branches acquire the same $k$-independent amplification and opposite phase rotations.

\begin{figure}[t]
    \centering
    \includegraphics[width=0.90\linewidth]
    {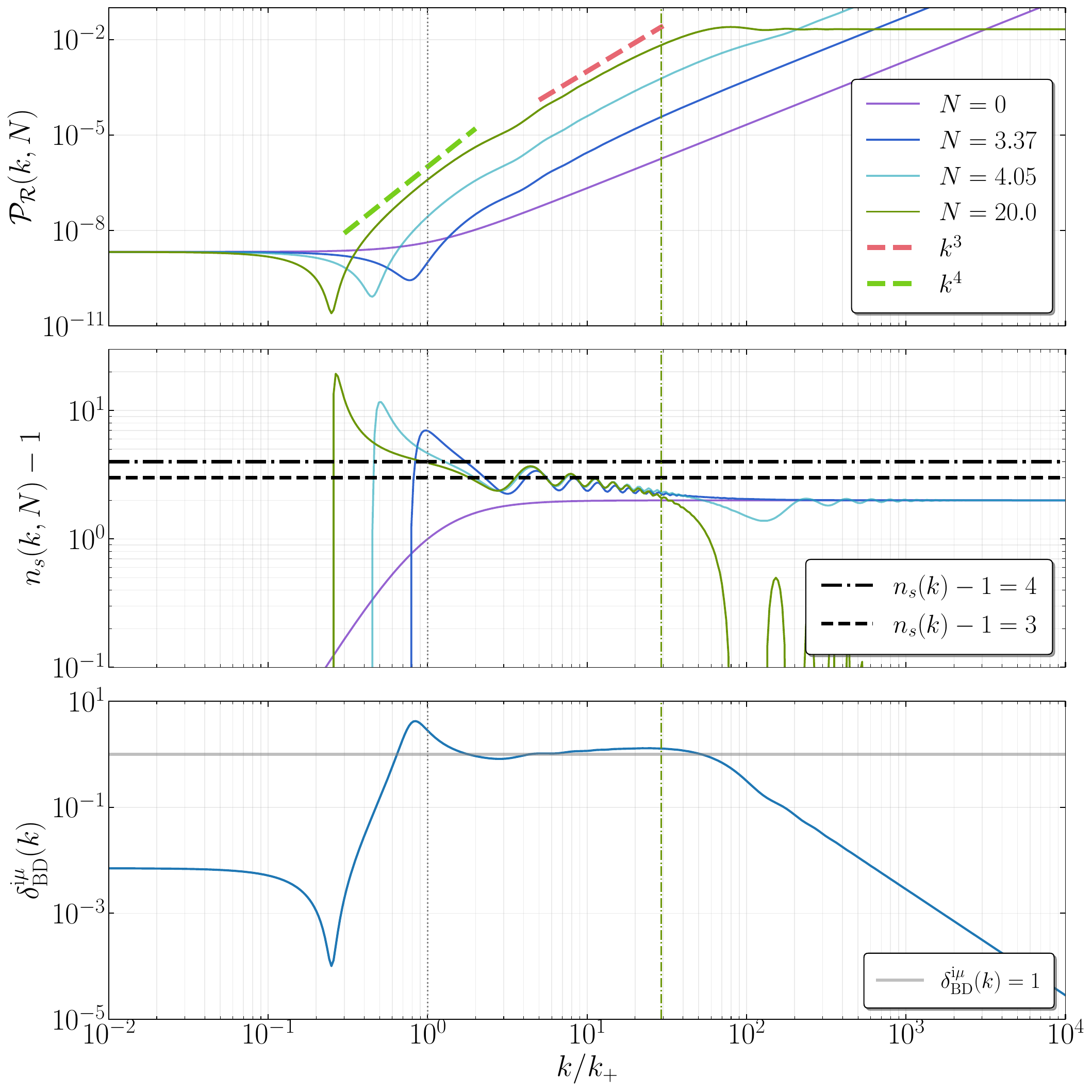}
    \caption{
    Time evolution of the curvature power spectrum
    for $\eta=0.9$. The upper panel shows
    $\mathcal P_{\mathcal R}(k,N)$ at
    $N=0$, $N=N_-\simeq3.37$,
    $N=1.2N_-\simeq4.05$, and $N=20$,
    together with reference $k^3$ and $k^4$
    slopes. The middle panel shows the corresponding
    local spectral slopes, while the lower panel
    shows $\delta_{\rm BD}^{i\mu}(k)$ defined in
    Eq.~\eqref{eq:delta-imu-BD}.
    The dotted and dash-dotted vertical lines
    mark $k_+$ and $k_-$, respectively.
    The $k^3$ envelope is established by
    $N=N_-$ and preserved during Stage III.
    }
    \label{fig:hankel-imu-origin}
\end{figure}

\begin{figure}[t]
    \centering
    \includegraphics[width=0.90\linewidth]{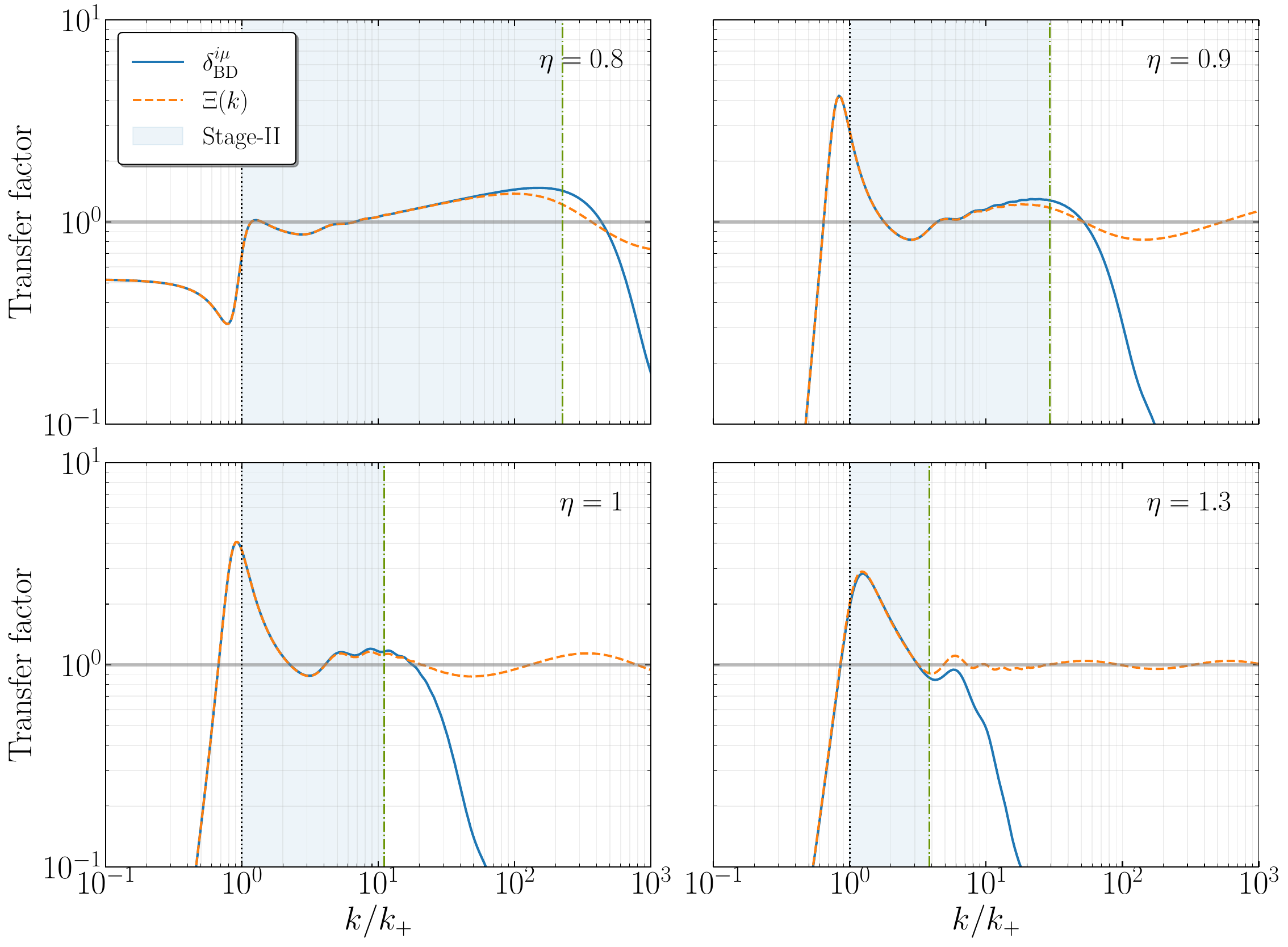}
   \caption{
Stage-III transfer for $\eta=0.8,\,0.9,\,1$, and $1.3$.
Solid curves show $\delta_{\rm BD}^{i\mu}$ and dashed curves
$\Xi(k)$.  Their agreement for $k\ll k_-$ verifies
Eq.~\eqref{eq:app-delta-Xi}; deviations near $k_-$ mark the breakdown of the super-Hubble approximation.
}
    \label{fig:app-BD-transfer-decomposition}
\end{figure}

The residual coherent modulation is therefore
\begin{align}
    {
    \Xi(k)
    \equiv
    \frac{
        \left|
            e^{-i\vartheta_\mu}\mathcal R_+
            +
            e^{+i\vartheta_\mu}\mathcal R_-
        \right|^2
    }{
        \left|
            \mathcal R_+
            +
            \mathcal R_-
        \right|^2
    } ,
    }
    \label{eq:app-Xi}
\end{align}
It follows that
\begin{align}
    {
    \mathcal P_{\mathcal R}(\infty,k)
    =
    \mathcal G_{i\mu}\,
    \Xi(k)\,
    \mathcal P_{\mathcal R}(N_-,k)
    \left[1+\mathcal O(q_-^2)\right].
    }
    \label{eq:app-total-transfer}
\end{align}
To quantify the Stage-III transfer, we define
\begin{align}
    \delta_{\rm BD}^{i\mu}(k)
    \equiv
    \frac{\mathcal P_{\mathcal R}(\infty,k)}
    {\mathcal G_{i\mu}
     \mathcal P_{\mathcal R}(N_-,k)},
    \label{eq:delta-imu-BD}
\end{align}
and we have
\begin{align}
    \delta_{\rm BD}^{i\mu}(k)
    =\Xi(k)+\mathcal O(q_-^2),
    \qquad k\ll k_-.
    \label{eq:app-delta-Xi}
\end{align}
The Stage-III transfer thus changes the overall
amplitude and coherent phase modulation without
generating a new power-law envelope. This behavior is illustrated in
\autoref{fig:hankel-imu-origin}, which shows that
the $k^3$ envelope is already established at
$N=N_-$ and is preserved during Stage III. As shown in \autoref{fig:app-BD-transfer-decomposition},
the numerical transfer factor agrees with
the analytic approximation $\Xi(k)$ for $k\ll k_-$,
confirming that Stage III does not introduce
a new power-law envelope.

The critical case follows from the regular $\mu\to0$ limit discussed in \autoref{app:coefficients}.

The super-Hubble relation \eqref{eq:app-Rlate} also applies for
$0<\eta<3/4$.  With
$\nu=\sqrt{9/4-3\eta}$,
\begin{align}
    \mathcal R_\pm
    &\propto k^{-1/2}q_-^{1/2\pm\nu}
    =k_-^{-1/2}q_-^{\pm\nu},
    &
    \mathcal F_\pm(\nu)
    &=
    -\frac{\pi_-V_0}{A_-}
    \left(
        \frac12\mp\frac{\nu}{3}
    \right),
    \label{eq:app-Fpm-general}
\end{align}
so that
\begin{align}
    \mathcal R_\pm(\infty)
    =
    \mathcal F_\pm(\nu)\,
    \mathcal R_\pm(N_-)
    +\mathcal O(q_-^2).
\end{align}
The transfer is therefore $k$ independent branch by branch also for real $\nu$, although the two factors now have different real
amplitudes rather than opposite phase rotations. Equation~\eqref{eq:app-Fpm-general} is used in the real-index squeezed-bispectrum estimate below.


\section{Details of the dominant intrinsic bispectrum}
\label{app:intrinsic-bispectrum}

\subsection{In-in contraction and reduction to the two junctions}
\label{subsec:intrinsic-junction-derivation}

For completeness, the cubic action for canonical single-field
inflation in comoving gauge is \cite{Maldacena:2002vr}
\begin{align}
    S^{(3)}_{\mathcal R}
    =
    \int dt\,d^3x\,
    \Bigg[
        &a^3\epsilon_1^2
        \mathcal R\dot{\mathcal R}^{\,2}
        +
        a\epsilon_1^2
        \mathcal R(\partial\mathcal R)^2
        -
        2a\epsilon_1
        \dot{\mathcal R}\,
        \partial_i\mathcal R\,\partial_i\chi
        \nonumber\\
        &+
        \frac{a^3\epsilon_1}{2}
        \dot\epsilon_2\,
        \mathcal R^2\dot{\mathcal R}
        +
        \frac{\epsilon_1}{2a}
        \partial_i\mathcal R\,
        \partial_i\chi\,
        \partial^2\chi
        +
        \frac{\epsilon_1}{4a}
        \partial^2\mathcal R\,
        (\partial\chi)^2
        +
        2f(\mathcal R)
        \frac{\delta L_2}{\delta\mathcal R}
    \Bigg],
    \label{eq:full-cubic-action-app}
\end{align}
where
\begin{align}
    \partial^2\chi
    =
    a^2\epsilon_1\dot{\mathcal R},
    \qquad
    \partial^2
    \equiv
    \delta^{ij}\partial_i\partial_j .
\end{align}
Here $f(\mathcal R)$ is the standard quadratic field-redefinition
functional multiplying the linear equation of motion.

In the present model, the remaining bulk operators are suppressed by
additional powers of $\epsilon_1$, explicitly or through $\chi$,
whereas the fourth term is enhanced by the rapid variation of
$\epsilon_2$.  The equation-of-motion term is removed by the standard
field redefinition and gives only a slow-roll-suppressed late-time
contribution. We therefore retain the interaction in
Eq.~\eqref{eq:feature-cubic-action}. Using $dt=dN/H_0$ within the vacuum-dominated approximation, the corresponding interaction Hamiltonian is
\begin{align}
    \int dt\,H_I
    =
    -\frac12
    \int dN\,
    a^3H_0\epsilon_1\epsilon_{2,N}
    \int
    [dp_1][dp_2][dp_3]\,
    (2\pi)^3
    \delta^{(3)}
    (\bm p_1+\bm p_2+\bm p_3)
    \,
    \hat{\mathcal R}_{\bm p_1}
    \hat{\mathcal R}_{\bm p_2}
    \hat{\mathcal R}_{\bm p_3,N},
    \label{eq:HI-intrinsic-app}
\end{align}
where $[dp]\equiv d^3p/(2\pi)^3$.  Defining
\begin{align}
    U(N;k_1,k_2,k_3)
    \equiv
    \prod_{i=1}^{3}\mathcal R_{k_i}(N),
\end{align}
the Wick contractions combine the three possible differentiated legs
into $(U^*)_{,N}$, while the factor $2!$ from the undifferentiated
fields cancels the explicit $1/2$.  Equation~\eqref{eq:inin-main} then
gives
\begin{align}
    B_{\mathcal R}
    =
    -2\,\operatorname{Im}
    \left[
        U_f
        \int dN\,
        a^3H_0\epsilon_1\epsilon_{2,N}
        (U^*)_{,N}
    \right].
    \label{eq:bispectrum-bulk-ng}
\end{align}

The background equation implies
\begin{align}
    \epsilon_{2,N}
    =
    -3\epsilon_2
    -2\frac{V_{,\varphi\varphi}}{H_0^2}
    -\frac12\epsilon_2^2 .
\end{align}
Differentiating once more gives the total-derivative identity
\begin{align}
    {
    \left(
        a^3H_0\epsilon_1\epsilon_{2,N}
    \right)_{,N}
    =
    -\frac{a^3\pi^3}{H_0}
    V_{,\varphi\varphi\varphi}
    \equiv C(N).
    }
    \label{eq:C-total-derivative-app}
\end{align}
For the linear--quadratic--linear potential,
\begin{align}
    V_{,\varphi\varphi}
    =
    3\eta H_0^2
    \left[
        \Theta(\varphi-\varphi_-)
        -
        \Theta(\varphi-\varphi_+)
    \right],
\end{align}
we obtain
\begin{align}
    C(N)
    =
    J_+\delta(N)
    +
    J_-\delta(N-N_-),
\end{align}
with
\begin{align}
    J_+
    &=
    -3H_0\eta a_+^3\pi_+^2,
    &
    J_-
    &=
    +3H_0\eta a_-^3\pi_-^2.
    \label{eq:junction-weights-ng}
\end{align}
Integrating Eq.~\eqref{eq:bispectrum-bulk-ng} by parts and using
Eq.~\eqref{eq:C-total-derivative-app} gives
\begin{align}
    B_{\mathcal R}
    =
    2\,\operatorname{Im}
    \left\{
        U_f
        \left[
            J_+U_+^*
            +
            J_-U_-^*
        \right]
    \right\},
\end{align}
which reproduces Eq.~\eqref{eq:bispectrum-junction-ng}.
The initial boundary vanishes under the usual $i0^+$ vacuum prescription,
while the final boundary is proportional to $U_fU_f^*=|U_f|^2$ and therefore drops out of the imaginary part.

All junction and late-time mode functions entering this expression are
obtained directly from the Hankel coefficients in
Eqs.~\eqref{eq:A2}--\eqref{eq:B3}.

\subsection{Starobinsky limit}
\label{subsec:intrinsic-star-limit}

Let
\begin{align}
    \Delta\equiv1-\frac{A_-}{A_+}.
\end{align}
For $\eta\gg1$, the background quantities satisfy
\begin{align}
    N_-
    &=
    \frac{\Delta}{\eta}
    +\mathcal O(\eta^{-2}),
    &
    \pi_-
    &=
    -\frac{A_+}{V_0}
    +
    \frac{3A_+\Delta^2}{2\eta V_0}
    +\mathcal O(\eta^{-2}).
\end{align}
Using Eq.~\eqref{eq:junction-weights-ng}, the finite combinations are
\begin{align}
    J_++J_-
    &\longrightarrow
    \frac{a_+^3A_-(A_+-A_-)}{H_0^3},
    \nonumber\\
    J_-N_-
    &\longrightarrow
    \frac{a_+^3A_+^2}{3H_0^3}\Delta .
    \label{eq:star-junction-combinations-app}
\end{align}
Although $N_-\to0$, one must retain the first correction in $U_-$
because $J_-\propto\eta$.  Thus
\begin{align}
    U_-^*
    =
    U_0^*
    +
    N_-U_{0,N}^*
    +
    \mathcal O(N_-^2),
\end{align}
and therefore
\begin{align}
    J_+U_+^*+J_-U_-^*
    &=
    (J_++J_-)U_0^*
    +
    J_-N_-U_{0,N}^*
    +
    \mathcal O(\eta^{-1})
    \nonumber\\
    &\longrightarrow
     \frac{a_+^3A_-(A_+-A_-)}{H_0^3}U_0^*
    +
   \frac{a_+^3A_+^2}{3H_0^3}\Delta\,U_{0,N}^* .
    \label{eq:star-junction-limit-app}
\end{align}
Substituting Eq.~\eqref{eq:star-junction-limit-app} into
Eq.~\eqref{eq:bispectrum-junction-ng} gives
Eq.~\eqref{eq:starobinsky-bispectrum-ng}.
With the slope notation of Ref.~\cite{Arroja:2012ae}, this reproduces
the dominant general-triangle Starobinsky result. With these potential-slope definitions,
$\Delta A=A_--A_+$.

\subsection{Long-mode decomposition and squeezed scaling}
\label{subsec:intrinsic-scaling-app}

We derive the long-mode dependence of $B_{\mathcal R}(k_L,k_S,k_S)$ at and away from $k_S=k_p$.  The curvature perturbation obeys
\begin{align}
    \frac{d}{dN}
    \left(
        a^3\epsilon_1H\mathcal R_{k,N}
    \right)
    +
    \frac{a\epsilon_1}{H}k^2\mathcal R_k
    =0.
    \label{eq:R-gradient-eom-app}
\end{align}
Since the equation is real and depends on momentum only through $k^2$,
the two $k=0$ solutions may be chosen as
\begin{align}
    g_0(N)&=1,
    &
    d_0(N)
    &=
    \int^N
    \frac{d\widetilde N}{
        a^3(\widetilde N)
        \epsilon_1(\widetilde N)
        H(\widetilde N)
    }.
    \label{eq:zero-gradient-basis-app}
\end{align}
The first solution is the adiabatic dilation mode.  Each solution can be
continued as a real gradient series,
\begin{align}
    g(k,N)
    &=
    g_0(N)
    +k^2g_2(N)
    +k^4g_4(N)
    +\cdots,
    \\
    d(k,N)
    &=
    d_0(N)
    +k^2d_2(N)
    +\cdots.
    \label{eq:real-gradient-basis-app}
\end{align}
The quantum phase is carried entirely by the complex coefficients
multiplying these two real solution families.

\paragraph{Reduced three-point amplitude.}

Define the bulk-to-boundary ratio
\begin{align}
    K_k(N)
    \equiv
    \frac{\mathcal R_k(N)}{\mathcal R_k(N_f)},
    \qquad
    K_k(N_f)=1,
\end{align}
where $N_f$ is a late Stage-III slice after all modes of interest have
frozen. Using
$U_A=U_f\prod_iK_{k_i}(N_A)$ in
Eq.~\eqref{eq:bispectrum-junction-ng} gives
\begin{align}
    B_{\mathcal R}
    =
    2
    \prod_{i=1}^{3}
    P_{\mathcal R}(k_i)
    \operatorname{Re}
    \mathcal M_3(k_1,k_2,k_3),
    \label{eq:B-M3-app}
\end{align}
where
\begin{align}
    {
    \mathcal M_3(k_1,k_2,k_3)
    \equiv
    - i 
    \sum_{A=\pm}
    J_A
    \prod_{i=1}^{3}
    K_{k_i}^*(N_A).
    }
    \label{eq:M3-definition-app}
\end{align}
For $(k_1,k_2,k_3)=(k_L,k_S,k_S)$, all nontrivial soft-momentum
dependence is therefore contained in $K_{k_L}$.

\paragraph{Adiabatic response and peak condition.}

The zero-gradient solution $g_0=1$ is the adiabatic dilation mode,
$x^i\to e^{-\lambda}x^i$ with $\mathcal R_L=\lambda$.  Its action on
the short-mode power spectrum is
\begin{align}
    \delta_\lambda P_{\mathcal R}(k_S)
    =
    -\lambda
    \left(
        3+k_S\frac{\partial}{\partial k_S}
    \right)
    P_{\mathcal R}(k_S)
    =
    -\lambda P_{\mathcal R}(k_S)
    \frac{d\ln\mathcal P_{\mathcal R}(k_S)}
         {d\ln k_S}.
\end{align}

\begin{figure}[t]
    \centering
    \includegraphics[width=0.90\linewidth]{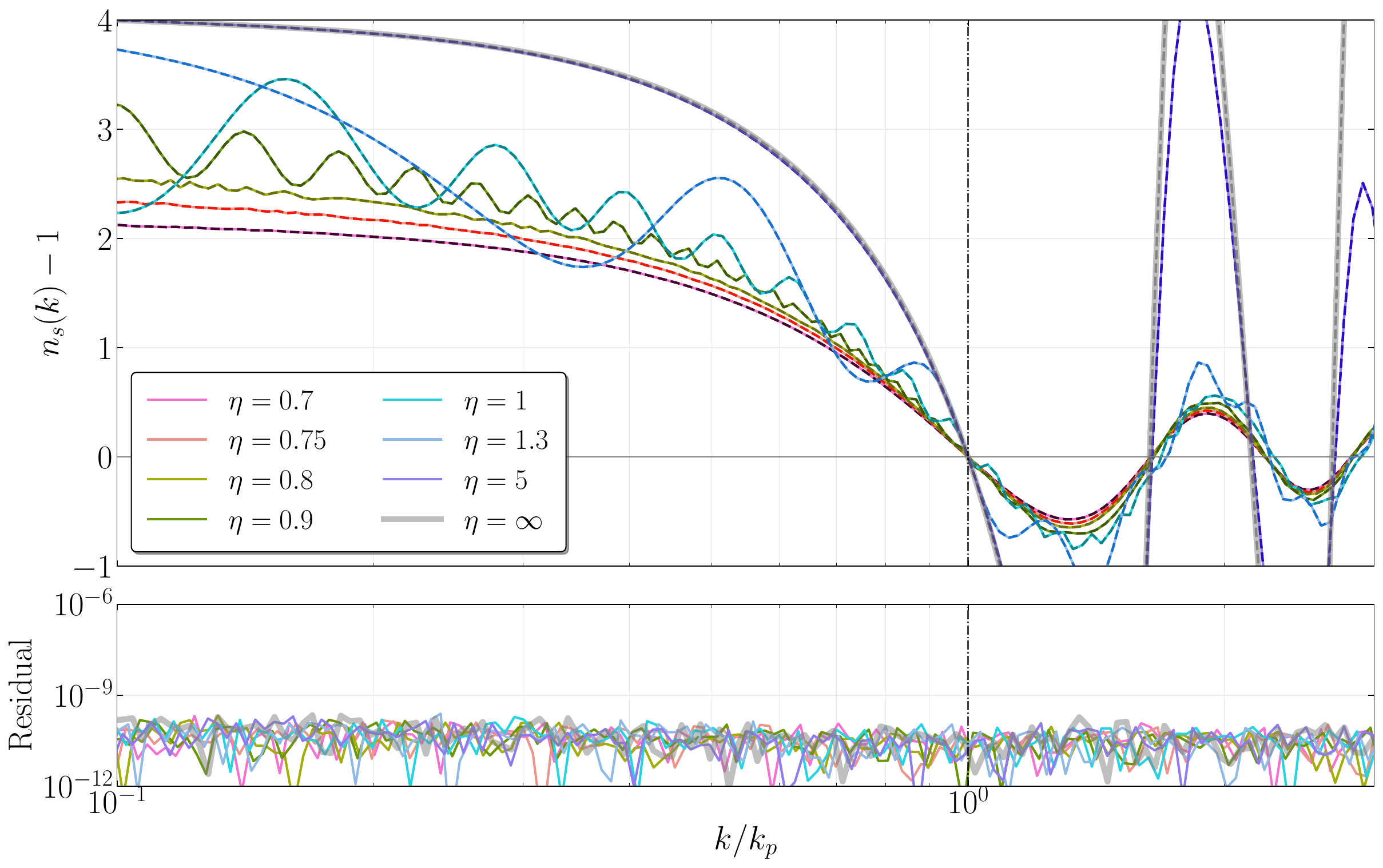}
   \caption{
Check of the adiabatic Ward response.
Solid curves show
$n_s(k)-1=d\ln\mathcal P_{\mathcal R}/d\ln k$ and dashed curves show
$-2P_{\mathcal R}\operatorname{Re}\mathcal A_{\rm ad}$.
The lower panel shows their absolute residual.
The vertical line marks $k=k_p$.
}
    \label{fig:ward-check}
\end{figure}

For the dominant junction contribution, the zero-gradient long mode has
$K_{k_L}(N_A)=1$.  Equation~\eqref{eq:M3-definition-app} then gives
\begin{align}
    \mathcal{A}_{\rm ad}(k_S)
    =
    - i 
    \sum_{A=\pm}
    J_A K_{k_S}^{*2}(N_A).
\end{align}
Direct evaluation of the two-junction solution verifies
\begin{align}
    {
    2P_{\mathcal R}(k_S)
    \operatorname{Re}\mathcal{A}_{\rm ad}(k_S)
    =
    -
    \frac{
        d\ln\mathcal P_{\mathcal R}(k_S)
    }{
        d\ln k_S
    } ,
    }
    \label{eq:Aad-Ward-app}
\end{align}
to numerical precision, as shown in \autoref{fig:ward-check}. At the exact peak location $k_p$,
\begin{align}
    {
    \operatorname{Re}\mathcal{A}_{\rm ad}(k_p)=0 .
    }
    \label{eq:Aad-peak-zero-app}
\end{align}
The exact Ward identity applies to the complete single-field
bispectrum. Here the dominant transition term reproduces its leading
adiabatic response within the present approximation, while the omitted
slow-roll-suppressed terms complete the strict soft relation.
Importantly, this argument requires the long mode to become adiabatic,
but does not require the short mode to exit during an attractor stage.

\paragraph{Stage-I modes.}

For a mode prepared in the Stage-I Bunch--Davies vacuum,
Eq.~\eqref{eq:real-gradient-basis-app} can be written as \cite{Ng:2021hll}
\begin{align}
    \mathcal R_k(N)
    =
    C_G k^{-3/2}
    \left[
        g_0(N)+k^2g_2(N)+\cdots
    \right]
    +
    C_D k^{3/2}
    \left[
        d_0(N)+k^2d_2(N)+\cdots
    \right],
    \label{eq:stageI-gradient-mode-app}
\end{align}
where $C_G$ and $C_D$ are complex constants fixed by the BD state. The canonical Wronskian fixes a nontrivial relative phase between
$C_G$ and $C_D$. We define
\begin{align}
    \tilde{\chi}\equiv\frac{C_D^*}{C_G^*},
\end{align}
Since $g_0=1$ on every slice, the long-mode bulk-to-boundary factor is
\begin{align}
    K_{k_L}^*(N_A)
    =
    1
    +
    (g_{2,A}-g_{2,f})k_L^2
    +
    \tilde\chi
    (d_{0,A}-d_{0,f})k_L^3
    +\cdots .
    \label{eq:stageI-K-expansion-app}
\end{align}

Substitution into Eq.~\eqref{eq:M3-definition-app} gives
\begin{align}
    \mathcal M_3(k_L,k_S,k_S)
    =
    \mathcal A_{\rm ad}(k_S)
    +
    \mathcal A_2(k_S)k_L^2
    +
    \mathcal A_3(k_S)k_L^3
    +\cdots ,
    \label{eq:M3-stageI-app}
\end{align}
with
\begin{align}
    \mathcal{A}_2(k_S)
    &=
    -i\sum_{A=\pm}
    J_A
    K_{k_S}^{*2}(N_A)
    \left(g_{2,A}-g_{2,f}\right),
    \label{eq:A2-explicit-app}
    \\
    \mathcal{A}_3(k_S)
    &=
    -i \tilde{\chi}
    \sum_{A=\pm}
    J_A
    K_{k_S}^{*2}(N_A)
    \left(d_{0,A}-d_{0,f}\right).
    \label{eq:A3-explicit-app}
\end{align}
The $k_L^2$ term is the first gradient correction to the adiabatic
branch, whereas the $k_L^3$ term comes from the second independent
Bunch--Davies solution.

At $k_S=k_p$,
$\operatorname{Re}\mathcal A_{\rm ad}=0$.
Hence the strict infrared is controlled by the analytic $k_L^2$
correction,
\begin{align}
    \operatorname{Re}\mathcal M_3
    &\propto k_L^2,
    &
    P_{\mathcal R}(k_L)
    &\propto k_L^{-3},
    &
    B_{\mathcal R}
    &\propto k_L^{-1}.
\end{align}
Over a finite interval in which
$|\operatorname{Re}\mathcal A_3|k_L^3
\gg|\operatorname{Re}\mathcal A_2|k_L^2$,
the second BD branch instead gives
\begin{align}
    \operatorname{Re}\mathcal M_3\propto k_L^3,
    \qquad
    B_{\mathcal R}\propto k_L^0 .
\end{align}
Such a window need not be resolved for every $\eta$.

Away from the power-spectrum peak,
$\operatorname{Re}\mathcal A_{\rm ad}(k_S)$ is generically nonzero.
The leading Stage-I contribution is therefore
\begin{align}
    \operatorname{Re}\mathcal M_3
    &\propto k_L^0,
    &
    P_{\mathcal R}(k_L)
    &\propto k_L^{-3},
\end{align}
and hence
\begin{align}
    B_{\mathcal R}
    (k_L,k_S,k_S)
    \propto k_L^{-3},
    \qquad
    k_S\neq k_p.
    \label{eq:B-stageI-offpeak-app}
\end{align}

\paragraph{Stage-I $k^4$ gradient window.}
In the $k^4$ window the final long mode is dominated by the first
gradient correction, $|g_{2,f}|k_L^2
    \gg
    |g_{0,f}|$, so that
\begin{align}
    \mathcal R_{L,f}^*
    \simeq
    C_G^*k_L^{1/2}
    \left[
        g_{2,f}
        +
         \tilde{\chi} d_{0,f}k_L
        +\cdots
    \right].
    \label{eq:Rfinal-k4-app}
\end{align}
This gives
\begin{align}
    P_{\mathcal R}(k_L)\propto k_L,
    \qquad
    \mathcal P_{\mathcal R}(k_L)\propto k_L^4.
\end{align}
The corresponding bulk-to-boundary factor behaves as 
\begin{align}
    K_{k_L}^*(N_A)
    =
    \frac{1}{g_{2,f}}k_L^{-2}
    -
     \tilde{\chi}
    \frac{d_{0,f}}{g_{2,f}^2}
    k_L^{-1}
    +
    \mathcal O(k_L^0),
    \label{eq:K-k4-app}
\end{align}
Consequently,
\begin{align}
    \mathcal M_3
    =
    C_{-2}(k_S)k_L^{-2}
    +
    C_{-1}(k_S)k_L^{-1}
    +\mathcal O(k_L^0).
\end{align}
The leading coefficient is proportional to $\mathcal A_{\rm ad}(k_S)$, so its real part vanishes at
$k_S=k_p$ by Eq.~\eqref{eq:Aad-peak-zero-app}. Generically,
\begin{align}
    \operatorname{Re}\mathcal M_3
    \propto k_L^{-1},
\end{align}
which, together with $P_{\mathcal R}(k_L)\propto k_L$, gives
\begin{align}
    {
    B_{\mathcal R}
    (k_L,k_p,k_p)
    \propto k_L^0.
    }
    \label{eq:B-k4-peak-app}
\end{align}
If $k_S\neq k_p$, the real part of the adiabatic coefficient is generically nonzero and the $k_L^{-2}$ contribution to $\operatorname{Re}\mathcal M_3$ is restored, giving instead
\begin{align}
    B_{\mathcal R}
    (k_L,k_S,k_S)
    \propto k_L^{-1}.
    \label{eq:B-k4-offpeak-app}
\end{align}

\paragraph{Stage-II scaling window.}

Consider a long mode that crosses the Hubble radius well inside Stage II,
\begin{align}
    k_+\ll k_L\ll k_-,
    \qquad
    q_+\equiv\frac{k_L}{k_+}\gg1,
    \qquad
    q_-\equiv\frac{k_L}{k_-}\ll1.
    \label{eq:stageII-squeezed-window-app}
\end{align}
For the squeezed configuration $(k_L,k_S,k_S)$, write
\begin{align}
    \mathcal M_3=\mathcal M_++\mathcal M_-,
    \qquad
    \mathcal M_A
    \equiv
    -iJ_A
    K_{k_L}^*(N_A)
    K_{k_S}^{*2}(N_A),
    \qquad
    A=\pm .
\end{align}
Using $\mathcal R_k=-u_k/(a\pi)$ and the junction weights in
Eq.~\eqref{eq:junction-weights-ng}, their ratio reduces exactly to
\begin{align}
    {
    \frac{\mathcal M_+}{\mathcal M_-}
    =
    -
    \frac{\pi_-}{\pi_+}
    \frac{u_{k_L}^*(N_+)}{u_{k_L}^*(N_-)}
    \left[
        \frac{u_{k_S}^*(N_+)}
             {u_{k_S}^*(N_-)}
    \right]^2 .
    }
    \label{eq:Mplus-Mminus-ratio-app}
\end{align}
The short momentum is fixed at $k_S$, so the last factor carries no
$k_L$ dependence.  Moreover, the large-$q_+$ matching leaves the Stage-II
state in its positive-frequency BD mode up to
$\beta_k=\mathcal O(q_+^{-2})$, as follows from Eq.~\eqref{eq:peak-alpha-beta}.  Hence the long-mode ratios
can be obtained directly from the Stage-II BD Hankel function.

For $0<\nu<1$,
\begin{align}
    \left|
    \frac{\mathcal M_+}{\mathcal M_-}
    \right|
    =
    \mathcal O\!\left(
        e^{-N_-}q_+^{\nu-1/2}
    \right).
    \label{eq:Mplus-supp-real-app}
\end{align}
For $\nu\le1/2$ this is at most $\mathcal O(e^{-N_-})$, while for $1/2<\nu<1$ the condition $q_-=q_+e^{-N_-}\ll1$ implies
\begin{align}
    e^{-N_-}q_+^{\nu-1/2}
    \ll
    e^{-(3/2-\nu)N_-}
    \ll1 .
\end{align}
For $\nu=i\mu$,
\begin{align}
    \left|
    \frac{\mathcal M_+}{\mathcal M_-}
    \right|
    =
    \mathcal O\!\left(
        e^{-N_-}q_+^{-1/2}
    \right)
    \ll1 .
    \label{eq:Mplus-supp-heavy-app}
\end{align}
At $\eta=3/4$ the same conclusion follows from the regular $\mu\to0$ limit, with only logarithmic corrections. Thus, in a parametrically clean Stage-II window,
\begin{align}
    \mathcal M_3
    =
    \mathcal M_-\,[1+\text{subleading}] .
    \label{eq:Mminus-dominance-app}
\end{align}
The first junction still prepares the Stage-II quantum state; only its
direct cubic contribution is subleading.

For $0<\nu<1$, the Stage-II Bunch--Davies mode has the small-$q_-$
expansion
\begin{align}
    H_\nu^{(1)}(q_-)
    =
    -i\frac{2^\nu\Gamma(\nu)}{\pi}q_-^{-\nu}
    +
    \frac{2^{-\nu}}{\Gamma(1+\nu)}
    \left(1+i\cot\pi\nu\right)q_-^\nu
    +
    \mathcal O(q_-^{2-\nu}).
    \label{eq:Hnu-small-q-stageII-app}
\end{align}
After the Stage-III transfer, the corresponding bulk-to-boundary
factor takes the form
\begin{align}
    K_{k_L}^*(N_-)
    =
    K_0^*
    +
    K_{2\nu}^*q_-^{2\nu}
    +
    \mathcal O\!\left(
        q_-^{\min(4\nu,\,2)}
    \right),
    \label{eq:K-stageII-real-app}
\end{align}
where $K_0=\mathcal F_-^{-1}(\nu)$ is real and
$K_{2\nu}$ is independent of $k_L$ at leading order.
Higher powers $q_-^{4\nu},q_-^{6\nu},\ldots$ arise from
expanding the ratio of the two super-Hubble branches.
At $k_S=k_p$, Eq.~\eqref{eq:Aad-peak-zero-app}
removes the common contribution proportional to $K_0$,
leaving
\begin{align}
    \operatorname{Re}\mathcal M_3
    \simeq \operatorname{Im}\Big\{
    &J_+K_{k_p}^{*2}(N_+)
    \left[K_{k_L}^*(N_+)-K_0\right]
    \nonumber\\
    &+J_-K_{k_p}^{*2}(N_-)
    K_{2\nu}^*q_-^{2\nu}
    \Big\}.
\end{align}
The ratio of the short-mode junction factors is
$\mathcal O(e^{-N_-})$, since $k_p\sim k_-$.
Together with Eq.~\eqref{eq:Mplus-supp-real-app},
this implies that the second term dominates for
\begin{align}
    e^{-N_-}
    \left(1+q_+^{\nu-1/2}\right)
    \ll q_-^{2\nu},
    \label{eq:stageII-plateau-hierarchy-app}
\end{align}
at fixed $0<\nu<1$.
This hierarchy follows parametrically from the Stage-II
window for $\nu\leq1/2$, while for $\nu>1/2$ it requires
$q_+\gg e^{(2\nu-1)N_-/(\nu+1/2)}$.
The $q_-^{2\nu}$ correction also precedes the ordinary
$q_-^2$ gradient term. Hence
\begin{align}
    \operatorname{Re}\mathcal M_3
    &\propto k_L^{2\nu},
    &
    P_{\mathcal R}(k_L)
    &\propto k_L^{-2\nu},
    &
    B_{\mathcal R}
    &\propto k_L^0 ,
    \qquad
    k_S=k_p.
    \label{eq:B-stageII-peak-app}
\end{align}
Away from the peak, the adiabatic term is restored,
$\operatorname{Re}\mathcal M_3\propto k_L^0$, and therefore
\begin{align}
    B_{\mathcal R}
    (k_L,k_S,k_S)
    \propto k_L^{-2\nu},
    \qquad
    k_S\neq k_p.
    \label{eq:B-stageII-offpeak-app}
\end{align}

For $\nu=i\mu$, the two super-Hubble branches carry the phases
$q_-^{\pm i\mu}=e^{\pm i\mu\ln q_-}$. Both the long-mode power and the reduced amplitude are therefore log-periodic:
\begin{align}
    \mathcal P_{\mathcal R}(k_L)
    &=
    k_L^3F_P(\ln k_L),
    &
    B_{\mathcal R}
    &=
    F_B(\ln k_L).
\end{align}
where $F_P$ and $F_B$ are log-periodic functions. Thus the bispectrum has a $k_L^0$ envelope. Away from the peak the adiabatic contribution is restored, but it has the same zero real power-law exponent; only the log-periodic function $F_B$ changes.

The critical case $\eta=3/4$ follows from the regular $\mu\to0$ limit,
with logarithmic corrections but no new real power-law exponent.

At $k_S=k_p$, the leading adiabatic response vanishes.
Over finite momentum windows, the remaining long-mode
dependence of the reduced bispectrum compensates that of
$P_{\mathcal R}(k_L)$ in Eq.~\eqref{eq:B-M3-app},
giving an approximately $k_L$-independent bispectrum.
For imaginary Hankel orders, logarithmic oscillations
remain on this constant envelope.

\paragraph{Analytic estimate of the plateau amplitude.}
\label{subsec:plateau-amplitude-app}

We now estimate the normalization of the approximately scale-independent peak bispectrum. We set
\begin{align}
    x_p=x_0,
    \qquad
    y_p=e^{N_-}x_0,
\end{align}
with $x_0$ determined by Eq.~\eqref{eq:x0-condition}. The long- and short-mode factors in $U_fU_A^*$ may then be treated separately.

For later use, combining
Eqs.~\eqref{eq:peak-A20B20}, \eqref{eq:peak-transfer-pm}, \eqref{eq:peak-G}, and
\eqref{eq:peak-J32}, we introduce the single Hankel combination
\begin{align}
    \mathcal T_{{\rm II}\to{\rm III}}^{(+)}(x)
    =
     i 
    \exp\left[
         i 
        \left(
            \frac{\pi\nu}{2}
            +\frac{\pi}{4}
        \right)
    \right]
    \sqrt{\frac{\pi}{2x}}\,
    \mathcal H_{\nu}(x),
    \label{eq:Hcal-transfer-relation}
\end{align}
where 
\begin{align}
    \mathcal H_{\nu}(x)
    \equiv{}&
    \left[
        -x\sin x
        +
        \left(
            \nu-\frac32
        \right)
        \left(
            \cos x-\frac{\sin x}{x}
        \right)
    \right]
    H_{\nu}^{(1)}(x)
    \nonumber\\
    &+
    \left(
        \sin x-x\cos x
    \right)
    H_{\nu-1}^{(1)}(x).
    \label{eq:Hcal-plateau-app}
\end{align}
At leading order in the large-$y_p$ expansion,
$\alpha_{\rm II}\to1$ and $\beta_{\rm II}\to0$, and the short-mode product at the
second junction becomes
\begin{align}
    {
    k_p^6
    \mathcal R_{k_p,f}^{\,2}
    \mathcal R_{k_p,-}^{*\,2}
    \simeq
    \frac{
        \pi^2H_0^4x_p^2
    }{
        32\epsilon_1^{\rm III}\pi_-^2
    }
    \mathcal H_{\nu}^2(x_p)
    \left[
        H_{\nu}^{(2)}(x_p)
    \right]^2 .
    }
    \label{eq:short-product-plateau-app}
\end{align}
These expressions retain the leading positive-frequency term;
first-junction mixing is obtained systematically by restoring
$\alpha_{\rm II}$ and $\beta_{\rm II}$.

\paragraph{Real-index and critical Stage II.}

For $5/12<\eta<3/4$, the plateau is generated by the
$q_-^{2\nu}$ interference term identified above.
Using Eq.~\eqref{eq:Hnu-small-q-stageII-app} together with the
Stage-III transfer gives
\begin{align}
    {
    \begin{aligned}
    k_p^6
    B_{\mathcal R}
    (k_L,k_p,k_p)
    \simeq{}&
    \frac{
        3\pi^3\eta H_0^4x_p^2
    }{
        32(2\epsilon_1^{\rm III})^{3/2}\pi_-
    }
    \\
    &\times
    \operatorname{Im}
    \Bigg\{
        \mathcal H_{\nu}^2(x_p)
        \left[
            H_{\nu}^{(2)}(x_p)
        \right]^2
        \left[
            \frac{\cot(\pi\nu)}{\pi\nu}
            +
            \frac{2 i }{3\pi}
        \right]
    \Bigg\}.
    \end{aligned}
    }
    \label{eq:Bplateau-real-app}
\end{align}
The absence of $k_L$ in Eq.~\eqref{eq:Bplateau-real-app} is the
amplitude-level counterpart of
Eq.~\eqref{eq:B-stageII-peak-app}.

At the critical point $\eta=3/4$, the two real-index branches become
degenerate and the appropriate expansion is
\begin{align}
    H_0^{(1)}(q)
    =
    1+
    \frac{2 i }{\pi}
    \left(
        \gamma_{\rm E}+\ln\frac{q}{2}
    \right)
    +\mathcal O(q^2\ln q).
\end{align}
The logarithmic part multiplies the leading adiabatic response and
vanishes at the peak at the present order.  The remaining constant term
therefore gives
\begin{align}
    {
    \begin{aligned}
    k_p^6
    B_{\mathcal R}
    (k_L,k_p,k_p)
    \simeq{}&
    \frac{
        3\pi^2H_0^4x_p^2
    }{
        64(2\epsilon_1^{\rm III})^{3/2}\pi_-
    }
    \\
    &\times
    \operatorname{Re}
    \left\{
        \mathcal H_{0}^2(x_p)
        \left[
            H_{0}^{(2)}(x_p)
        \right]^2
    \right\},
    \qquad
    \eta=\frac34 .
    \end{aligned}
    }
    \label{eq:Bplateau-critical-app}
\end{align}

\paragraph{Underdamped regime: finite Stage-I plateau.}

For $\eta>3/4$, the Stage-II window is log-periodic, while a convenient
analytic estimate of the finite $k_L^0$ plateau is obtained from the
Stage-I $k_L^3$ branch derived above. The Stage-I Bunch--Davies normalization in Eq.~\eqref{eq:stageI-gradient-mode-app} gives
\begin{align}
    \tilde{\chi}
    =
    \frac{C_D^*}{C_G^*}
    =
     i \,
    \frac{\epsilon_1^{\rm I}}{H_0^2}.
    \label{eq:chi-BD-plateau-app}
\end{align}
Using the exact background in the definition
\eqref{eq:zero-gradient-basis-app}, one further obtains
\begin{align}
    J_+
    \left(
        d_{0,+}-d_{0,f}
    \right)
    &=
    -2\eta\frac{\pi_-V_0}{A_-},
    \nonumber\\
    J_-
    \left(
        d_{0,-}-d_{0,f}
    \right)
    &=
    +2\eta\frac{\pi_-V_0}{A_-}.
    \label{eq:Jd-plateau-app}
\end{align}
Substituting Eqs.~\eqref{eq:chi-BD-plateau-app} and
\eqref{eq:Jd-plateau-app} into
Eq.~\eqref{eq:A3-explicit-app} gives, in the finite Stage-I window where
the $k_L^3$ branch dominates over the ordinary $k_L^2$ gradient
correction,
\begin{align}
    {
    B_{\mathcal R}
    (k_L,k_p,k_p)
    \simeq
    \eta\frac{\pi_-V_0}{A_-}
    \operatorname{Re}
    \left\{
        \mathcal R_{k_p,f}^{\,2}
        \left[
            \mathcal R_{k_p,-}^{*\,2}
            -
            \mathcal R_{k_p,+}^{*\,2}
        \right]
    \right\}.
    }
    \label{eq:Bplateau-stageI-mode-app}
\end{align}

Writing
\begin{align}
    \mu=\sqrt{3\eta-\frac94},
\end{align}
and using the large-$y_p$ matching in Eqs.~\eqref{eq:peak-alpha-beta} and \eqref{eq:peak-transfer-total}, Eq.~\eqref{eq:Bplateau-stageI-mode-app}
becomes
\begin{align}
    {
    \begin{aligned}
    k_p^6
    B_{\mathcal R}
    (k_L,k_p,k_p)
    \simeq{}&
    \frac{
        \eta H_0^4\pi_-
    }{
        4(2\epsilon_1^{\rm III})^{3/2}
    }
    \operatorname{Re}
    \Bigg\{
        \mathcal H_{i\mu}^2(x_p)
        \Bigg[
            \frac{
                \pi^2x_p^2
            }{
                4\pi_-^2
            }
            \left[
                H_{i\mu}^{(2)}(x_p)
            \right]^2
    \\
    &\hspace{31mm}
            -
            \frac{
                 i \pi e^{-\pi\mu}
            }{
                4x_p\epsilon_1^{\rm I}
            }
            (y_p- i )^2
            e^{-2 i y_p}
        \Bigg]
    \Bigg\}.
    \end{aligned}
    }
    \label{eq:Bplateau-heavy-app}
\end{align}
The two terms in the square bracket are respectively the second- and
first-junction short-mode contributions.  Their relative phase is
therefore retained even though the long-mode dependence has reduced to
the $k_L^0$ plateau.

The two estimates rely on different finite-window expansions.
For the real-index Stage-II plateau we require
\begin{align}
    0<\nu<1
    \qquad\Longleftrightarrow\qquad
    \frac{5}{12}<\eta<\frac34 ,
    \label{eq:Bplateau-real-validity-app}
\end{align}
together with $q_+\gg1$, $q_-\ll1$, and the hierarchy
in Eq.~\eqref{eq:stageII-plateau-hierarchy-app}.
As $\nu\to1$, the $q_-^{2\nu}$ term becomes comparable to the ordinary
$q_-^2$ gradient correction. For $\eta>3/4$, Eq.~\eqref{eq:Bplateau-heavy-app} instead applies to the
finite Stage-I window in which
\begin{align}
    |\operatorname{Re}\mathcal A_3|k_L^3
    \gg
    |\operatorname{Re}\mathcal A_2|k_L^2 ,
\end{align}
and requires the large-$y_p$ conditions in
Eq.~\eqref{eq:peak-validity}. For $\eta=5$ and in the strict Starobinsky limit we instead use the exact matching results discussed below.

Combining these results with the sharp-limit expansion in
\autoref{subsec:intrinsic-largeeta-limit}, the plateau amplitude is

\begin{align}
&k_p^{6} B_{\mathcal R}(k_L,k_p,k_p)
\nonumber\\
&\quad\simeq
\frac{H_0^4}{(2\epsilon_1^{\rm III})^{3/2}}
\begin{cases}
\displaystyle
\frac{3\pi^3\eta x_p^2}{32\pi_-}
\operatorname{Im}\!\left\{
    \mathcal H_{\nu}^2(x_p)
    \left[H_{\nu}^{(2)}(x_p)\right]^2
    \left[
        \frac{\cot(\pi\nu)}{\pi\nu}
        +\frac{2i}{3\pi}
    \right]
\right\},
& \displaystyle \frac{5}{12}<\eta<\frac34,
\\[5mm]
\displaystyle
\frac{3\pi^2x_p^2}{64\pi_-}
\operatorname{Re}\!\left\{
    \mathcal H_{0}^2(x_p)
    \left[H_{0}^{(2)}(x_p)\right]^2
\right\},
& \displaystyle \eta=\frac34,
\\[5mm]
\displaystyle
\frac{\eta\pi_-}{4}
\operatorname{Re}\!\Bigg\{
    \mathcal H_{i\mu}^2(x_p)
    \Bigg[
    \begin{aligned}
        &\frac{\pi^2x_p^2}{4\pi_-^2}
        \left[H_{i\mu}^{(2)}(x_p)\right]^2
        \\
        &-\frac{i\pi e^{-\pi\mu}}
        {4x_p\epsilon_1^{\rm I}}
        (y_p-i)^2e^{-2iy_p}
    \end{aligned}
    \Bigg]
\Bigg\},
& \displaystyle \frac34<\eta\ll y_p,
\\[6mm]
\displaystyle
\frac{\Delta}{2\sqrt{2\epsilon_1^{\rm I}}}
\left[
    \pi^2
    +6\Delta(1+\pi^2)
    +\frac{9\Delta^2}{\pi^2}(1+\pi^2)
\right]
\left[1+\mathcal O(\eta^{-2})\right],
& \displaystyle \eta\gg1,\quad \Delta\simeq1 .
\end{cases}
\label{eq:Bplateau-piecewise}
\end{align}

Here $x_p=x_0$ and $y_p=e^{N_-}x_0$ in the finite-width estimates.
The first two branches describe the Stage-II window; the third applies
to the finite Stage-I plateau. The last line uses
$k_p^\star/k_+\simeq\pi$ and the cancellation of the
$\mathcal O(\eta^{-1})$ correction at the shifted peak.

\begin{figure}[t]
    \centering
    \includegraphics[width=0.90\linewidth]{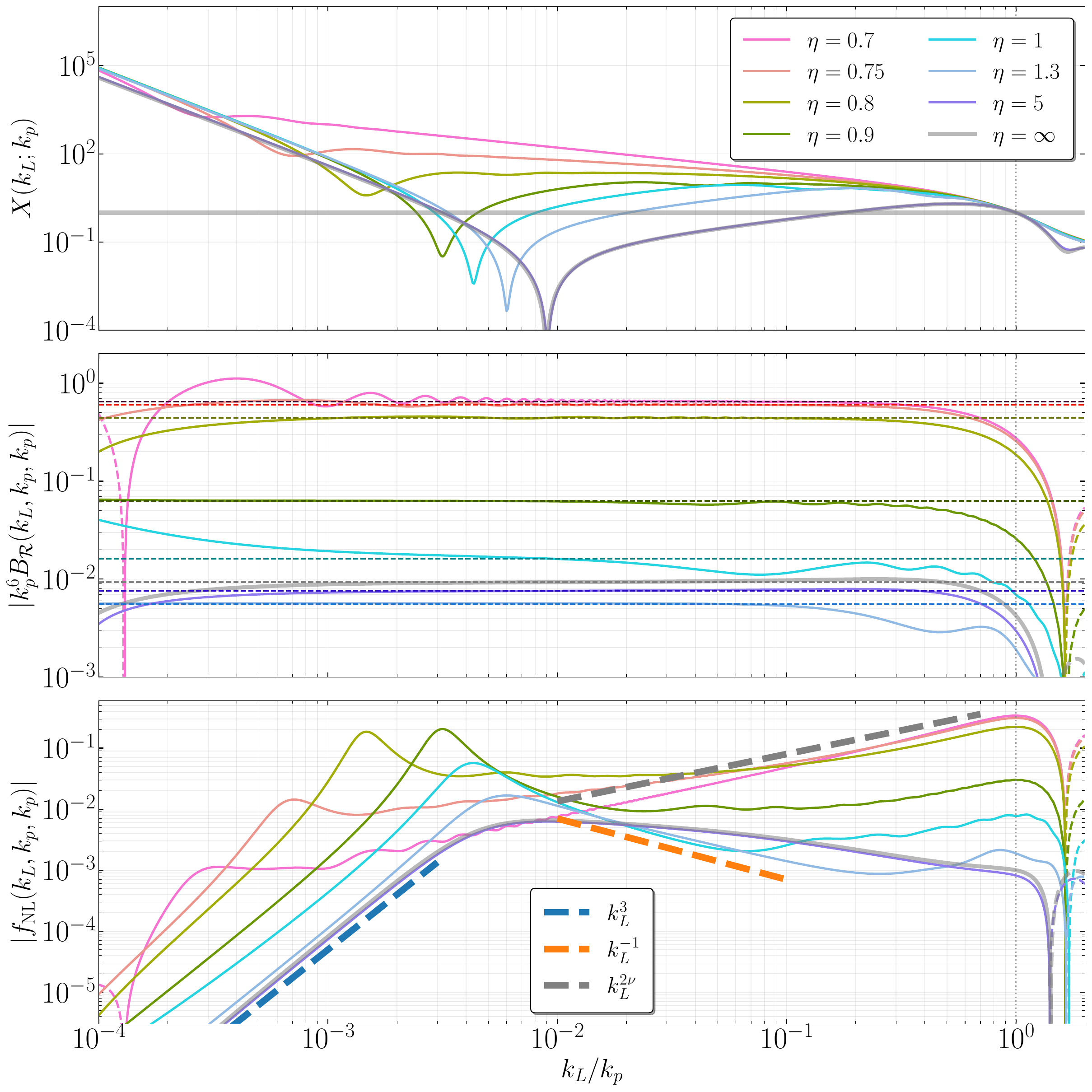}
    \caption{Isosceles momentum dependence at $k_S=k_p$.
    From top to bottom, the panels show $X(k_L;k_p)$,
    $|k_p^6B_{\mathcal R}(k_L,k_p,k_p)|$, and
    $|f_{\rm NL}(k_L,k_p,k_p)|$.
    Horizontal dashed lines indicate the plateau estimates in
    Eq.~\eqref{eq:Bplateau-piecewise}, where applicable;
    reference segments show the finite-window powers of $f_{\rm NL}$. Solid and dashed segments of the same color indicate
positive and negative value, respectively.
    The vertical dotted line marks $k_L=k_p$.
    Parameters are as in \autoref{fig:potential}.}
    \label{fig:BR-peak}
\end{figure}

\begin{figure}[t]
    \centering
    \includegraphics[width=0.90\linewidth]{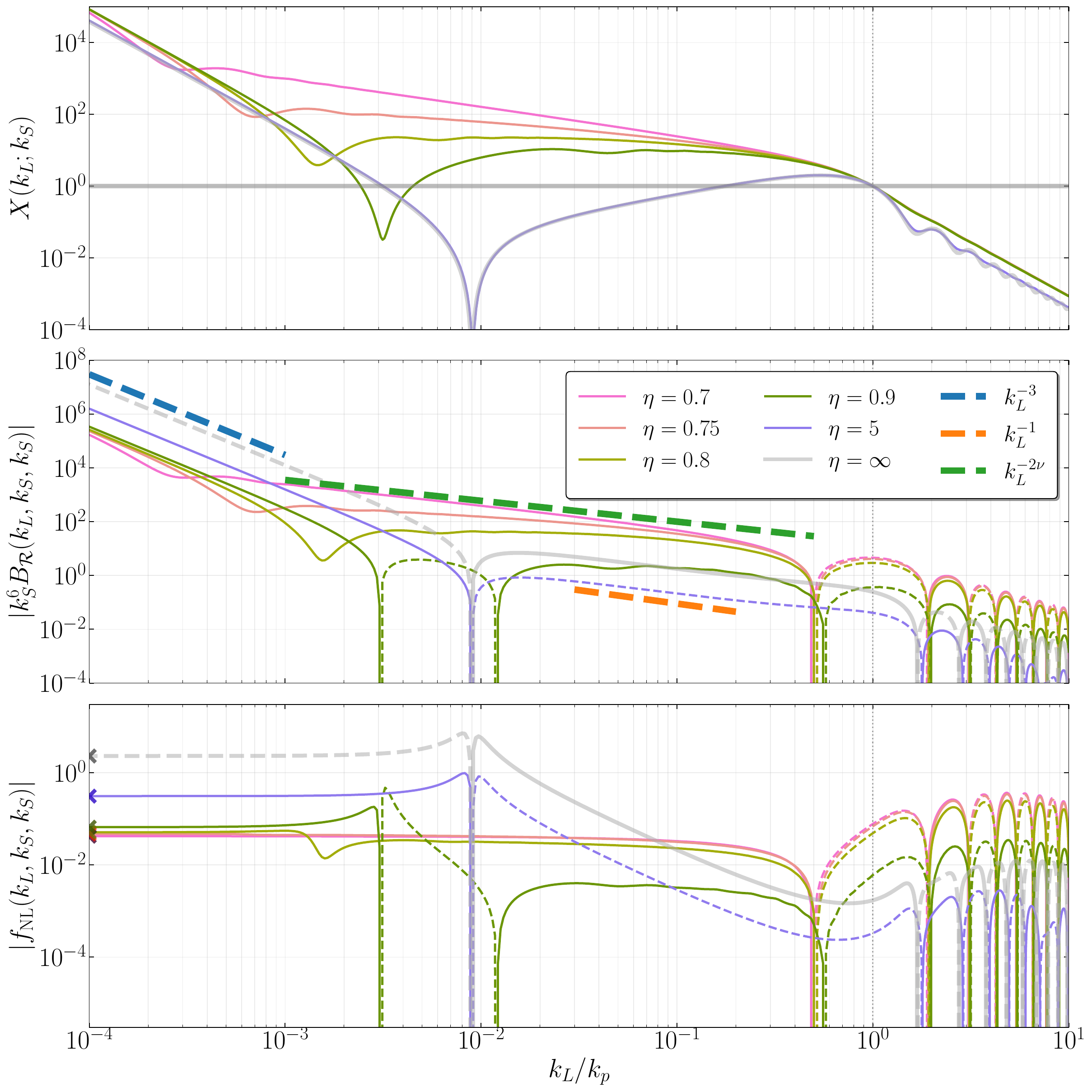}
    \caption{Same diagnostics as in \autoref{fig:BR-peak}, with
    $k_S=5k_p$. Away from the first peak, the leading adiabatic
    contribution is restored, giving the indicated $k_L^{-3}$,
    $k_L^{-1}$, and $k_L^{-2\nu}$ regimes for $B_{\mathcal R}$.
    Parameters are as in \autoref{fig:potential}.}
    \label{fig:BR-offpeak}
\end{figure}

\paragraph{Finite-window scalings and numerical comparison.}
The peak and off-peak results are summarized in
\autoref{tab:squeezed-peak-scaling} and \autoref{tab:squeezed-offpeak-scaling}
and illustrated in
\autoref{fig:BR-peak} and \autoref{fig:BR-offpeak}.
For the plots, $X(k_L;k_S)\equiv P_{\mathcal R}(k_L)/P_{\mathcal R}(k_S)$.
\begin{table}[H]
    \centering
    \small
    \begin{tabular}{lccc}
        \hline\hline
        Long-mode regime & $\mathcal P_{\mathcal R}(k_L)$
        & $B_{\mathcal R}$ & $f_{\rm NL}$ \\
        \hline
        Stage I (finite window) & $k_L^0$ & $k_L^0$ & $k_L^3$ \\
        Stage-I $k^4$ branch & $k_L^4$ & $k_L^0$ & $k_L^{-1}$ \\
        Stage II, $0<\nu<1$ & $k_L^{3-2\nu}$ & $k_L^0$ & $k_L^{2\nu}$ \\
        Stage II, $\nu=i\mu$ & $k_L^3$ (env.) & $k_L^0$ (env.) & $k_L^0$ (env.) \\
        \hline\hline
    \end{tabular}
    \caption{Leading finite-window scalings at $k_S=k_p$.
    The $f_{\rm NL}$ powers assume $P_{\mathcal R}(k_L)\gg P_{\mathcal R}(k_p)$.
    The Stage-I entry excludes the strict infrared, where
    $B_{\mathcal R}\propto k_L^{-1}$.
    Here ``env.'' denotes the envelope in the presence of logarithmic oscillations.}
    \label{tab:squeezed-peak-scaling}
\end{table}

\begin{table}[H]
    \centering
    \small
    \begin{tabular}{lccc}
        \hline\hline
        Long-mode regime & $\mathcal P_{\mathcal R}(k_L)$
        & $B_{\mathcal R}$ & $f_{\rm NL}$ \\
        \hline
        Stage I & $k_L^0$ & $k_L^{-3}$ & $k_L^0$ \\
        Stage-I $k^4$ branch & $k_L^4$ & $k_L^{-1}$ & $k_L^{-2}$ \\
        Stage II, $0<\nu<1$ & $k_L^{3-2\nu}$ & $k_L^{-2\nu}$ & $k_L^0$ \\
        Stage II, $\nu=i\mu$ & $k_L^3$ (env.) & $k_L^0$ (env.) & $k_L^0$ (env.) \\
        \hline\hline
    \end{tabular}
    \caption{Leading finite-window scalings for $k_S\neq k_p$.
    The $f_{\rm NL}$ powers assume $P_{\mathcal R}(k_L)\gg P_{\mathcal R}(k_S)$;
    ``env.'' denotes the log-periodic envelope.}
    \label{tab:squeezed-offpeak-scaling}
\end{table}

\subsection{Starobinsky limit and leading large-$\eta$ correction}
\label{subsec:intrinsic-largeeta-limit}

We first obtain the strict Starobinsky plateau and then expand around it
for large but finite $\eta$.  With $\Delta$ defined in \autoref{subsec:intrinsic-star-limit}, we introduce
\begin{align}
    \kappa
    \equiv
    q_+
    =
    \frac{k}{k_+},
\end{align}
so that $\kappa\to k/k_0$ as $\eta\to\infty$.

\paragraph{Strict Starobinsky plateau.}

The sharp-limit transfer is
\begin{align}
    T_{\star}(\kappa)
    &\equiv
    A_{\rm III}^\star(\kappa)-B_{\rm III}^\star(\kappa)
    \nonumber\\*
    &=
    1
    -
    \frac{3i\Delta}{2\kappa}
    \left(
        1+\frac{1}{\kappa^2}
    \right)
    -
    \frac{3i\Delta}{2\kappa}
    \left(
        1+\frac{i}{\kappa}
    \right)^2
    e^{2i\kappa}.
    \label{eq:Tstar-bispectrum-app}
\end{align}
Taking the coalescing-junction limit of
Eq.~\eqref{eq:Bplateau-stageI-mode-app} and using the exact
$\nu=3/2$ mode functions gives the $k_L^0$ contribution
\begin{align}
    \mathcal B_{\star}(\kappa)
    &\equiv
    \left[
        k^6 B_{\mathcal R,\star}(k_L,k,k)
    \right]_{k_L^0}
    \nonumber\\
    &=
    \frac{\Delta H_0^4}
    {8\sqrt{\epsilon_1^{\rm I}{\epsilon_1^{\rm III}}^3}}
    \operatorname{Re}
    \left[
        T_{\star}^2(\kappa)
        \kappa^2(1+i\kappa)e^{-2i\kappa}
    \right].
    \label{eq:Bstar-kappa-app}
\end{align}
This limit is taken from the mode-level expression
\eqref{eq:Bplateau-stageI-mode-app}.

For the benchmark hierarchy $A_-\ll A_+$, or $\Delta\simeq1$, the
Starobinsky peak lies close to
\begin{align}
    \kappa_p^\star\simeq\pi
\end{align}
\cite{Pi:2022zxs}. At $\kappa=\pi$,
\begin{align}
    \mathcal B_{\star}(\pi)
    =
    \frac{\Delta H_0^4}{8\sqrt{\epsilon_1^{\rm I}{\epsilon_1^{\rm III}}^3}}
    \left[
        \pi^2
        +6\Delta(1+\pi^2)
        +\frac{9\Delta^2}{\pi^2}(1+\pi^2)
    \right].
    \label{eq:Bstar-pi-app}
\end{align}
For $\Delta\simeq1$,
\begin{align}
    \mathcal B_{\star}(\pi)
    \simeq
    10.62\,\frac{H_0^4}{\sqrt{\epsilon_1^{\rm I}{\epsilon_1^{\rm III}}^3}}.
    \label{eq:Bstar-pi-simple-app}
\end{align}

To normalize this bispectrum by the short-mode power, we evaluate Eq.~\eqref{eq:Bstar-kappa-app} at the first peak $k_p/k_0\simeq3.13853$, rather than approximating its position by $\pi$. In the window $\Lambda^{-1/2}\ll k_L/k_0\ll1$, this gives
\begin{equation}
\begin{aligned}
    k_p^6 B_{\mathcal R,\star}(k_L,k_p,k_p)
    &\simeq10.5949\,\frac{H_0^4}{\sqrt{\epsilon_1^{\rm I}{\epsilon_1^{\rm III}}^3}},\\
    P_{\mathcal R}(k_p)
    &=\frac{H_0^2}{4\epsilon_1^{\rm III}k_p^3}\left|T_{\star}(k_p/k_0)\right|^2
    \simeq\frac{2.61222\,H_0^2}{4\epsilon_1^{\rm III}k_p^3}.
\end{aligned}
    \label{eq:star-peak-B-P-normalization-app}
\end{equation}
The numerical coefficients follow directly from Eqs.~\eqref{eq:Tstar-bispectrum-app} and \eqref{eq:Bstar-kappa-app} in the limit $A_-/A_+\to0$. Consequently,
\begin{align}
    {
    \frac56\frac{B_{\mathcal R,\star}(k_L,k_p,k_p)}{P_{\mathcal R}(k_p)^2}
    \simeq\frac56\frac{4\times42.3796}{(2.61222)^2}\frac{A_-}{A_+}
    \simeq\frac{20.7021}{\Lambda}.
    }
    \label{eq:star-peak-normalized-amplitude-app}
\end{align}
This is the constant prefactor in Eq.~\eqref{eq:star-Lambda-approx-main}; the remaining long-momentum dependence comes from retaining the full denominator $P_{\mathcal R}(k_p)^2+2P_{\mathcal R}(k_L)P_{\mathcal R}(k_p)$ in Eq.~\eqref{eq:fnl-ng}.

\paragraph{Leading finite-width correction.}

For large but finite $\eta$,
\begin{align}
    N_-
    &=
    \frac{\Delta}{\eta}
    +
    \frac{\Delta^3}{2\eta^2}
    +
    \mathcal O(\eta^{-3}),
    &
    q_-
    &=
    \kappa
    \left(
        1-\frac{\Delta}{\eta}
    \right)
    +
    \mathcal O(\eta^{-2}).
    \label{eq:largeeta-duration-app}
\end{align}
Define the sharp-limit matrix
\begin{align}
    \mathbf S
    \equiv
    \begin{pmatrix}
        1&0\\
        -3\Delta&1
    \end{pmatrix},
\end{align}
For the $\nu=3/2$ basis,
\begin{align}
    \mathbf M_{3/2}(\kappa)
    =
    \begin{pmatrix}
        0&1\\
        2-\kappa^2&-1
    \end{pmatrix},
    \qquad
    \kappa\frac{d\mathbf F_{3/2}}{d\kappa}
    =
    -\mathbf M_{3/2}\mathbf F_{3/2}.
    \label{eq:M32-largeeta-app}
\end{align}
Expanding the finite-width propagation matrix gives
\begin{align}
    \mathbf T_{\rm II}
    =
    \mathbf S
    +
    \frac{\Delta}{2\eta}
    \left(
        \mathbf M_{3/2}\mathbf S
        +
        \mathbf S\mathbf M_{3/2}
    \right)
    +
    \mathcal O(\eta^{-2}).
    \label{eq:largeeta-TII-anticommutator-app}
\end{align}
Including the shift
$q_-=\kappa(1-\Delta/\eta)+\cdots$ gives
\begin{align}
    &\mathbf F_{3/2}^{-1}(q_-)
    \mathbf T_{\rm II}
    \mathbf F_{3/2}(\kappa)
    \nonumber\\
    &\qquad=
    \mathbf F_{3/2}^{-1}(\kappa)
    \mathbf S
    \mathbf F_{3/2}(\kappa)
    -
    \frac{\Delta}{2\eta}
    \kappa\frac{d}{d\kappa}
    \left[
        \mathbf F_{3/2}^{-1}(\kappa)
        \mathbf S
        \mathbf F_{3/2}(\kappa)
    \right]
    +
    \mathcal O(\eta^{-2}).
    \label{eq:largeeta-fullmatrix-app}
\end{align}
Projecting onto the late-time combination $A_{\rm III}-B_{\rm III}$ yields
\begin{align}
    {
    T_\eta(\kappa)
    =
    T_{\star}(\kappa)
    -
    \frac{\Delta}{2\eta}
    \kappa
    \frac{dT_{\star}}{d\kappa}
    +
    \mathcal O(\eta^{-2})
    =
    T_{\star}
    \left[
        \kappa
        \left(
            1-\frac{\Delta}{2\eta}
        \right)
    \right]
    +
    \mathcal O(\eta^{-2}).
    }
    \label{eq:Teta-frequency-shift-app}
\end{align}
The power-spectrum peak therefore shifts to
\begin{align}
    {
    \kappa_p(\eta)
    =
    \kappa_p^\star
    \left(
        1+\frac{\Delta}{2\eta}
    \right)
    +
    \mathcal O(\eta^{-2}) .
    }
    \label{eq:kpeak-largeeta-app}
\end{align}
For $\Delta\simeq1$ and $\kappa_p^\star\simeq\pi$, this gives $k_p/k_+\simeq\pi(1+\Delta/(2\eta))$.

Because Eq.~\eqref{eq:Bplateau-stageI-mode-app} contains an explicit
factor of $\eta$, the junction difference must be expanded one order
further. The required expansions are
\begin{align}
    \pi_-
    &=
    -\frac{A_+}{V_0}
    \left[
        1-\frac{3\Delta^2}{2\eta}
        +\mathcal O(\eta^{-2})
    \right],
    \nonumber\\
    \frac{\mathcal R_{k,-}}{\mathcal R_{k,+}}
    &=
    1
    -
    \frac{
         i \Delta\kappa^2
    }{
        \eta(\kappa+ i )
    }
    -
    \frac{
        \Delta^2\kappa^2
        \left[
            \kappa+ i (3\Delta-2)
        \right]
    }{
        2\eta^2(\kappa+ i )
    }
    +
    \mathcal O(\eta^{-3}).
    \label{eq:Rminus-largeeta-app}
\end{align}
Within the finite Stage-I plateau, define
\begin{align}
    \mathcal B_\eta(\kappa)
    \equiv
  \left[
        k^6 B_{\mathcal R,\eta}(k_L,k,k)
    \right]_{k_L^0}.
\end{align}
Substitution gives
\begin{align}
    {
    \mathcal B_\eta(\kappa)
    =
    \mathcal B_{\star}(\kappa)
    -
    \frac{\Delta}{2\eta}
    \kappa
    \frac{d\mathcal B_{\star}}{d\kappa}
    +
    \mathcal O(\eta^{-2})
    =
    \mathcal B_{\star}
    \left[
        \kappa
        \left(
            1-\frac{\Delta}{2\eta}
        \right)
    \right]
    +
    \mathcal O(\eta^{-2}).
    }
    \label{eq:Beta-frequency-shift-app}
\end{align}
At fixed $\kappa=\pi$,
\begin{align}
    \mathcal B_\eta(\pi)
    =
    \mathcal B_{\star}(\pi)
    \left[
        1+\frac{c_\pi}{\eta}
        +\mathcal O(\eta^{-2})
    \right],
    \label{eq:Bpi-largeeta-app}
\end{align}
with
\begin{align}
    {
    c_\pi
    =
    \Delta\,
    \frac{
        9\Delta^2(2+\pi^2)
        +
        3\pi^2\Delta(1-\pi^2)
        -
        \pi^4(1+\pi^2)
    }{
        \pi^4
        +
        6\pi^2\Delta(1+\pi^2)
        +
        9\Delta^2(1+\pi^2)
    } .
    }
    \label{eq:cpi-largeeta-app}
\end{align}
For $\Delta\simeq1$,
\begin{align}
    c_\pi\simeq-1.4478,
\end{align}
so that
\begin{align}
    \mathcal B_\eta(\pi)
    \simeq
    10.62\,\frac{H_0^4}{\sqrt{\epsilon_1^{\rm I}{\epsilon_1^{\rm III}}^3}}
    \left(
        1-\frac{1.4478}{\eta}
    \right).
\end{align}

This fixed-$\kappa$ correction disappears when the bispectrum is
evaluated at the displaced physical peak.  Combining
Eqs.~\eqref{eq:kpeak-largeeta-app} and
\eqref{eq:Beta-frequency-shift-app} gives
\begin{align}
    {
    \mathcal B_\eta
    \left(
        \kappa_p(\eta)
    \right)
    =
    \mathcal B_{\star}
    \left(
        \kappa_p^\star
    \right)
    +
    \mathcal O(\eta^{-2}) .
    }
    \label{eq:Bpeak-largeeta-app}
\end{align}
Thus the complete $\mathcal O(\eta^{-1})$ effect is a shift of the
peak position, not of the bispectrum amplitude evaluated at that peak.

To quantify the leading residual correction, we evaluate the exact
two-junction result at a fixed ratio
$r\equiv k_L/k_p$ and define
\begin{align}
    \mathcal R_B(\eta;r)
    \equiv
    \frac{
        k_p^6(\eta)\,
        B_{\mathcal R,\eta}
        \left(
            r k_p(\eta),
            k_p(\eta),
            k_p(\eta)
        \right)
    }{
        (k_p^\star)^6
        B_{\mathcal R,\star}
        \left(
            r k_p^\star,
            k_p^\star,
            k_p^\star
        \right)
    } .
\end{align}
For the benchmark hierarchy $\Delta\simeq1$ and $r=0.01$, a fit over
$5\le\eta\le1000$ gives
\begin{align}
    {
    \mathcal R_B(\eta;0.01)
    \simeq
    1-\frac{4.590\pm0.014}{\eta^2}.
    }
    \label{eq:Bpeak-largeeta-fit-app}
\end{align}
where the quoted uncertainty is the $1\sigma$ standard error of the
fitted coefficient. The fitted coefficient is specific to this benchmark hierarchy and finite squeezed ratio; the analytic result is the absence of an $\mathcal O(\eta^{-1})$ correction at the shifted physical peak.

\bibliographystyle{apsrev4-2}
\bibliography{ref4}

\end{document}